\documentclass[a4paper, 11pt]{article}
\RequirePackage{fullpage}

\usepackage{amsthm,amsmath,amssymb}
\usepackage{subcaption}
\usepackage{booktabs,array}
\usepackage[dvipsnames]{xcolor}
\usepackage[pdftex,breaklinks,colorlinks,hypertexnames=false,
    citecolor={BlueViolet}, linkcolor={Blue},urlcolor=Maroon]{hyperref}
\usepackage{tikz,pgfkeys}
\usepackage{multicol,float}
\usetikzlibrary{positioning,shapes.geometric,backgrounds}
\usetikzlibrary{arrows.meta}
\usetikzlibrary{quotes}
\usepackage{charter}
\IfFileExists{eulervm.sty}{\usepackage{eulervm}}{\usepackage{euler}}
\usepackage[shortlabels]{enumitem}
\usepackage[final,expansion=alltext,protrusion=true]{microtype}
\AtBeginDocument{\DeclareFontShape{OT1}{bch}{m}{up}{<->ssub*bch/m/n}{}\DeclareFontShape{OT1}{bch}{m}{scit}{<->ssub*bch/m/sc}{}}

\theoremstyle{plain} \newtheorem{theorem}{Theorem}[section]
\newtheorem{lemma}[theorem]{Lemma}
\newtheorem{corollary}[theorem]{Corollary}
\newtheorem{proposition}[theorem]{Proposition}

\newtheorem{remark}[theorem]{Remark}
\theoremstyle{definition}
\newtheorem*{definition*}{Definition}
\newtheorem{example}[theorem]{Example}
\theoremstyle{plain}

\newcommand{\lp}{\ensuremath{\operatorname{lp}}}
\newcommand{\rp}{\ensuremath{\operatorname{rp}}}

\newcommand{\stpath}[2]{$#1$--$#2$ path}
\newcommand{\error}[1]{\ensuremath{{\color{RubineRed}#1}}}

\tikzstyle{filled vertex}  = [{circle,draw=blue,fill=black!50,inner sep=1pt}]
\tikzset{empty vertex/.style={circle,draw,fill=white,inner sep=1pt,minimum width=1.5pt}}
\title{Certifying Interval Graph Recognition: \\Three LBFS Sweeps Suffice}
\author{Yixin Cao\thanks{Department of Computing, Hong Kong Polytechnic University, Hong Kong, China. \texttt{yixin.cao@polyu.edu.hk} }
  \and
Peng Li\thanks{School of Mathematics and Statistics, Hanjiang Normal University, Shiyan, China. \texttt{lipeng1@hjnu.edu.cn}}
  \and
  Yaokun Wu\thanks{Department of Mathematics, Shanghai Jiao Tong University, Shanghai, China. \texttt{ykwu@sjtu.edu.cn}}
}

\makeatletter
\begin{document}
\pagenumbering{roman}
\maketitle
\thispagestyle{empty}
\begin{abstract}
We give a linear-time certifying recognition algorithm for interval graphs that uses three sweeps of lexicographic breadth-first search (\textsc{lbfs}).  For an interval graph, the final sweep gives an ordering from which we construct an interval representation.  On other inputs, the algorithm uses the search orderings to return a minimal non-interval induced subgraph.  We provide a Java implementation that uses only the standard library.  We complement the algorithm with conditional lower bounds for two-sweep recognition when one sweep knows all vertex degrees and learns each vertex's labeled neighborhood only upon visiting it.

We characterize when an \textsc{lbfs}$^+$ sweep produces an interval ordering.  On an $n$-vertex interval graph, an arbitrary initial \textsc{lbfs} followed by $\lceil n/2\rceil - 1$ sweeps of \textsc{lbfs}$^+$ reaches an interval ordering.  This improves the previous bound of $n$ sweeps.  The new bound is tight except at $n=3$ and $n=5$.

We also give a self-contained two-sweep recognition test for unit interval graphs.  We describe a degree-sequence encoding of interval graphs with one entry per vertex and implement its encoder and decoder in Java.
\end{abstract}

\begingroup
\small
\setcounter{tocdepth}{1}
\setlength{\columnsep}{1.8em}
\noindent\textbf{Contents}\par
\begin{multicols}{2}
\makeatletter
\@starttoc{toc}
\makeatother
\end{multicols}
\endgroup

\clearpage
\pagenumbering{arabic}
\section{Introduction}\label{sec:intro}

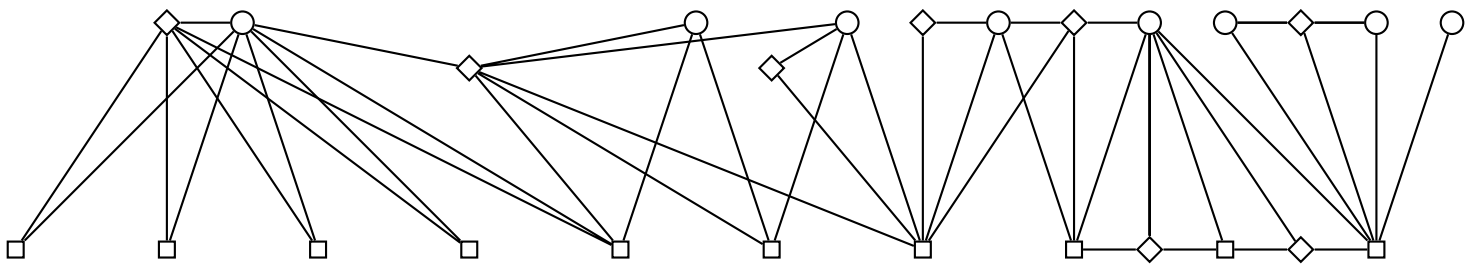
\begin{figure}[ht]
  \centering\small
  \begin{tikzpicture}[
    china/.style={circle, draw, inner sep=1.5pt},
    france/.style={diamond, draw, inner sep=1.2pt},
    england/.style={draw, inner sep=1.5pt},
    yscale=1.5]
      \foreach[count=\i] \j in {2.5, 5.5, 6.5, 7.5, 8.5, 9, 10, 10.5} 
        \node[china] (c\i) at (\j, 2) {};
      \foreach[count=\i] \j/\y in {2/2, 4/1.8, 6/1.8, 7./2, 8/2, 8.5/1, 9.5/1, 9.5/2} {
        \node[france] (f\i) at (\j, \y) {};
      }
      \foreach[count=\i] \j in {1, ..., 10} 
        \node[england] (e\j) at ({\i }, 1) {};
      \foreach \i in {1, ..., 5} 
      \draw (c1) -- (e\i) -- (f1); \draw (e5) -- (c2) -- (e6);
      \draw (e6) -- (c3) -- (e7);
      \draw (e5) -- (f2) -- (e6) (f2) -- (e7);

      \draw (c4) -- (e8) -- (c5);
      \draw (f4) -- (e7) -- (f5) (c4) -- (e7) -- (f3);
      \draw (e9) -- (c5) -- (f7);  

      \draw (c5) -- (e10) -- (c6) (c7) -- (e10) -- (c8) (f7) -- (e10) -- (f8);  \draw (c6) -- (f8) -- (c7);  \draw (f5) -- (e8) -- (f6); \draw (f6) -- (e9) -- (f7); \draw (f1) -- (c1) -- (f2) -- (c2)  (f2) -- (c3) -- (f3); \draw (f4) -- (c4) -- (f5) -- (c5); \draw (f6) -- (c5) -- (f6)  (c6) -- (f8) -- (c7);
    \end{tikzpicture}
    \caption{The intersection graph of the reigns of 26 rulers.  Each vertex represents a monarchy ruler of Britain (square), China (round), or France (diamond), and an edge indicates the overlap of the reigns of the two rulers involved.}
  \label{fig:example}
\end{figure}

Figure~\ref{fig:example} shows a graph on 26 rulers of Britain, China, and France between 1661 and 1900.  Two rulers are adjacent exactly when their reigns overlapped.  A graph is an \emph{interval graph} if each vertex can be assigned an interval on the real line so that two distinct vertices are adjacent exactly when their intervals intersect.  The reigns give an interval representation of the example.  The recognition problem asks whether such a representation exists given only the graph, and the construction problem asks for the intervals.

All graphs discussed in this paper are undirected and simple.  The vertex set and edge set of a graph~$G$ are denoted by, respectively, $V(G)$ and~$E(G)$, and we write $n=|V(G)|$ and $m=|E(G)|$.  For any subset $U\subseteq V(G)$, write $G[U]$ for the subgraph induced by $U$ and~$G-U$ for the subgraph $G[V(G)\setminus U]$.  The \emph{neighborhood} of a vertex~$v$, denoted by $N(v)$, comprises vertices adjacent to $v$, i.e., $N(v) = \{ u \mid uv \in E(G) \}$, and the \emph{closed neighborhood} of $v$ is $N[v] = N(v) \cup \{ v \}$.  The \emph{closed neighborhood} and the \emph{neighborhood} of a set $X\subseteq V(G)$ of vertices are defined as $N[X] = \bigcup_{v \in X} N[v]$ and $N(X) =  N[X] \setminus X$, respectively.

A \emph{clique} is a set of pairwise adjacent vertices, and a clique is maximal if it is not a proper subset of another clique.  A graph~$G$ is \emph{complete} if $V(G)$ is a clique.  We say that a vertex~$v$ is \emph{simplicial} if $N[v]$ is a clique.  Such a clique is necessarily maximal.

A path or cycle is \emph{induced} if its vertices induce exactly its path or cycle edges.  A \emph{hole} is an induced cycle of length at least four, and a graph is \emph{chordal} if it has no hole.  Two distinct vertices $u,v$ are \emph{true twins} if $N[u]=N[v]$; in particular, they are adjacent.

\subsection[Recognition algorithms]{Recognition: LBFS to interval orderings}

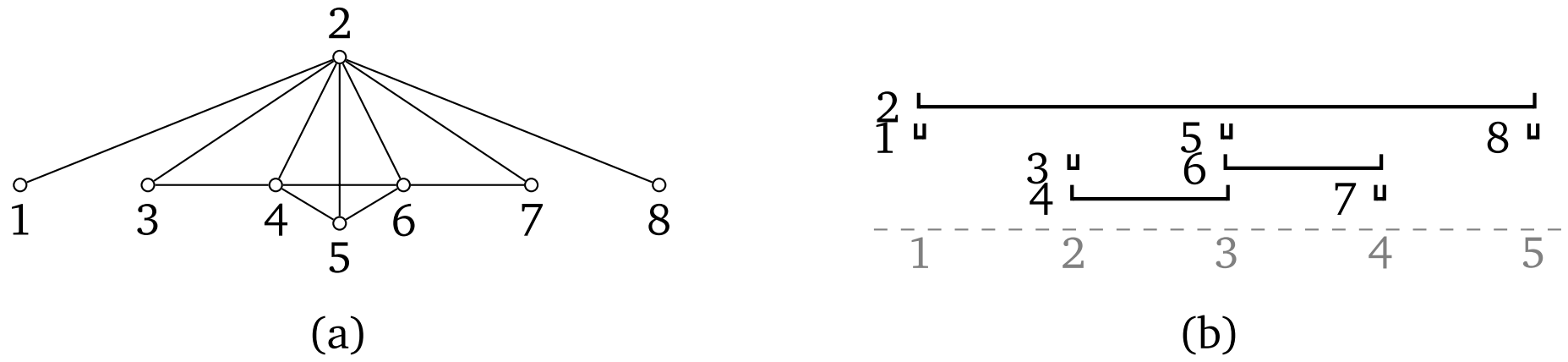
\begin{figure}[ht]
  \centering\small
  \begin{subfigure}[b]{.35\linewidth}
    \centering
    \begin{tikzpicture}[every node/.style={empty vertex}, scale=1]
      \node ["$2$"] (v0) at (3.5, 2) {};
      \foreach[count=\i] \j in {1, 3, 4, 6, 7, 8} {
        \node ["$\j$" below] (v\j) at (\i, 1) {};
        \draw (v\j)-- (v0);
      }
      \node["$5$" below] (w) at (3.5, 0.7) {};
      \draw (v3)-- (v4)-- (v6)-- (v7) (v6)-- (w)--(v4) (v0) -- (w);
    \end{tikzpicture}
    \caption{}
  \end{subfigure}  
  \quad
  \begin{subfigure}[b]{.45\linewidth}
    \centering
    \begin{tikzpicture}[scale=1.2]
      \begin{scope}[every path/.style={{|[right]}-{|[left]}}]
        \foreach \x in {1, ..., 5} \node[gray] at (\x-1, -.15) {$\x$};
        \foreach[count=\i] \l/\r/\y/\c in {-.02/.02/3/, 0/4/4/,
          0.98/1.02/2/, 1/2/1/, 1.98/2.02/3/, 2/3/2/,
          2.98/3.02/1/, 3.98/4.02/3/}{
          \draw[\c, thick] (\l-.02, \y/5) node[left] {$\i$} to (\r+.02, \y/5);
        }
      \end{scope}
      \draw[dashed, gray] (-.3, 0) -- (4.2, 0);
    \end{tikzpicture}
    \caption{}
  \end{subfigure}  
  \caption{(a) An interval graph and (b) its interval representation.}
  \label{fig:bfs-example}
\end{figure}

Let us briefly relate the history of recognition algorithms for interval graphs.  An interval graph has at most $n$ maximal cliques, and Fulkerson and Gross~\cite{fulkerson-65-interval-graphs} observed that they can be arranged in a linear manner, called a \emph{clique path}, such that every vertex is contained in a consecutive set of them.  For example, the graph in Figure~\ref{fig:bfs-example} has five maximal cliques, which correspond to the five integers in the representation.  In particular, the $i$th clique comprises vertices whose intervals contain point $i$.  All the maximal cliques of an interval graph can be found in linear time \cite{rose-76-vertex-elimination}.  (We know the answer is ``no'' if more than $n$ maximal cliques were found.)  Earlier recognition algorithms for interval graphs tried to orient the maximal cliques.  A na{\"i}ve implementation would take $O(n^3)$ time.  Booth and Lueker \cite{booth-76-pq-tree} invented a complicated data structure to capture the ordering of the maximal cliques, and showed how to use this data structure to recognize interval graphs in linear time.  Their approach was simplified by Korte and M{\"o}hring \cite{korte-89-recognizing-interval-graphs} and Hsu and McConnell~\cite{hsu-03-pc-trees}.  Another natural approach is to start from a clique tree of the input graph, defined similarly to a clique path, which can be constructed in linear time \cite{rose-76-vertex-elimination}, and try to transform it into a path.  Both Hsu and Ma~\cite{hsu-99-recognizing-interval-graphs} and Habib et al.~\cite{habib-00-LBFS-and-partition-refinement} took this approach.

Since holes cannot be represented as intervals, all interval graphs are chordal.  All the aforementioned algorithms start with checking whether the input graph is chordal.  Rose et al.~\cite{rose-76-vertex-elimination} have developed a linear-time algorithm to decide whether a graph is chordal, and if yes, a clique tree can be built in the same time.  These maximal cliques are the starting point of aforementioned algorithms.

Rose et al.~\cite{rose-76-vertex-elimination} invented lexicographic breadth-first search (\textsc{lbfs} for short).  The output of \textsc{lbfs} is an ordering of the vertices, which satisfies a certain property if and only if the graph is chordal (Theorem~\ref{thm:peo}).  The algorithms of Hsu and Ma~\cite{hsu-99-recognizing-interval-graphs} and Habib et al.~\cite{habib-00-LBFS-and-partition-refinement} rely on \textsc{lbfs}.  Since a linear ordering of vertices is more perspicuous in interval graphs than in chordal graphs, it seems natural to also take the ordering approach to design a direct recognition algorithm for interval graphs.  Given an interval representation for an interval graph~$G$, if we sort all the vertices by the left endpoints of their intervals in the representation, then for any three vertices in order, the adjacency of the first and the third vertices would force the adjacency of the first two vertices; see, e.g., the ordering $\langle 1, 2, \ldots, 8\rangle$ for the graph in Figure~\ref{fig:bfs-example}.  It turns out that a graph~$G$ is an interval graph if and only if $G$ admits an ordering with this property \cite{ramalingam-88-domination-interval-graphs}, hence called an \emph{interval ordering}.

Since every interval ordering is an \textsc{lbfs} ordering, it seems very natural to use \textsc{lbfs} to produce an interval ordering of the input graph.  On the other hand, an \textsc{lbfs} ordering of an interval graph can be completely different from an interval ordering.  A necessary condition for an \textsc{lbfs} ordering to be an interval ordering is that it needs to start from certain vertices.  Simon~\cite{simon-91-interval} proposed an initial \textsc{lbfs} followed by three sweeps of a variation called \textsc{lbfs}$^{+}$.  Each $+$ sweep uses the previous ordering to break ties, choosing the last tied vertex in that ordering; in particular, it starts at the previous sweep's last vertex.  Ma showed that for every fixed number of repetitions, this approach can fail on some interval graph with a suitable initial ordering, as reported by Corneil et al.~\cite[Section~2]{corneil-09-lbfs-strucuture-and-interval-recognition}.  Repeated \textsc{lbfs}$^{+}$ sweeps do eventually produce an interval ordering: with an arbitrary initial \textsc{lbfs} counted as the first sweep, the $n$th ordering is an interval ordering \cite[Theorem~4.14]{dusart-17-cocomparability-recognition}.

To obtain a constant number of sweeps, Corneil et al.~\cite{corneil-09-lbfs-strucuture-and-interval-recognition} introduced an additional search variation.  Their conference version \cite{corneil-98-interval-recognition}, titled \textit{The ultimate interval graph recognition algorithm?}, claimed four sweeps; the corrected algorithm uses six, with a more involved final sweep.
Li and Wu~\cite{li-14-lbfs-interval-recognition} improved it to four sweeps, the last of which is \textsc{lbfs}$^{+}$.

\subsection{From recognition to certificates}

An interval model certifies that the input is an interval graph.  A recognition algorithm is \emph{certifying} if it also supplies a certificate on rejection~\cite{mcconnell-11-survey-certifying-algorithms}.  Lekkerkerker and Boland~\cite{lekkerkerker-62-interval-graphs} gave the following characterization of interval graphs, where an \emph{asteroidal triple} (\textsc{at}) is a triple of vertices such that each pair of them is connected by a path avoiding neighbors of the third one.  By definition, no edges exist among the vertices in an \textsc{at}.

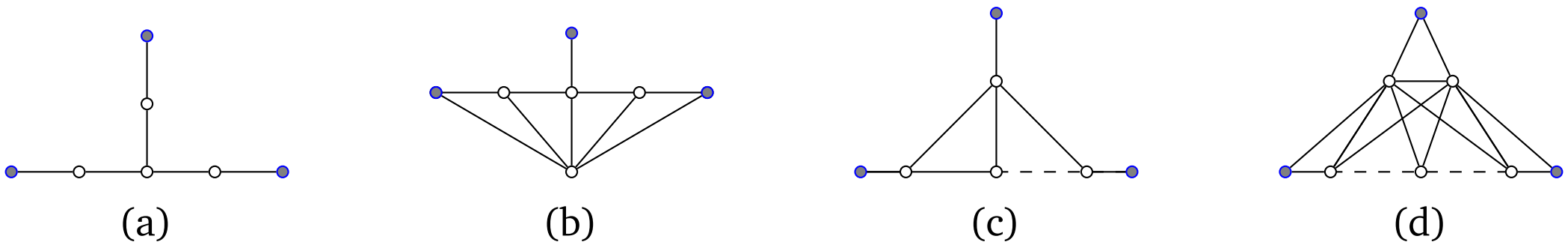
\begin{figure}[ht]
  \tikzstyle{every node}=[empty vertex]
  \centering \small
  \begin{subfigure}[b]{0.22\linewidth}
    \centering
\begin{tikzpicture}[xscale=.6, yscale=.6]
      \node (c) at (0, 0) {};
      \foreach[count=\i] \p in {below, right, below} {
        \node[filled vertex] (u\i) at ({90*(3-\i)}:2) {};
        \node (v\i) at ({90*(3-\i)}:1) {};
        \draw (u\i) -- (v\i) -- (c);
      }
    \end{tikzpicture}
    \caption{}\label{cert:fig:long-claw-unlabeled}
  \end{subfigure}
  \,
  \begin{subfigure}[b]{0.22\linewidth}
    \centering
    \begin{tikzpicture}[xscale=.6, yscale=.7]
      \node (v7) at (0, -1) {};
      \draw (-2, 0) -- (2, 0);
      \foreach[count=\i from 2] \v/\p in {x_{1}/above, v_{1}/above, v_{2}/above right, v_{3}/above, x_{3}/above} {
        \node (v\i) at ({\i - 4}, 0) {};
        \draw (v\i) -- (v7);
      }
      \foreach \i in {-2, 2}
      \node[filled vertex] at ({\i}, 0) {};
      \node[filled vertex] (v1) at (0, .75) {};
      \draw (v4) -- (v1);      
    \end{tikzpicture}
    \caption{}
  \end{subfigure}
  \,
  \begin{subfigure}[b]{0.22\linewidth}
    \centering
    \begin{tikzpicture}[scale=.8]
      \draw (-1.5, 0) -- (0, 0) edge[dashed] (1.5, 0);
\draw (0, 1.75) node[filled vertex] {} -- (0, 1) node (c) {} -- (0, 0) node {};
      \foreach[count =\i] \y in {1, 3} {
        \node[filled vertex] (u\i) at ({3 * \i - 4.5}, 0) {};
        \node (v\i) at ({2 * \i - 3}, 0) {};
        \draw (u\i) -- (v\i) -- (c);
      }
    \end{tikzpicture}
    \caption{}\label{cert:fig:dag} 
  \end{subfigure}
  \,
  \begin{subfigure}[b]{0.22\linewidth}
    \centering
    \begin{tikzpicture}[scale=.8]
      \draw[dashed] (-1., 0) -- (1., 0);
      \node (v3) at (0, 0) {};
      \foreach[count =\i, evaluate={\x=int(2*\i - 3);}] \a/\b in {1/1, p/3} {
        \node[filled vertex] (u\i) at ({1.5 * \x}, 0) {};
        \node (v\i) at ({1. * \x}, 0) {};
        \node (c\i) at ({.35 * \x}, 1) {};
        \draw (u\i) -- (v\i) -- (c\i) -- (u\i);
      }
      \foreach \i in {1, 2} {
        \foreach \j in {1, 2, 3}
        \draw (c\i) -- (v\j);
      }
      \draw (0, 1.75) node[filled vertex] (x) {} -- (c1) -- (c2) -- (x);
    \end{tikzpicture}
    \caption{}\label{cert:fig:ddag}  
  \end{subfigure}
  \caption{Minimal chordal graphs that are not interval graphs, where the solid vertices form an \textsc{at}.  Graphs (c) and (d) contain at least six vertices. }
  \label{cert:fig:non-interval}
\end{figure}

\begin{theorem}[\cite{lekkerkerker-62-interval-graphs}]\label{cert:thm:lb}
  The following are equivalent for a graph~$G$.
   \begin{enumerate}[label={\roman*)}] 
\item $G$ is an interval graph.
   \item $G$ contains no hole and no graph in Figure~\ref{cert:fig:non-interval} as an induced subgraph.
   \item $G$ contains no asteroidal triple and no induced~$C_{4}$ or~$C_{5}$.
  \end{enumerate}
\end{theorem}

Theorem~\ref{cert:thm:lb} suggests two types of negative certificates for interval graphs.  If the input graph is not chordal, a hole, which can be detected in linear time, serves as a negative certificate~\cite{tarjan-85-certifyig-chordal-recognition}.  The main difficulty lies in the chordal case.  Kratsch et al.~\cite{kratsch-06-certifying-interval-and-permutation} presented the first certifying recognition algorithm for interval graphs, which returns \textsc{at}s as negative certificates.  Lindzey and McConnell~\cite{lindzey-16-find-forbidden-subgraphs} managed to produce specific forbidden subgraphs depicted in Figure~\ref{cert:fig:non-interval}, known as \emph{Lekkerkerker--Boland graphs}.  While each Lekkerkerker--Boland graph contains a unique \textsc{at} that consists of the three vertices of the minimum degrees,\footnote{Each hole of length at least six contains multiple \textsc{at}s, e.g., both~$\{v_{1}, v_{3}, v_{5}\}$ and~$\{v_{2}, v_{4}, v_{6}\}$ of the hole~$v_{1} v_{2} v_{3} v_{4} v_{5} v_{6}$.} extracting a Lekkerkerker--Boland subgraph from a given \textsc{at} is nontrivial \cite[Section~5]{lindzey-16-find-forbidden-subgraphs}.  As a negative certificate, a Lekkerkerker--Boland graph is stronger than an \textsc{at}, but the algorithm of Lindzey and McConnell is more complex, relying on finding Tucker submatrices in binary matrices lacking the consecutive-ones property~\cite{tucker-72-c1p}.\footnote{An alternative way to view a clique path of an interval graph is through the \emph{vertex-clique matrix}, in which the entry at row~$i$ and column~$j$ is one if vertex~$i$ is contained in clique~$j$.  If the cliques are arranged in the order of a clique path, the ones of each row are consecutive, hence having the \emph{consecutive-ones property}.  Tucker~\cite{tucker-72-c1p} listed all minimal forbidden submatrices for the consecutive-ones property, called Tucker submatrices.} We are unaware of a published implementation of Lindzey and McConnell's algorithm.  Our certificate extraction works directly on $G$.  The search orderings and paths that avoid specified neighborhoods guide the construction of an induced hole or Lekkerkerker--Boland graph.

\subsection{Our results}\label{sec:our-results}

We introduce a three-sweep algorithm.  The first sweep is an arbitrary \textsc{lbfs}, and the last an \textsc{lbfs}$^+$.

\begin{figure}[ht]
  \centering\small

\newcommand{\drawforestpanel}[5]{\begin{subfigure}[b]{.47\linewidth}
      \centering
      \begin{tikzpicture}[
        x=.95cm,y=.82cm,
        forest vertex/.style={circle,draw=gray!85,fill=white,inner sep=0pt,
          minimum size=4.6mm,font=\scriptsize},
        tied vertex/.style={fill=Blue!16},
        forest edge/.style={draw=gray!80},
        witness edge/.style={draw=Maroon,line width=1.1pt}]
        \path[use as bounding box] (-2.78,-.32) rectangle (2.78,3.32);
        \foreach \i/\px/\py in {#1}
          \coordinate (v\i) at (\px,\py);
        \foreach \u/\v/\edgestyle in {#4}
          \draw[\edgestyle] (v\u) -- (v\v);
        \foreach \i in {#2}
          \node[forest vertex,tied vertex] at (v\i) {$\i$};
        \if\relax\detokenize{#3}\relax
        \else
          \foreach \i in {#3}
            \node[forest vertex] at (v\i) {$\i$};
        \fi
      \end{tikzpicture}
      \caption{#5}
    \end{subfigure}}

  \begin{subfigure}[b]{.47\linewidth}
    \centering
    \begin{tikzpicture}[xscale=.8,yscale=1.4]
      \begin{scope}[every path/.style={{|[right]}-{|[left]}}]
        \foreach \x in {1,...,8}
          \node[gray] at (\x-1,-.15) {$\x$};
        \foreach \i/\l/\r/\y in {1/-.02/.02/4,2/0/5/5,
          3/.98/1.02/2,4/1/7/1,5/1.98/2.02/4,
          6/2/3/3,7/3/5/2,8/3.98/4.02/3,
          9/5/6/4,10/5.98/6.02/5,11/6.98/7.02/2}
          \draw[thick] (\l-.02,\y/5) node[left] {$\i$} to (\r+.02,\y/5);
      \end{scope}
      \draw[dashed,gray] (-.3,0) -- (7.3,0);
    \end{tikzpicture}
    \caption{}
  \end{subfigure}
  \hfill
  \begin{subfigure}[b]{.47\linewidth}
    \centering\small
    \[
    \begin{aligned}
      \tau&: 6, [7, [2, 4], 5], [8, 9], 3, 1, 10, 11.\\
      \pi&: 11, 4, [2, [9, 7, [6, 8], 5, 3], 10], 1.\\
      \pi^+&: 1, 2, [3, 4, [5, 6, 7, [8, 9]]], 10, 11.
    \end{aligned}
    \]
    \vspace*{-4mm}
    \caption{}
  \end{subfigure}

\par\medskip
\drawforestpanel
  {6/0/2.55,7/-2.02/1.55,2/-.60/1.55,4/.88/1.55,5/2.23/1.55,
   8/-2.38/.55,9/-1.66/.55,3/-.96/.55,1/-.24/.55,
   10/.52/.55,11/1.24/.55}
  {1,...,11}{}
  {6/7/forest edge,6/2/forest edge,6/4/forest edge,6/5/forest edge,
   7/8/forest edge,7/9/forest edge,2/3/forest edge,2/1/forest edge,
   4/10/forest edge,4/11/forest edge}
  {Step~1 chooses~$11$, the last vertex in~$\tau$.}
\hfill
\drawforestpanel
  {6/0/3,7/-1.85/2,2/.25/2,5/1.95/2,
   8/-2.30/1,9/-1.40/1,3/-.23/1,1/.73/1,10/-1.40/0}
  {2,3,5,6,7,8,9,10}{1}
  {6/7/forest edge,6/2/forest edge,6/5/forest edge,7/8/forest edge,
   7/9/forest edge,2/3/forest edge,2/1/witness edge,9/10/forest edge}
  {Step~3 chooses~$2$.}

\par\medskip
\drawforestpanel
  {6/-1.05/3,7/-1.65/2,5/-.45/2,8/-2.18/1,9/-1.12/1,
   10/-1.12/0,3/.95/3,1/1.95/3}
  {3,5,6,7,8,9}{1,10}
  {6/7/forest edge,6/5/forest edge,7/8/forest edge,7/9/forest edge,
   9/10/witness edge}
  {Step~4 chooses~$9$.}
\hfill
\drawforestpanel
  {6/-2/2,8/-1/2,3/0/2,1/1/2,10/2/2,5/-2/1}
  {6,8}{1,3,5,10}
  {6/5/witness edge}
  {Step~6 chooses~$6$.}

  \caption{(a) An interval representation. (b) The first, middle, and final
    orderings $\tau,\pi,\pi^+$ from Figure~\ref{fig:alg-main}. Brackets
    enclose tied sets with at least two vertices, omitting the full vertex
    set. (c)--(f) The forests at the tied steps of the middle sweep.
    A node's parent is its earliest unvisited neighbor preceding it in~$\tau$.
    Shading marks the tied set, and each thick edge witnesses the choice of its shaded endpoint.
    Removing $4$ at step~2 changes the parent of $10$ from $4$ to $9$.
  }
  \label{cert:fig:the-graph}
\end{figure}

\paragraph{Why the final \textsc{lbfs}$^+$ sweep works.}
The final \textsc{lbfs}$^+$ sweep breaks each tie by choosing the vertex latest in the middle ordering.  In Figure~\ref{cert:fig:the-graph}, after the final sweep visits $1,2,3,4$, the vertices $5,6,7,8,9$ are tied.  The next clique along the path from left to right introduces the block $\{5,6\}$.  The other three vertices first appear in later cliques.  Vertex $5$ comes last among these five in the middle ordering, so the final sweep chooses $5$.  Its only unvisited neighbor is $6$, which comes next and completes the block.  The clique-path criterion characterizes exactly when this tie-breaking rule completes each block before moving to the next.  The final sweep produces an interval ordering exactly when its reference ordering meets the tie-breaking condition defined in Section~\ref{sec:final-sweep} (Theorem~\ref{thm:final-sweep-criterion}).

Figure~\ref{cert:fig:the-graph} illustrates how the middle sweep sets these priorities by controlling the first choice from each tied set, called anchored orderings in Section~\ref{sec:well-anchored}.  On interval graphs, the $+$ sweep of every anchored ordering follows a clique path (Lemma~\ref{lem:correctness-prime}).

\begin{figure}[ht]
  \centering
  \begin{tikzpicture}[font=\small]
    \draw[fill=gray!8] (0,0) ellipse (3.15cm and 1.8cm);
    \draw[fill=blue!8] (0,-.34) ellipse (2.69cm and 1.17cm);
    \draw[fill=blue!19] (0,-.73) ellipse (2.18cm and .60cm);
    \draw[Maroon,dashed,semithick] (0,-.98) ellipse (1.67cm and .26cm);
    \node[align=center] at (0,1.19) {Meet the clique-path criterion};
    \node at (0,.21) {Anchored \textsc{lbfs} orders};
    \node at (0,-.42) {\textsc{lbfs}$^{\mathrm{e}}$ orders};
    \node[Maroon] at (0,-.98) {\textsc{lbfs}$^{\uparrow}$ orders};
  \end{tikzpicture}
  \caption{Reference orderings of a fixed interval graph.
    The outer region consists of orderings that satisfy the tie-breaking condition for some clique path; \textsc{lbfs}$^{\mathrm{e}}$ uses an \textsc{lbfs} reference, while \textsc{lbfs}$^{\uparrow}$ uses an \textsc{lbfs}$^+$ reference.  Each containment can be strict.}
  \label{fig:criterion-and-certification}
\end{figure}
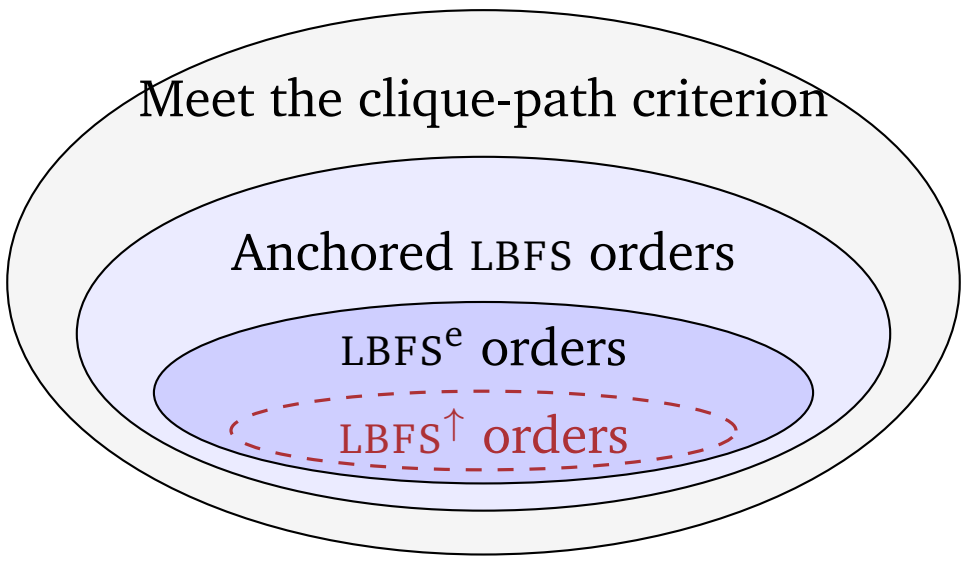

Figure~\ref{fig:criterion-and-certification} compares the possible reference orderings for the final sweep.  The upward sweep \textsc{lbfs}$^\uparrow$ is the third sweep of the four-sweep algorithm of Li and Wu~\cite{li-14-lbfs-interval-recognition}.
Appendix~\ref{sec:limits-anchoredness} gives examples separating the four sets.

\begin{theorem}\label{cert:thm:certifier}
Given a graph~$G$, three \textsc{lbfs} sweeps and~$O(n+m)$ total work produce an interval model if $G$ is interval, and an induced hole or Lekkerkerker--Boland graph otherwise.  The returned certificate can also be checked independently in~$O(n+m)$ time.
\end{theorem}

\paragraph{The three sweeps.}
Figure~\ref{fig:alg-main} summarizes the complete certifying algorithm.  The accompanying Java implementation is available on \href{https://github.com/yixincao/interval-graph-recognition}{GitHub}.

\begin{figure}[ht!]
  \centering 
  \begin{tikzpicture}
    \path (0,0) node[text width=.85\textwidth, inner sep=10pt] (a) {
      \begin{minipage}[t]{\linewidth}
        \small\begin{tabbing}
          Output: \= \kill
          Input: \> A graph $G$.
          \\
          Output: \> an interval model if $G$ is an interval graph;\\
          \> an induced hole or Lekkerkerker--Boland graph otherwise.
        \end{tabbing}        

        \small\begin{tabbing}
          AAA\=Aaa\=aaa\=Aaa\=MMMMMMAAAAAAAAAAAAA\=A \kill
          1.\> $\tau\leftarrow\textsc{lbfs}(G)$; \\
          2.\> $\pi\leftarrow\textsc{lbfs}^{\mathrm{e}}(G,\tau)$; \\
          3.\> $\pi^+\leftarrow\textsc{lbfs}^{+}(G,\pi)$; \\
          4.\> \textbf{if} $\pi^+$ is an interval ordering \textbf{then return} an interval model; \\
          5.\> \textbf{if} $G$ is not chordal \textbf{then return} a hole; \\
          6.\> find an \textsc{at} using $G,\pi,\pi^+$ and return the induced \\
            \> Lekkerkerker--Boland graph extracted from it.
        \end{tabbing}
      \end{minipage}
    };
    \draw[draw=gray!60] (a.north west) -- (a.north east) (a.south west) -- (a.south east);
  \end{tikzpicture}
  \caption{Outline of our certifying algorithm for recognizing interval graphs.}
  \label{fig:alg-main}
\end{figure}

At any step of \textsc{lbfs}, the vertices tied for the next choice form a \emph{snapshot}.  Each previously visited vertex is adjacent to all or none of the vertices in a snapshot.  A module has this property for every outside vertex.

The middle sweep, \textsc{lbfs}$^{\mathrm{e}}$, uses the first ordering~$\tau$ to maintain a forest on the unvisited vertices.  It can choose any vertex of the current snapshot that has a forest edge to an unvisited vertex outside the snapshot.  If no such edge exists, it chooses the vertex latest in~$\tau$.  On chordal graphs, this rule gives an anchored ordering (Lemma~\ref{lem:exposure-sweep}).  In Figure~\ref{cert:fig:the-graph}(c), the initial snapshot contains every vertex, so the middle sweep starts at $11$, the last vertex of $\tau$.  At the subsequent ties, the forest edges $2$--$1$, $9$--$10$, and~$6$--$5$ witness the choices of $2$, $9$, and~$6$, respectively.

\paragraph{Negative certificates.}
If the proposed ordering fails verification, we first test chordality and return a hole when the input is not chordal.  Henceforth suppose that the input is chordal.  The last two orderings guide the extraction of an asteroidal triple and then a Lekkerkerker--Boland graph in linear time.  Write $\pi^+=\langle v_1,\ldots,v_n\rangle$, let $t$ be the first position where the interval-ordering property fails, and put $G_i=G[\{v_1,\ldots,v_i\}]$.  The prefix $G_{t-1}$ has an interval representation supplied by the ordering.

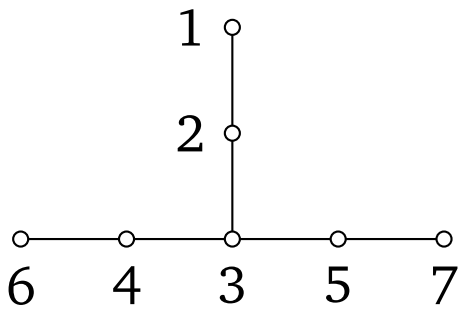
\begin{figure}[ht!]
  \centering\small

  \begin{tikzpicture}[scale=.7]\small
    \draw (-2, 0) -- (2, 0) (0, 0) -- (0, 2);
    \foreach[count=\i from 3] \n in {6, 4, 3, 5, 7} 
    \node[empty vertex, "$\n$" below] (v\i) at (\i - 5, 0) {};
    
    \foreach \i in {1, 2} {
      \node[empty vertex, "$\inteval{3-\i}$" left] (v\i) at (0, \i) {};
    }
    \node at (6, 1.) {
      \begin{minipage}{.5\textwidth}
        \[\begin{aligned}
          \tau:  6, 4, 3, [2, 5], 1, 7.
          \\
          \pi:  7, 5, 3, [4, 2], 6, 1.
          \\
          \pi^{+}:  1, 2, 3, [4, 5], \error{6}, 7.
        \end{aligned}
      \]
    \end{minipage}
  };
\end{tikzpicture}
\caption{The final ordering first fails the interval-ordering test
at vertex~$6$. The first six vertices still induce an interval graph.}
\label{cert:fig:long-claw}
\end{figure}

When the procedure finds an asteroidal triple in~$G_t$, we compute shortest paths between its pairs of vertices, each avoiding the third vertex's neighborhood.  All path vertices other than $v_t$ lie in the interval graph $G_{t-1}$.  We use their intervals to trim the paths to a Lekkerkerker--Boland graph.  The trimming can replace vertices of the original triple.

The main difficulty is that $G_t$ may itself be an interval graph, as shown in Figure~\ref{cert:fig:long-claw}.
In that case, the earlier ordering~$\pi$ guides the search for a third vertex beyond the prefix.

\paragraph{Sweep bounds and limitations.}
We complement this algorithm with lower bounds for two sweeps under restricted access to the input graph.  Can a single sweep produce a reference ordering that meets the clique-path criterion? Could a different \textsc{lbfs} tie-breaking rule serve as the final sweep? The number of sweeps depends on the information available to the search.  An interval representation, for example, already gives an interval ordering by sorting its left endpoints.  Appendix~\ref{sec:lbfs-limits} therefore specifies two access models.  In the first, a prepass with full access to the labeled graph chooses the starting vertex of an \textsc{lbfs}, and the final sweep is \textsc{lbfs}$^+$.  In the second, the final sweep receives a prescribed first \textsc{lbfs} ordering and may choose any unvisited vertex at each step.  In each model the restricted sweep knows the labeled degrees and learns a vertex's neighborhood when it visits that vertex.  Both models admit finite obstructions (Propositions~\ref{prop:degree-aware-two-sweep-lower-bound} and~\ref{prop:degree-aware-final-sweep}).  Even given the graph up to isomorphism, success with constant probability on the hard instances requires a linear combined budget of graph-dependent information, neighborhood probes, and vertex moves in either model (Theorem~\ref{thm:two-sweep-information}).  The information budget includes what the prepass conveys to the restricted sweep.

We also determine the worst-case number of ordinary sweeps.  The process starts with an arbitrary \textsc{lbfs} and uses only \textsc{lbfs}$^+$ thereafter.  The worst case is one sweep on three vertices, two on five vertices, and $\lceil n/2\rceil$ at all other orders (Theorem~\ref{prop:repeated-plus-bound}, Propositions~\ref{prop:repeated-plus-small} and~\ref{prop:repeated-plus-tight}, and Corollary~\ref{cor:repeated-plus-even}).  The upper bound sharpens the $n$-sweep bound of Dusart and Habib~\cite[Theorem~4.13]{dusart-17-cocomparability-recognition} for reaching a cocomparability ordering.  For that class, only $n=3$ is exceptional.

\paragraph{Journal version.}
This paper is the journal version of Cao's analysis~\cite{cao-21-interval-recognition} of the four-sweep algorithm of Li and Wu~\cite{li-14-lbfs-interval-recognition} and of our certifying version of that algorithm~\cite{li-26-certifying-recognition}.
Cao simplified the correctness proof and made the role of modules explicit.
The exposure sweep introduced here replaces the two middle sweeps with one. It takes any \textsc{lbfs} ordering as its reference and produces an anchored ordering on every chordal graph.
We adapt the earlier certificate-extraction steps to the last two orderings of the three-sweep algorithm.

\paragraph{Organization of the paper.}
Section~\ref{sec:lbfs} introduces the search properties and ends with a unit interval warm-up in Section~\ref{sec:uig-warmup}.  Section~\ref{sec:algorithm} proves the three-sweep recognition algorithm, and Section~\ref{sec:chordal-structure} develops the structural tools for certification.  Sections~\ref{sec:certification} and~\ref{cert:sec:minimal} give the certification procedure and certificate extraction.  Section~\ref{sec:implementation} analyzes the running time, and Section~\ref{sec:conclusion} discusses further questions.  Appendix~\ref{sec:uig} supplies the proofs for the unit interval warm-up, which covers Corneil's three-sweep recognition algorithm~\cite{corneil-04-recognize-uig} and a two-sweep test using minimum-degree tie breaking.  Appendix~\ref{sec:limits-anchoredness} compares anchored orderings and sweep outputs.  Appendix~\ref{sec:repeated-sweeps} gives the sharp bound for repeated $+$ sweeps, and Appendix~\ref{sec:lbfs-limits} gives the two-sweep lower bounds.  Appendix~\ref{sec:interval-degree-sequence} describes the degree encoding along a clique path.

We recommend Appendix~\ref{sec:uig} as a worthwhile warm-up before Section~\ref{sec:algorithm}.  True twins in this case play a role analogous to that of modules in the general interval case.  The proofs are in the appendix because of their length.  The main argument can also be read independently.

\section{Preliminaries}\label{sec:lbfs}

An \emph{ordering} $\sigma$ of $V(G)$ is a bijection from $V(G)$ to $\{1,\ldots,n\}$.  We write $u<_\sigma v$ when $\sigma(u)<\sigma(v)$, and identify $\sigma$ with the sequence of vertices in that order.  For $S\subseteq V(G)$, its restriction (or \emph{sub-ordering}) $\sigma|_S$ is the ordering of $S$ that preserves these comparisons.  For any ordering~$\sigma$ and any vertex~$v$, its earlier neighbors are denoted by
\[
  N_\sigma(v)=\{u\in N(v)\mid u<_\sigma v\}.
\]

\subsection[Interval graph basics]{Interval graphs, clique paths, and interval orderings}
\label{sec:interval-basics}
An \emph{interval representation} of~$G$ assigns an interval $I(v)$ to each vertex~$v$.  All intervals are closed, and we allow zero-length intervals.  Figure~\ref{fig:bfs-example} gives an example.  If for each of $n$ (not necessarily distinct) left endpoints of the $n$ intervals, we take the set of vertices whose intervals contain this point, then we end with $n$ cliques.  We leave it to the reader to verify that they include all the maximal cliques of~$G$.  If we list the distinct maximal cliques from left to right, sorted by the endpoints that we use to define these cliques, then we can see that for any $v\in V(G)$, the maximal cliques containing $v$ appear consecutively.  We call such a linear arrangement of the maximal cliques a \emph{clique path} of~$G$.  On the other hand, given a clique path $\langle K_{1}, K_{2}, \ldots, K_{\ell}\rangle$ for an interval graph~$G$ with $\ell$ maximal cliques, for each vertex~$v$ we can define an interval $[\lp(v), \rp(v)]$, where $\lp(v)$ and $\rp(v)$ are the indices of the first and, respectively, last maximal cliques containing $v$.  One may easily see that they define an interval representation for $G$; see, e.g., Figure~\ref{fig:bfs-example}.  Therefore, a graph~$G$ is an interval graph if and only if $G$ has a clique path.  As a consequence of this construction, every interval graph admits an interval representation in which all the endpoints are integers between $1$ and~$n$.  One may note that an interval $I(v)$ obtained in this way has length zero if and only if $v$ is simplicial.

Yet another characterization of interval graphs is through vertex orderings.  Order the vertices as $\langle v_1,\ldots,v_n\rangle$ by nondecreasing left endpoints.  If $v_i$ and~$v_k$ are adjacent and $i<k$, the right endpoint of $I(v_i)$ is at least the left endpoint of $I(v_k)$.  For each $i<j<k$, the left endpoint of $I(v_j)$ lies between the left endpoints of $I(v_i)$ and~$I(v_k)$, so it belongs to $I(v_i)$.  Thus $v_iv_k\in E(G)$ implies $v_iv_j\in E(G)$ for every $i<j<k$.  An ordering of $V(G)$ having this property is called an \emph{interval ordering} of~$G$ \cite{ramalingam-88-domination-interval-graphs}.  On the other hand, it is also easy to derive an interval representation from an interval ordering~$\sigma$, by setting $I(v_i)=[i,r_i]$, where
\[
  r_i=\max(\{i\}\cup\{j:v_iv_j\in E(G)\}).
\]
Therefore, interval representations, clique paths, and interval orderings (equipped with the index of the last neighbor of each vertex) are essentially equivalent, and they can be transformed into each other without explicitly building the graph.  The direct relation between a clique path and an interval ordering is established in Theorem~\ref{thm:ordering-path}, where it leads to the criterion for the final sweep.  However, one should be careful that both interval representations and clique paths have reflection symmetry, while the reversal of an interval ordering is not an interval ordering in general.  The interval ordering corresponding to the mirror image of an interval representation is the ordering of right endpoints, in non-increasing order; e.g., $\langle 2, 8, 6, 7, 4, 5, 3, 1\rangle$ for the graph in Figure~\ref{fig:bfs-example}.

The defining condition can also be expressed in terms of consecutive vertices.
\begin{proposition}[Interval-ordering test]\label{cert:lem:interval-ordering}
Let $G$ be a graph.  An ordering $\sigma=\langle v_1,\ldots,v_n\rangle$ of~$G$ is an interval ordering if and only if
\[
N_\sigma(v_i)\subseteq N[v_{i-1}]\qquad (2\le i\le n).
\]
This condition can be tested in~$O(n+m)$ time.
\end{proposition}
\begin{proof}
The defining interval-ordering condition gives the inclusion.  Conversely, suppose all inclusions hold.  If $j<k$ and~$v_jv_k$ is an edge, repeated application of the inclusions for $k,k-1,\ldots,j+2$ shows that $v_j$ is adjacent to every vertex between $v_j$ and~$v_k$.  Thus the defining condition holds.

For the time bound, first renumber the vertices according to $\sigma$.  We construct decreasingly sorted adjacency lists in linear time: initialize an empty list for each vertex, then scan $v_1,\ldots,v_n$ in this order, prepending $i$ to the list of every neighbor of $v_i$.  Put $r_i=\max(\{i\}\cup\{j:v_iv_j\in E(G)\})$.  The defining condition, and hence the stated inclusions, holds exactly when the entries greater than $i$ in the list for $v_i$ are
\[
  r_i,r_i-1,\ldots,i+1.
\]
This sequence is empty when $r_i=i$.  Checking these prefixes takes $O(n+m)$ time in total, since the lists contain $2m$ entries.
\end{proof}

For example, let $G$ be the graph in Figure~\ref{cert:fig:the-graph} and let $\sigma$ be the final ordering shown there.  In the decreasingly sorted adjacency lists below, each vertex is indexed by its position in~$\sigma$, and the underlined entries are the prefixes checked by the test.
\[
\begin{array}{c|l@{\qquad}c|l}
i&\text{list for }i&i&\text{list for }i\\\hline
1&\underline{2}&7&\underline{9,8},6,4,2\\
2&\underline{9,8,\ldots,3},1&8&7,4,2\\
3&\underline{4},2&9&\underline{10},7,4,2\\
4&\underline{11,10,\ldots,5},3,2&10&9,4\\
5&\underline{6},4,2&11&4\\
6&\underline{7},5,4,2&&
\end{array}
\]
Every list has the required prefix, so $\sigma$ passes the test.  For comparison, vertex~$7$ comes second in the first ordering $\tau$.  Its later neighbors $9,8,4,2$ have positions $7,6,4,3$ in~$\tau$, respectively.  The gap at position~$5$ makes $\tau$ fail the test.

\subsection[LBFS]{Lexicographic breadth-first search}

Breadth-first search (\textsc{bfs}) is arguably the simplest graph algorithm, and a backbone version, for a connected graph, can be described as follows.
\begin{itemize}
\item Initialize a queue whose only element is a starting vertex of the graph.
  \vspace*{-4pt}
\item While the queue is nonempty, dequeue a vertex~$v$ from the queue, and enqueue all the neighbors of $v$ that have not already been visited (i.e., enqueued by earlier steps).
\end{itemize}
In \textsc{bfs}, there is no specific order on visiting the unvisited neighbors of $v$.  The \emph{lexicographic breadth-first search} (\textsc{lbfs}) refines these choices using all previously visited vertices.  To compare two unvisited vertices with different sets of visited neighbors, consider the earliest visited vertex adjacent to exactly one of them, and give priority to its neighbor.  Vertices with identical sets of visited neighbors remain tied.
Consider the graph in Figure~\ref{fig:bfs-example} as an example.  A \textsc{bfs} from vertex $1$ can visit vertices $3$ through $8$ in any order.  The lexicographic rule excludes $4$, $5$, and~$6$ as last vertices.

Let $L_1$ and~$L_2$ be two different subsets of $\{1, 2, \ldots, n\}$.  We say that $L_1$ is \emph{lexicographically larger} than $L_2$ if the least element of their symmetric difference belongs to $L_1$.  For example, $\{1,2\}$ is lexicographically larger than both $\{1\}$ and $\{1,3,4\}$.

\begin{figure}[ht!]
  \centering 
  \begin{tikzpicture}
    \path (0,0) node[text width=.7\textwidth, inner sep=10pt] (a) {
      \begin{minipage}[t]{\linewidth}

        \small\begin{tabbing}
          AAA\=Aaa\=aaa\=Aaa\=MMMMMAAAAAAAAAAAA\=A \kill
          1.\> {\bf for each} $v\in V(G)$ {\bf do}  $\mathrm{label}(v) \leftarrow \varnothing$;
          \\
          2.\> {\bf for} $i = 1, \ldots, n$ {\bf do}
          \\
          2.1.\>\> $S\leftarrow$ unvisited vertices with the lexicographically largest label;
          \\
          2.2.\>\> $v\leftarrow$ any vertex in $S$;
          \\
          2.3.\>\> $\sigma(v)\leftarrow i$;
          \\
          2.4.\>\> \textbf{for each} unvisited neighbor $u$ of $v$ \textbf{do}  add $i$ to $\mathrm{label}(u)$;
          \\
          3.\> \textbf{return} $\sigma$.
        \end{tabbing}
      \end{minipage}
    };
    \draw[draw=gray!60] (a.north west) -- (a.north east) (a.south west) -- (a.south east);
  \end{tikzpicture}
  \caption{The procedure \textsc{lbfs}.}
  \label{fig:alg-lbfs}
\end{figure}

Proposition~\ref{cert:lem:interval-ordering} has the following consequence.
\begin{corollary}\label{prop:interval-is-lbfs}
  Every interval ordering of an interval graph~$G$ is an \textsc{lbfs} ordering of~$G$.
\end{corollary}
\begin{proof}
Let $\sigma=\langle v_1,\ldots,v_n\rangle$ be an interval ordering of~$G$.  For every $p<q$, repeated application of Proposition~\ref{cert:lem:interval-ordering} gives
\[
N(v_q)\cap\{v_1,\ldots,v_{p-1}\}\subseteq N_\sigma(v_p).
\]
Thus, after visiting $v_1,\ldots,v_{p-1}$, the label of every remaining vertex is contained in that of $v_p$.  Hence $v_p$ has a maximum label at every step, and~$\sigma$ is an \textsc{lbfs} ordering.
\end{proof}

Let $\sigma$ be an \textsc{lbfs} ordering.  The \emph{$v$-snapshot}, denoted by $S_\sigma(v)$ or $S(\sigma,v)$, is the maximum-label set just before the search visits $v$.  Equivalently,
\[
  S_\sigma(v)=\{u\in V(G)\mid v\le_\sigma u,
                         \ N_\sigma(v)\subseteq N(u)\}.
\]
Indeed, an unvisited vertex adjacent to all of $N_\sigma(v)$ has a label containing that of $v$; maximality of the latter label forces equality.  Thus the common label of the snapshot is $N_\sigma(v)$, which we also denote by $N_\sigma(S_\sigma(v))$.  There is one snapshot for each search iteration, and the first is $V(G)$.  Snapshots different from $V(G)$ are called \emph{proper}.  When listing \textsc{lbfs} orderings, we enclose proper snapshots of size at least two in square brackets.

\begin{proposition}\label{cert:lem:snapshot}
  Every snapshot of an \textsc{lbfs} ordering~$\sigma$ is contiguous in~$\sigma$.
\end{proposition}
\begin{proof}
Suppose $\sigma=\langle v_1,\ldots,v_n\rangle$, and let $p$ be any index.  If the maximum label at step $p$ is empty, all unvisited vertices belong to $S(\sigma,v_p)$, which is the full suffix.  For $q,r>p$ with $v_q\in S(\sigma,v_p)$ and $v_r\notin S(\sigma,v_p)$, let $v_i$ be the first visited vertex that distinguishes $v_p$ from $v_r$ at step $p$.  Since $v_p$ has the larger label, $v_i$ is adjacent to $v_p$ and hence to $v_q$.  This earlier label entry keeps $v_q$ ahead of $v_r$, so $q<r$.
\end{proof}

Rose et al.~\cite{rose-76-vertex-elimination} devised \textsc{lbfs} for the purpose of recognizing chordal graphs.  They showed that the last vertex of an \textsc{lbfs} ordering~$\sigma$ of a chordal graph~$G$ is always simplicial.  In an \textsc{lbfs}, the decision on which vertex to visit next solely depends on the visited ones, and thus for $i = 1, \ldots, n$, the sub-ordering of the first $i$ vertices in~$\sigma$ is an \textsc{lbfs} ordering of the subgraph induced by these vertices.  Therefore, if we remove vertices in the reverse of an \textsc{lbfs} ordering of a chordal graph, every vertex is simplicial when it is removed.\footnote{We number vertices from $1$ to $n$ in visiting order.  The original \textsc{lbfs} numbers them from $n$ to $1$, so increasing numbers give the elimination order.} Such a removal order is a \emph{perfect elimination ordering}.  It exists if and only if the graph is chordal~\cite{dirac-61-chordal-graphs}.  Note that a simplicial vertex~$v$ of a graph~$G$ is simplicial in~$G[U]$ for any $U$ containing $v$.
\begin{theorem}[The perfect elimination theorem \cite{rose-76-vertex-elimination}]
  \label{thm:peo}
  Let $G$ be a chordal graph, and let $\sigma$ be an \textsc{lbfs} ordering of~$G$.  For any subset $S\subseteq V(G)$, the last vertex of $\sigma|_{S}$ is simplicial in~$G[S]$.
\end{theorem}

We say that a vertex~$v$ of a graph~$G$ is an (\textsc{lbfs}) \emph{end vertex} of~$G$ if there exists an \textsc{lbfs} ordering~$\sigma$ of~$G$ such that $\sigma(v) = n$.  The key observation in \cite{rose-76-vertex-elimination} can be restated as that all end vertices of a chordal graph~$G$ are simplicial in~$G$.  The original success of \textsc{lbfs} thus crucially hinges on the end vertices.  The other direction of the perfect elimination theorem is not true in general; e.g., vertex $5$ in Figure~\ref{fig:bfs-example} is simplicial but cannot be the last vertex of any \textsc{lbfs} ordering of the graph.  On an interval graph~$G$, a stronger property of end vertices was observed by Simon~\cite[Lemma 16]{simon-91-interval}.  This property is also implicit in \cite{corneil-09-lbfs-strucuture-and-interval-recognition}, and another proof for it can be found in \cite[Corollary 4.23]{li-14-lbfs-interval-recognition}.

\begin{theorem}[The end vertex theorem \cite{simon-91-interval, li-14-lbfs-interval-recognition}]
  \label{lem:end-vertex}
  Let  $G$ be an interval graph.  For any end vertex~$v$ of~$G$, there exists a clique path such that $v$ is a simplicial vertex of the first maximal clique.
\end{theorem}

The converse is also true.  If $v$ is simplicial in the first maximal clique of a clique path, reverse the path and order vertices by their first clique in the reversed path, placing $v$ last.  This gives an interval ordering and hence, by Corollary~\ref{prop:interval-is-lbfs}, an \textsc{lbfs} ordering ending at $v$.

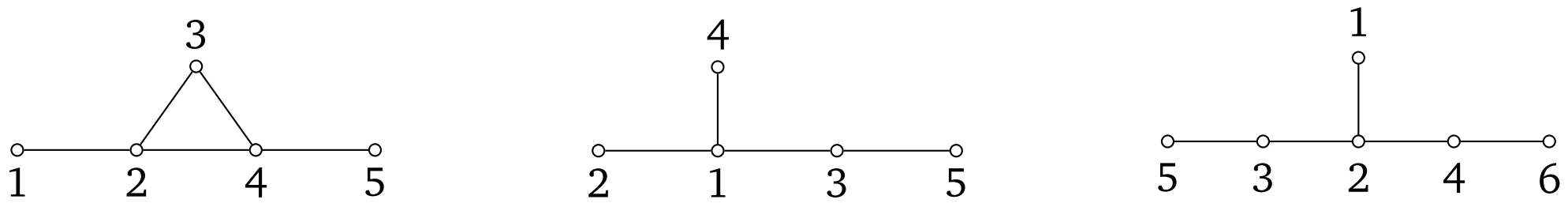
\begin{figure}[ht]
  \centering\small
  \begin{subfigure}[b]{.3\linewidth}
    \centering
    \begin{tikzpicture}[every node/.style={empty vertex}, yscale=.7]
      \foreach[count=\i] \n in {1, 2, 4, 5} {
        \node ["$\n$" below] (v\n) at (\i, 0) {};
      }
      \node["$3$"] (v3) at (2.5, 1) {};
      \draw (v1)--(v2)--(v4)--(v5) (v2)--(v3)--(v4);
    \end{tikzpicture}
    \caption{Bull}
    \label{fig:bull}
  \end{subfigure}
  \begin{subfigure}[b]{.3\linewidth}
    \centering
    \begin{tikzpicture}[every node/.style={empty vertex}, yscale=.7]
      \foreach[count=\i] \n in {2, 1, 3, 5} 
        \node ["$\n$" below] (v\n) at (\i, 0) {};
      \node["$4$"] (v4) at (2, 1) {};
      \draw (v2)--(v1)--(v3)--(v5) (v1)--(v4);
    \end{tikzpicture}
    \caption{Fork}
    \label{fig:module-fork}
  \end{subfigure}
  \begin{subfigure}[b]{.3\linewidth}
    \centering
    \begin{tikzpicture}[xscale=.8, yscale=.7]
      \draw (-2,0) -- (2,0) (0,0) -- (0,1);
      \foreach[count=\i from 3] \n in {5,3,2,4,6}
      \node[empty vertex, "$\n$" below] at (\i-5,0) {};
      \node[empty vertex, "$1$"] at (0,1) {};
    \end{tikzpicture}
    \caption{The E graph}
    \label{cert:fig:cor:a--z}
  \end{subfigure}
  \caption{Three interval graphs used throughout the paper.}
\end{figure}

An \emph{end interval} has the smallest left endpoint or the largest right endpoint in an interval representation.  By Theorem~\ref{lem:end-vertex}, every end vertex of an interval graph can be represented by an end interval.  The converse fails: vertices $2$ and~$4$ of the bull in Figure~\ref{fig:bull} can have end intervals, but neither is simplicial.  Gimbel's characterization of end intervals~\cite{gimbel-88-end-vertices} also shows that the degree-two vertex of an induced bull (vertex $3$ in the figure) cannot be an end vertex of an interval graph.

Two corollaries of the perfect elimination theorem are instrumental for the certification procedure in Section~\ref{sec:first-violation}.  For an \textsc{lbfs} ordering of a chordal graph, the first corollary restricts where the interval-ordering test of Proposition~\ref{cert:lem:interval-ordering} can fail.
\begin{corollary}\label{cert:lem:first-violation}
  Let~$\sigma=\langle v_1, v_2, \ldots, v_n\rangle$ be an \textsc{lbfs} ordering of a chordal graph~$G$.  If~$N_{\sigma}({v_{t}}) \not\subseteq N[v_{t-1}]$ for some~$t \in \{2,3, \ldots, n\}$, then~$v_{t}v_{t-1}\not\in E(G)$.
\end{corollary}
\begin{proof}
Let~$U = \{v_{1}, v_{2},\ldots, v_{t}\}$.  By the perfect elimination theorem (Theorem~\ref{thm:peo}),~$v_{t}$ is simplicial in~$G[U]$.  If~$v_{t}$ and~$v_{t-1}$ are adjacent, then~$N_{\sigma}(v_{t}) = N(v_{t})\cap U\subseteq N[v_{t-1}]$, contradicting the assumption.
\end{proof}

The second corollary characterizes chordality by the last vertices of induced paths.
\begin{corollary}\label{cert:cor:induced-path}
Let $\sigma$ be an \textsc{lbfs} ordering of a graph~$G$.  Then $G$ is chordal if and only if the last vertex in~$\sigma$ of every induced path is an endpoint of the path.
\end{corollary}
\begin{proof}
In a chordal graph, if an internal vertex of an induced path were last, its two path neighbors would be earlier and nonadjacent, contrary to Theorem~\ref{thm:peo}.  Conversely, if $G$ is not chordal, choose the last vertex of a hole in~$\sigma$.  Its two neighbors on the hole are earlier and nonadjacent.  They form an induced path with the chosen vertex as its internal vertex, violating the condition.
\end{proof}

\subsection{Modules}\label{sec:modules}

A subset $M\subseteq V(G)$ is a \emph{module} if each vertex outside $M$ is adjacent either to every vertex of $M$ or to none of them.  For example, $\{3,4,\ldots,7\}$ is a module of the graph in Figure~\ref{fig:bfs-example}.  A vertex outside a set is a \emph{splitter} of the set if it has both a neighbor and a nonneighbor in it.  Thus a module is precisely a set with no splitter.

\begin{proposition}[Modules and obstructions]\label{prop:modules-obstructions}
Let $M$ be a module of a graph~$G$.
\begin{enumerate}[label={\roman*)}]
\item An asteroidal triple of~$G$ meets $M$ in zero, one, or three vertices.
\item If $U\subseteq V(G)$ induces a Lekkerkerker--Boland subgraph and~$|U\cap M|>1$, then $U\subseteq M$.
\end{enumerate}
\end{proposition}

\begin{proof}
For (i), suppose an asteroidal triple contains $x,y\in M$ and~$z\notin M$.  Any $x$--$z$ path first leaves $M$ at a vertex complete to $M$, hence adjacent to $y$.  This contradicts the existence of an $x$--$z$ path avoiding $N[y]$.

For (ii), let~$X=U\cap M$, which is a module of~$G[U]$.  Let $T$ be the asteroidal triple of~$G[U]$ and choose a shortest avoiding path for each pair in~$T$.  These paths are induced.  By minimality of~$G[U]$, any three paths witnessing $T$ together cover $U$.

If $T\subseteq X$, every witness path stays in~$X$.  Its first vertex outside $X$ would be complete to $X$ and hence adjacent to the terminal it avoids.  Thus $U=X\subseteq M$.

Otherwise, (i) gives $|T\cap X|\le 1$.  Each path has an endpoint outside $X$, so orient it from such an endpoint.  If it enters $X$, the predecessor of its first vertex in~$X$ is complete to $X$.  A second vertex in~$X$ would therefore give a chord.  The same predecessor shows that a path avoiding a terminal in~$X$ cannot enter $X$.

Choose a representative $r\in X$, taking the terminal if $T\cap X\ne\varnothing$.  In each path that meets $X$, replace its sole vertex in~$X$ by $r$.  Uniform adjacency to $X$ preserves the path edges and avoidance of the third terminal.  The three paths now witness $T$ using only one vertex of $X$, contrary to minimality because $|X|>1$.
\end{proof}

The set $V(G)$ and all singleton vertex sets are modules, called \emph{trivial}.  A graph on four or more vertices is \emph{prime} if it contains only trivial modules.
The following observation of Hsu~\cite{hsu-95-recognition-cag} is behind Hsu and Ma's recognition algorithms for interval graphs~\cite{hsu-99-recognizing-interval-graphs}.\begin{theorem}[\cite{hsu-95-recognition-cag}]
  \label{thm:prime}
  A prime interval graph has a unique clique path, up to full reversal.
\end{theorem}

A pair of true twins forms a two-vertex module.  One can slightly strengthen Theorem~\ref{thm:prime} by weakening its condition to allow such modules.
\begin{corollary}\label{cor:prime}
  Let $G$ be an interval graph.  If every nontrivial module of~$G$ is a set of true twins, then $G$ has a unique clique path, up to full reversal.
\end{corollary}
\begin{proof}
Let $u,v$ be true twins.  Deleting $u$ gives a bijection between the maximal cliques of~$G$ and those of $G-\{u\}$: the inverse adds $u$ exactly to the cliques containing $v$.  This bijection preserves clique paths in both directions.  Delete all but one vertex of each true-twin class.  Any nontrivial module of the resulting graph would lift to a nontrivial module of~$G$ meeting distinct true-twin classes, contrary to the hypothesis.  The result is therefore prime if it has at least four vertices, and Theorem~\ref{thm:prime} applies.  For at most three remaining vertices the assertion follows directly.
\end{proof}

In any \textsc{lbfs} ordering~$\sigma$, the ordering of visiting vertices in a module~$M$ is decided by the module itself.  Since \textsc{lbfs} selects vertices by adjacencies, vertices in~$V(G)\setminus M$ have no impact on the ordering of vertices in~$M$.  Before the first vertex of~$\sigma|_{M}$ is visited, a snapshot either contains~$M$ as a subset, or is disjoint from~$M$.  The difference of labels of two vertices in~$M$, if any, is a subset of~$M$.  Therefore,~$\sigma|_{M}$ is an \textsc{lbfs} ordering of~$G[M]$.  (We remark that vertices in~$M$ are not necessarily consecutive in~$\sigma$.) For chordal graphs, the restriction principle also applies to a snapshot of another search, and then to any module within it.
\begin{theorem}[Chordal \textsc{lbfs} theorem \cite{corneil-09-lbfs-strucuture-and-interval-recognition}]
  \label{cert:thm:chordal-lbfs}\label{thm:chordal-lbfs}
  Let $G$ be chordal, let $S$ be a snapshot of an \textsc{lbfs} ordering of~$G$, and let $M$ be a module of $G[S]$.  For every \textsc{lbfs} ordering~$\sigma$ of~$G$, the restriction $\sigma|_M$ is an \textsc{lbfs} ordering of $G[M]$.
\end{theorem}
Taking $M=S$ gives the restriction to a snapshot.  From there, the restriction to $M$ follows by applying the module argument within $G[S]$.

\paragraph{Snapshots as modules of prefixes.}
Let $\sigma=\langle v_1,\ldots,v_n\rangle$ be an \textsc{lbfs} ordering, and let $G_t=G[\{v_1,\ldots,v_t\}]$.  If the snapshot at step $p$ contains $v_t$, then its intersection with $V(G_t)$ is the suffix $\{v_p,\ldots,v_t\}$ by Proposition~\ref{cert:lem:snapshot}.  Every vertex before $v_p$ is adjacent to all or none of this suffix, since its vertices have identical labels at step $p$.  Thus the suffix is a module of $G_t$.  In particular, the last snapshot containing $v_t$ before $v_t$ is visited, if one exists, gives a module in this way.  This observation motivates our use of modules: vertices that the search cannot distinguish on entry to a snapshot may still be distinguished by a splitter outside the prefix.

\paragraph{Substituting modules.}
Modules play a role in interval graphs analogous to that of true twins in unit interval graphs.  A clique module consists of true twins.

If a module~$M$ in a chordal graph is not a clique, then $N(M)$ is a clique.  Otherwise two nonadjacent vertices of $M$ and two nonadjacent vertices of $N(M)$ would induce a $4$-cycle.

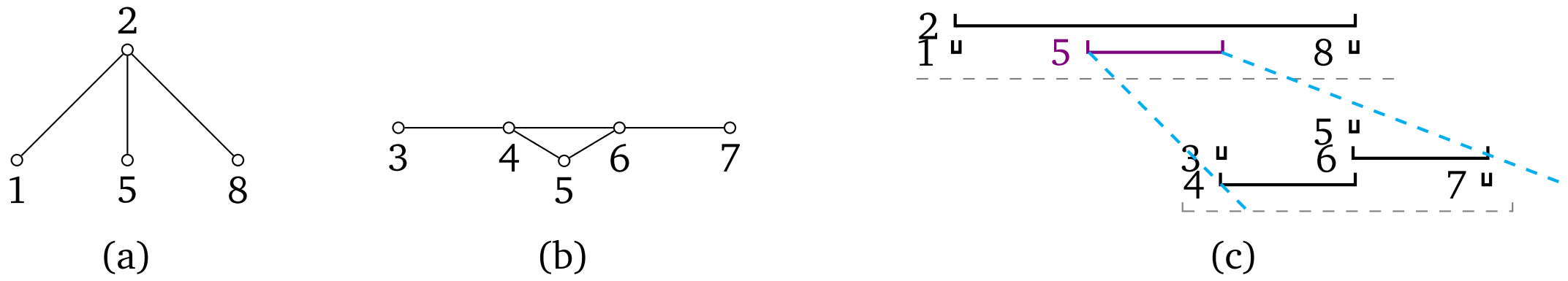
\begin{figure}[ht]
  \centering\small
  \begin{subfigure}[b]{.19\linewidth}
    \centering
    \begin{tikzpicture}[every node/.style={empty vertex}, scale=1]
      \node ["$2$"] (v0) at (2, 2) {};
      \foreach[count=\i] \j in {1, 5, 8} {
        \node ["$\j$" below] (v\j) at (\i, 1) {};
        \draw (v\j)-- (v0);
      }
    \end{tikzpicture}
    \caption{}
  \end{subfigure}
  \quad
  \begin{subfigure}[b]{.25\linewidth}
    \centering
    \begin{tikzpicture}[every node/.style={empty vertex}, scale=1]
      \foreach[count=\i from 2] \j in {3, 4, 6, 7} {
        \node ["$\j$" below] (v\j) at (\i, 1) {};
      }
      \node["$5$" below] (w) at (3.5, 0.7) {};
      \draw (v3)-- (v4)-- (v6)-- (v7) (v6)-- (w)--(v4);
    \end{tikzpicture}
    \caption{}
  \end{subfigure}
  \begin{subfigure}[b]{.5\linewidth}
    \centering
    \begin{tikzpicture}[scale=1.2]
      \begin{scope}[every path/.style={{|[right]}-{|[left]}}]
        \foreach \l/\r/\y/\i/\c in {-.02/.02/1/1/, 0/3/2/2/,
          1/2/1/5/violet, 2.98/3.02/1/8/}{
          \draw[\c, thick] (\l-.02, \y/5) node[left] {$\i$} to (\r+.02, \y/5);
        }
      \end{scope}
      \begin{scope}[every path/.style={{|[right]}-{|[left]}}, shift = {(1, -1)}]
        \foreach[count=\i from 3] \l/\r/\y/\c in {
          0.98/1.02/2/, 1/2/1/, 1.98/2.02/3/, 2/3/2/,
          2.98/3.02/1/}{
          \draw[\c, thick] (\l-.02, \y/5) node[left] {$\i$} to (\r+.02, \y/5);
        }
        \draw[dashed, gray] (.7, 0) -- (3.2, 0);
      \end{scope}
      \draw[dashed, gray] (-.3, 0) -- (3.3, 0);

      \draw[dashed, thick, cyan] (1, 0.2) -- (2.2, -1) (2, 0.2) -- (4.6, -.8);
    \end{tikzpicture}
    \caption{}
  \end{subfigure}
  \caption{(a) $G'$; (b) $G[M]$; and (c) interval representations for $G'$ (above) and $G[M]$ (below).}
  \label{fig:module-models}
\end{figure}

Fix $v\in M$ and let $G'=G-(M\setminus\{v\})$.  If $M$ is a clique, then $G$ is interval exactly when $G'$ is interval, since every vertex of $M$ can use the same interval as $v$.  For a non-clique module, $G$ is interval exactly when $G'$ and~$G[M]$ are interval and~$N(M)$ is a clique~\cite{hsu-99-recognizing-interval-graphs}.  Necessity follows from chordality and heredity.  For sufficiency, $v$ is simplicial in~$G'$.  In a clique path of $G'$, replace its unique clique $N_{G'}[v]$ with the sequence of cliques $N(M)\cup L$, where $L$ runs through a clique path of $G[M]$.  Every vertex still occurs consecutively, and these are the maximal cliques of~$G$.  Figure~\ref{fig:module-models} illustrates substitution in an interval model for the graph in Figure~\ref{fig:bfs-example}, with $M=\{3,4,\ldots,7\}$ and $v=5$.

Modules and \textsc{lbfs} are closely related.\footnote{The module algorithms of Hsu and Ma~\cite{hsu-99-recognizing-interval-graphs} for chordal graphs and Tedder et al.~\cite{tedder-08} for general graphs both use \textsc{lbfs}.} Let $\sigma$ be an \textsc{lbfs} ordering of~$G$.  As above, $\sigma|_M$ is an \textsc{lbfs} ordering of $G[M]$.  Let $G'$ keep only the first vertex~$v$ of $\sigma|_M$ as the representative of $M$.  If vertices in~$M$ distinguish two outside vertices, then $v$ is the first to do so.  Thus $\sigma|_{V(G')}$ is an \textsc{lbfs} ordering of $G'$.

\begin{remark}
Suppose $G$ is chordal, $M$ is consecutive in the \textsc{lbfs} ordering~$\sigma$, and both $\sigma|_M$ and $\sigma|_{V(G')}$ are interval orderings.  Then $\sigma$ is an interval ordering.  Indeed, a violating triple wholly inside or outside $M$ would persist in a restriction.  A triple meeting $M$ once would persist in~$G'$ after replacing that vertex by $v$.  For a triple meeting $M$ twice, consecutiveness puts those two vertices first or last.  Uniform adjacency rules out a violation if they are last.  If they are first, the third vertex would have two nonadjacent earlier neighbors, contrary to Theorem~\ref{thm:peo}.

The fork in Figure~\ref{fig:module-fork} shows why consecutiveness matters.  For $M=\{2,4\}$ and the \textsc{lbfs} ordering $\langle1,2,3,4,5\rangle$, the restrictions $\langle2,4\rangle$ and $\langle1,2,3,5\rangle$ are interval orderings.  The full ordering has the violating triple $(3,4,5)$ because $3$ sees $5$ and misses $4$.
\end{remark}

\subsection[LBFS+]{Lexicographic breadth-first search plus}
Let us use the bull to motivate our first variation of \textsc{lbfs}.  By Theorem~\ref{lem:end-vertex} and the observation about the degree-two vertex, every \textsc{lbfs} of the bull ends at a leaf, either $1$ or~$5$.  These two starting vertices give complementary information.  An \textsc{lbfs} starting at $1$ visits $2$ and then reaches the snapshot $\{3,4\}$.  From this end, vertices $3$ and~$4$ tie.  From the other end, every \textsc{lbfs} starting at $5$ visits $4$ before $3$.  Reversing this comparison suggests choosing $3$ at the tie from $1$.

Instead of running \textsc{lbfs} twice from different ends, Simon~\cite{simon-91-interval} proposed a new procedure.  Apart from the graph~$G$, the procedure \textsc{lbfs}$^{+}(G, \sigma)$ takes an \textsc{lbfs} ordering of~$G$ as input, and it replaces step~2.2 of procedure \textsc{lbfs} (Figure~\ref{fig:alg-lbfs}) by

\begin{itemize}
\item[2.2.] $\quad v\leftarrow$ the last vertex of $\sigma|_{S}$;
\end{itemize}
The same tie rule defines $\textsc{lbfs}^{+}(G,\sigma)$ for an arbitrary vertex ordering~$\sigma$, as used in Theorem~\ref{thm:final-sweep-criterion}.  When we call an output an \emph{\textsc{lbfs}$^{+}$ ordering} in the structural lemmas, its tie-breaking input $\sigma$ is itself required to be an \textsc{lbfs} ordering.

We usually use $\sigma^{+}$ to denote the output of $\textsc{lbfs}^{+}(G, \sigma)$.  Unlike the \textsc{lbfs} itself, which may output different ordering dependent on the vertex selection in step~2.2, an \textsc{lbfs}$^{+}$ ordering is unique for any given \textsc{lbfs} ordering~$\sigma$.  For example, if $\sigma = \langle 1, 2, \ldots, 8\rangle$ for the graph in Figure~\ref{fig:bfs-example}, then $\sigma^{+}$ has to be $\langle 8, 2, 7, 6, 5, 4, 3, 1\rangle$.  Indeed, for a complete graph, any ordering~$\sigma$ is a valid \textsc{lbfs} ordering, while $\sigma^{+}$ has to be the full reversal of $\sigma$ because every snapshot of $\sigma^{+}$ consists of all the unvisited vertices.

For any graph~$G$ and any \textsc{lbfs} ordering~$\sigma$ of~$G$, the first snapshot of $\sigma^{+}$ is $V(G)$, and thus its first vertex is the last vertex of $ \sigma|_{V(G)}=\sigma$, i.e., the end vertex of $\sigma$.  Corneil et al.~\cite{corneil-09-lbfs-strucuture-and-interval-recognition, corneil-10-end-vertices-lbfs} characterized end vertices of \textsc{lbfs}$^{+}$ orderings of an interval graph.

\begin{lemma}[The flipping lemma \cite{corneil-09-lbfs-strucuture-and-interval-recognition, corneil-10-end-vertices-lbfs}]
  \label{lem:flipping}
  Let $G$ be an interval graph.  A vertex~$z$ is an end vertex if and only if for any \textsc{lbfs} ordering~$\sigma$ of~$G$ with $\sigma(z) = 1$, the ordering $\textsc{lbfs}^{+}(G, \sigma)$ ends with $z$.
\end{lemma}

The two-sweep characterization also applies locally, even when only the restricted graph is known to be interval.
\begin{lemma}\label{lem:localized-return}
Let $G$ be chordal, let $\sigma$ be an \textsc{lbfs} ordering, and let $\sigma^+=\textsc{lbfs}^{+}(G,\sigma)$.  If $S$ is a snapshot of $\sigma^+$ and~$M$ is a nonempty module of $G[S]$, then $\sigma|_M$ is an \textsc{lbfs} ordering of $G[M]$ and
\[
\sigma^+|_M=\textsc{lbfs}^{+}(G[M],\sigma|_M).
\]
If $G[M]$ is interval and~$x$ is the first vertex of $\sigma|_M$, then $x$ is an end vertex of $G[M]$ if and only if $\sigma^+|_M$ ends with $x$.
\end{lemma}
\begin{proof}
The chordal \textsc{lbfs} theorem gives the first assertion.  At entry into $S$, its vertices have identical labels from vertices outside $S$.  By Proposition~\ref{cert:lem:snapshot}, the vertices of $S$ are consecutive in~$\sigma^+$, so no outside vertex updates their labels during this traversal.  The internal label comparisons and the $+$ tie rule therefore give
\[
\sigma^+|_S=\textsc{lbfs}^{+}(G[S],\sigma|_S).
\]
Vertices of $S\setminus M$ update all labels in~$M$ uniformly, so restriction to the module~$M$ preserves this identity.  The final assertion is Lemma~\ref{lem:flipping} applied to $G[M]$ and $\sigma|_M$.
\end{proof}
Taking $S=V(G)$ gives the same conclusions for every module of~$G$.  The snapshot in the lemma belongs to the output ordering $\sigma^+$.  For a snapshot of the input ordering~$\sigma$, the restriction identity can fail.

\subsection[Unit interval warm-up]{A warm-up on unit interval graphs}
\label{sec:uig-warmup}

A \emph{unit interval graph} has a representation by intervals of equal length.  A \emph{proper interval representation} permits equal intervals and excludes strict containment.  The two models describe the same class of graphs~\cite{roberts-69-indifference-graphs}.  Their common ordering property gives a concrete target for the search.  An \emph{umbrella ordering} is an ordering in which $u<v<w$ and $uw\in E(G)$ imply both $uv,wv\in E(G)$.  When intervals have equal length, their left and right endpoints occur in the same order.  Thus if two intervals intersect, each interval between them meets both.  Conversely, an umbrella ordering admits a unit interval model~\cite{looges-93-greedy-algorithms-uig}.  The umbrella condition is symmetric under reversal, so it can be checked by applying the interval-ordering test of Proposition~\ref{cert:lem:interval-ordering} in both directions.

\paragraph{What the two ends reveal.}
A connected unit interval graph has a unique clique path up to reversal (Theorem~\ref{thm:unique-clique-path}).  In a chosen orientation, an umbrella ordering sorts vertices by their first clique, then by their last clique within each first-clique block.  Vertices with both indices equal are true twins.  An \textsc{lbfs} from a simplicial vertex of the first clique visits the blocks consecutively in path order.  After the starting vertex, each maximum-label tie is confined to a single block (Lemma~\ref{lem:uig-snapshot}).  The label separating consecutive blocks comes from a vertex that has already been visited and whose last clique is the current one.  Its label reaches the whole block and stops before the next.  The prescribed simplicial vertex plays this role in the first clique.

A search from the opposite end encounters the last cliques in reverse order.  Its visit order therefore contains the information needed to settle ties within a first-clique block on the return sweep.

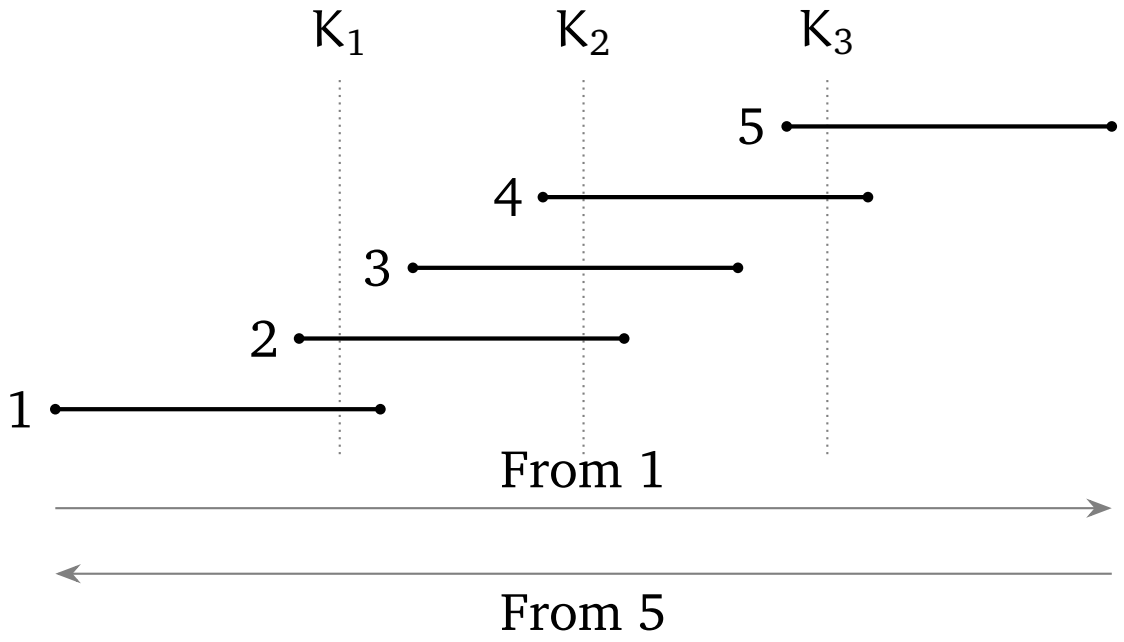
\begin{figure}[ht!]
  \centering
  \begin{tikzpicture}[x=2.15cm,y=.85cm,every node/.style={font=\small}]
    \foreach \pos/\clique in {.875/1,1.625/2,2.375/3}
      \draw[gray,densely dotted] (\pos,.2) -- (\pos,3.15)
        node[above,black] {$K_{\clique}$};
    \foreach \v/\leftend/\rightend/\row in
        {1/0/1/.55,2/.75/1.75/1.1,3/1.1/2.1/1.65,
         4/1.5/2.5/2.2,5/2.25/3.25/2.75} {
      \draw[thick] (\leftend,\row) -- (\rightend,\row);
      \fill (\leftend,\row) circle[radius=1pt] node[left] {$\v$};
      \fill (\rightend,\row) circle[radius=1pt];
    }
    \draw[-{Stealth},gray] (0,-.22) -- (3.25,-.22)
      node[midway,above,black] {From $1$};
    \draw[-{Stealth},gray] (3.25,-.73) -- (0,-.73)
      node[midway,below,black] {From $5$};
  \end{tikzpicture}
  \caption{A unit interval model of the bull, with vertices numbered by
    increasing left endpoint. The dotted lines
    mark its three maximal cliques.}
  \label{fig:bull-unit-model}
\end{figure}

The bull in Figure~\ref{fig:bull} illustrates this exchange of information.  Figure~\ref{fig:bull-unit-model} shows its clique path $\langle\{1,2\},\{2,3,4\},\{4,5\}\rangle$ from vertex~$1$.

From $1$, vertices $3,4$ tie after the visits to $1,2$.  Choosing $4$ gives $\sigma$ below.  The return sweep starts at~$5$ and visits~$4$.  Now $2,3$ tie, and~$3$ comes later in~$\sigma$, so the reverse tie rule selects it first.
\[
\begin{aligned}
\sigma   &=\langle1,2,4,3,5\rangle,\\
\sigma^+ &=\langle5,4,3,2,1\rangle.
\end{aligned}
\]
The return ordering is an umbrella ordering.  It uses the first sweep's distinction between $2$ and~$3$ and resolves the earlier tie between $3$ and~$4$ by approaching from the other end.

Theorem~\ref{thm:uig} shows that a $+$ sweep after any \textsc{lbfs} starting at an end vertex gives an umbrella ordering.  Corneil's three-sweep algorithm~\cite{corneil-04-recognize-uig} first runs an arbitrary \textsc{lbfs} to find an end vertex.  The next sweep, an \textsc{lbfs}$^+$, starts at that vertex.  A final $+$ sweep combines the two orientations as on the bull.  A \textsc{bfs} with a minimum-degree choice in its last layer also finds an end vertex~\cite{corneil-95-recognition-unit-interval}.

\paragraph{Two sweeps with degrees.}
Within a first-clique block, a vertex with a later last clique has a strictly larger closed neighborhood.  The two vertices start in the same clique, so the longer clique range includes every neighbor of the shorter one and reaches a new vertex at the next clique.  The degree therefore orders tied vertices by last clique.  In the bull, $3$ has degree two and~$4$ has degree three, so minimum-degree tie-breaking from $1$ gives the umbrella ordering $\langle1,2,3,4,5\rangle$ in a single sweep from that end.

For the two-sweep test, run an arbitrary \textsc{lbfs} and take its last vertex~$u$.  Run $\textsc{lbfs}^{\delta}(G,u)$, an \textsc{lbfs} starting at $u$ that selects a minimum-degree vertex in each subsequent maximum-label set.  Theorem~\ref{thm:uig-degree} guarantees an umbrella ordering on a unit interval graph.  Apply the umbrella test to the result.  The sweeps and the test take linear time, and each connected component can be treated separately.  Appendix~\ref{sec:uig} proves both sweep guarantees.

On general interval graphs, \textsc{lbfs}$^\delta$ can fail even when it starts at an end vertex.  For example, starting at vertex~$1$ of Figure~\ref{cert:fig:the-graph} gives the prefix $1,2,3,4$ and then the snapshot $\{5,6,7,8,9\}$.  Both $5$ and~$8$ have degree three, the minimum in this snapshot.  If the sweep chooses $8$, it can visit these five vertices in the order $8,7,6,9,5$.  This fails the interval-ordering test because $6$ is adjacent to $5$ and misses the intervening vertex~$9$.  Section~\ref{sec:final-sweep} explains how the clique-path criterion resolves this tie and how such ties are related to induced claws.

\section{Three-sweep recognition}\label{sec:algorithm}

We first characterize the tie-breaking orderings that make the final sweep an interval ordering.  We then show that anchored orderings meet this criterion and that the forest-based second sweep constructs such an ordering.  See Figure~\ref{fig:criterion-and-certification}.  The symbols $\tau$, $\pi$, and~$\pi^+$ refer to the three sweeps in Figure~\ref{fig:alg-main}.

\begin{figure}[ht]
  \centering\scriptsize
    \begin{tikzpicture}[yscale=1.2]
      \begin{scope}[every path/.style={{|[right]}-{|[left]}}]
        \foreach \x in {1, ..., 16} \node[gray] at (\x-1, -.15) {$\x$};
        \foreach[count=\i] \l/\r/\y/\c in {-.02/.02/6/, 0/13/7/,
          0.98/1.02/2/, 1/15/1/,
          1.98/2.02/4/, 2/3/5/thick, 3/4/4/thick,
          3/13/2/, 4/11/3/thick, 4.98/5.02/5/thick,
           5/6/6/thick,
          6/10/4/thick, 6/8/5/thick, 6.98/7.02/6/thick,
          8/9/6/thick, 8.98/9.02/5/thick, 10/11/6/thick, 11/12/5/thick, 11.98/12.02/6/thick, 13/14/5/,
          13.98/14.02/6/, 14.98/15.02/2/}{
          \draw[\c] (\l-.02, \y/5) node[left] {$\i$} to (\r+.02, \y/5);
        }
      \end{scope}
      \draw[dashed, gray] (-.3, 0) -- (15.3, 0);
    \end{tikzpicture}
    \caption{An interval graph $G^{\star}$, presented as an interval representation.}
  \label{fig:the-graph}
\end{figure}
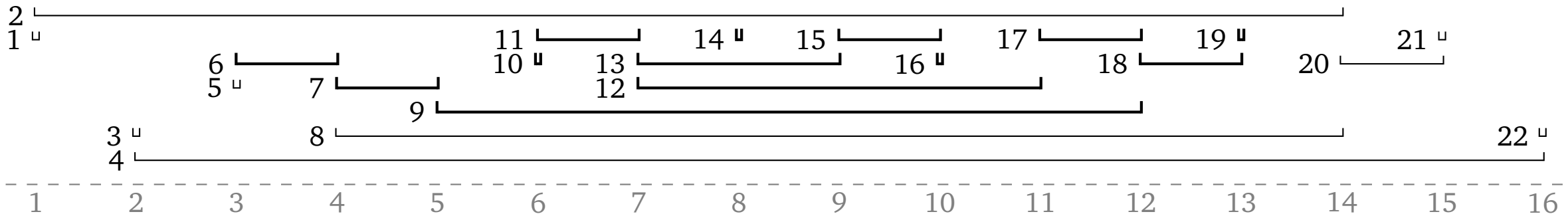

The main example, due to Corneil et al.~\cite{corneil-09-lbfs-strucuture-and-interval-recognition}, is the graph $G^\star$ in Figure~\ref{fig:the-graph}.  Its $16$ maximal cliques are indicated by the integral points.  Since $G^\star$ is prime, its clique path is unique up to reversal by Theorem~\ref{thm:prime}.  Nevertheless, after visiting $1,2$, an \textsc{lbfs} can choose any vertex from $3$ through $20$.  Starting at an end vertex therefore does not ensure that a search follows the clique path.

Consider three \textsc{lbfs} orderings $\sigma_i$ of $G^\star$ and their respective outputs $\sigma_i^+=\textsc{lbfs}^{+}(G^\star,\sigma_i)$:
{\small
\begin{equation}\label{eq:main-sweeps-1}
  \begin{aligned}
    \sigma_1&: 1,2,[20,[8,4],[19,18,[17,9],12,[16,15,13,[11,14]],10,7,6],5,3],21,22.\\
    \sigma_1^{+}&: 22,4,[21,20,[8,2],[6,7,9,[10,11,[13,12],[14,15],16,17,18],19],5,3],1.
  \end{aligned}
\end{equation}
\begin{equation}\label{eq:main-sweeps-2}
  \begin{aligned}
    \sigma_2&: 1,2,[3,4,[8,[20,[15,[16,[12,9],13],[11,14],17,10,18,7,19,6]],5]],21,22.\\
    \sigma_2^{+}&: 22,4,[21,20,[8,2],[6,7,9,[18,17,12,[14,13,[11,15],16],10],19],5,3],1.
  \end{aligned}
\end{equation}
\begin{equation}\label{eq:main-sweeps-3}
  \begin{aligned}
    \sigma_3&: 1,2,[4,[20,8,[6,7,9,[18,17,12,[11,13,[15,14],16],10],19],5,3]],21,22.\\
    \sigma_3^{+}&: 22,4,[21,20,[8,2],[19,18,[17,9],12,[16,15,13,[14,11]],10,7,6],5,3],1.
  \end{aligned}
\end{equation}
}The highlighted set $S^\star=\{6,7,9,10,\ldots,19\}$ has just one splitter, vertex $5$, which is adjacent only to $6$ within the set.  When $5$ comes after the snapshot, it cannot break ties within the snapshot directly.  We return to this example after stating the criterion for the final sweep.

\subsection[Clique-path criterion]{The clique-path criterion for the final sweep}\label{sec:final-sweep}

Fix a clique path $\mathcal K=(K_1,\ldots,K_k)$ of an interval graph~$G$.  Set $K_0=\varnothing$ and let $K'_i=K_i\setminus K_{i-1}$ be the \emph{block} of vertices whose first clique is $K_i$.  We say that an ordering~$\sigma$ of $V(G)$ is \emph{consistent with} the clique path if it lists $K'_1,\ldots,K'_k$ consecutively in this order, with arbitrary order within each block.  Equivalently, $u<_\sigma v$ whenever $\lp(u)<\lp(v)$.

\begin{theorem}\label{thm:ordering-path}
  Let $G$ be an interval graph.  An ordering~$\sigma$ of $V(G)$ is an interval ordering if and only if $\sigma$ is consistent with some clique path of~$G$.
\end{theorem}
\begin{proof}
  The sufficiency is obvious, and hence we focus on necessity.  We prove it by induction on $n$.  It is vacuously true for the base case, when $G$ contains a single vertex.  Now suppose that the claim is true for all graphs of order $n-1$.  We may assume without loss of generality that $\sigma(v_i) = i$ for $i = 1, \ldots, n$.  By Corollary~\ref{prop:interval-is-lbfs}, $\sigma$ is an \textsc{lbfs} ordering of~$G$, and hence by the perfect elimination theorem (Theorem~\ref{thm:peo}), $v_{n}$ is simplicial in~$G$, and~$v_{n-1}$ is simplicial in $G - \{v_n\}$.  By the induction hypothesis, there is a clique path of $G - \{v_n\}$ that is consistent with the ordering $v_1, \ldots, v_{n-1}$; denote by $K$ the last maximal clique of this clique path.
  
  Suppose first that there is a true twin of $v_n$ (i.e., another simplicial vertex of~$G$ in~$N[v_{n}]$).  In this case, the simplicial vertex $v_{n-1}$ in $G - \{v_n\}$ is also simplicial in~$G$.  We argue that $v_{n-1}\in N(v_{n})$: Otherwise, there exists $i < n - 1$ such that $v_i$ is a true twin of $v_{n}$, but then the triple $\{i, n-1, n\}$ contradicts the definition of interval orderings.  Therefore,  $N[v_{n}] = K\cup \{v_n\}$, and replacing $K$ by $N[v_{n}]$ gives the desired clique path for $G$.

  Now that $v_{n}$ is the only simplicial vertex in~$N[v_{n}]$, every maximal clique of $G - \{v_n\}$ is a maximal clique of~$G$.  By the definition of interval orderings, every vertex in~$N(v_{n})$ is adjacent to $v_{n-1}$.  Thus, adding $N[v_{n}]$ after $K$ gives the desired clique path for $G$.
\end{proof}

Let $\sigma$ be a reference ordering and write $\sigma^+=\textsc{lbfs}^+(G,\sigma)$.  We seek to characterize when $\sigma^+$ visits the blocks $K'_1,\ldots,K'_k$ consecutively in path order.  For $1\le i\le k+1$, let
\[
  P_i=\bigcup_{j<i}K'_j=\bigcup_{j<i}K_j.
\]
Thus $P_1=K_0=\varnothing$ and $P_{k+1}=V(G)$.  Consecutive clique occurrences give $K_i\cap P_i=K_{i-1}\cap K_i$, so $P_{i+1}=P_i\cup K'_i$.  For every $b\in K'_i$, its closed neighborhood in~$G[P_{i+1}]$ is exactly $K_i$.  Thus $K'_i$ is a clique module of $G[P_{i+1}]$: its vertices are true twins relative to the visited prefix.  The ordered partition $(K'_1,\ldots,K'_k)$ is \emph{left-modular}, meaning that vertices in the same part have identical neighborhoods in the union of earlier parts.  Future vertices can distinguish these twins, so $K'_i$ need not be a module of the whole graph.

Suppose $\sigma^+$ has just completed $K'_1,\ldots,K'_{i-1}$ in path order.  Its visited set is then exactly $P_i$.  Every vertex in~$K'_i$ has $K_{i-1}\cap K_i$ as its visited neighborhood.  For a vertex~$y$ in a later block, $N(y)\cap P_i\subseteq K_{i-1}\cap K_i$, since a visited neighbor of $y$ must occur in both $K_{i-1}$ and~$K_i$ to reach a clique containing $y$.  Thus the next snapshot of $\sigma^+$ contains $K'_i$ and has $K_{i-1}\cap K_i$ as its common earlier neighborhood.  It contains $y$ exactly when $y$ is adjacent to every vertex in the separator.

If $y$ ties with $K'_i$, maximality of $K_i$ gives a vertex $x\in K'_i\setminus N(y)$.  If the separator is nonempty, any vertex $v\in K_{i-1}\cap K_i$ is adjacent to both $x$ and~$y$.  By maximality, $K_{i-1}\setminus K_i$ contains a vertex~$z$.  Its last clique is $K_{i-1}$, so $z$ misses $x,y$ and is adjacent to $v$.  Thus a tied pair $x,y$ of this kind forms two leaves of an induced claw centered at $v$, with third leaf $z$.  In Figure~\ref{cert:fig:the-graph}, this gives the claw with center $2$ and leaves $3,5,8$.  The degree tie between $5$ and~$8$ lets \textsc{lbfs}$^\delta$ leave the block early, as in Section~\ref{sec:uig-warmup}.

\begin{samepage}
\begin{definition*}[Tie-breaking condition]
A reference ordering~$\sigma$ satisfies the \emph{tie-breaking condition} with respect to a clique path $\mathcal K$ if the following holds at every prescribed prefix $P_i$.  If a vertex~$y$ in a later block would tie with $K'_i$ in~$\sigma^+$ after visiting $P_i$, then some vertex of $K'_i$ that is nonadjacent to $y$ occurs after $y$ in~$\sigma$.  Equivalently, for each $1\le i\le k$ and each $y\in V(G)\setminus P_{i+1}$,
\begin{equation}\label{eq:lbfs-plus-block-condition}
  K_{i-1}\cap K_i\subseteq N(y)
  \quad\Longrightarrow\quad
  \text{there exists }x\in K'_i\setminus N(y)\text{ with }y<_\sigma x.
\end{equation}
The witness $x$ has priority over $y$ under reverse tie-breaking.
A reference ordering satisfies the tie-breaking condition if it does so with respect to some clique path of~$G$.
\end{definition*}
\end{samepage}

For the fork in Figure~\ref{fig:module-fork}, write $ij$ for the clique $\{i,j\}$.  The \textsc{lbfs} ordering $\sigma=\langle1,2,3,4,5\rangle$ satisfies the condition for $(35,13,14,12)$.  Vertex~$5$ supplies all the witnesses for the first block, and the only remaining comparison is $2<_\sigma4$.  If $12$ and~$14$ are interchanged, the third block is $\{2\}$.  Vertex~$4$ ties with $2$ through the separator $\{1\}$, so the condition requires $4<_\sigma2$, which fails.

In the tree in Figure~\ref{cert:fig:cor:a--z}, the only clique paths are $(46,24,12,23,35)$ and its reversal.  For the \textsc{lbfs} ordering $\sigma=\langle1,2,3,4,5,6\rangle$, the first path fails the condition at the third block $\{1\}$.  Vertex~$3$ ties with $1$ through the separator $\{2\}$, and the required comparison $3<_\sigma1$ fails.  The reversed path starts with $\{3,5\}$ and fails the condition at that block because $\sigma^+$ starts at $6$.

\begin{theorem}[Clique-path criterion for the final sweep]\label{thm:final-sweep-criterion}
Let $G$ be an interval graph and let $\sigma$ be any ordering of its vertices.  For a fixed clique path $\mathcal K$, the ordering $\sigma^+=\textsc{lbfs}^{+}(G,\sigma)$ visits its first-clique blocks $K'_1,\ldots,K'_k$ consecutively in path order if and only if $\sigma$ satisfies the tie-breaking condition with respect to $\mathcal K$.  Consequently, $\sigma^+$ is an interval ordering if and only if $\sigma$ satisfies the tie-breaking condition.
\end{theorem}
\begin{proof}
Suppose that $\sigma^+$ has completed $P_i$.  As shown above, a later-block vertex~$y$ cannot have a larger label than $K'_i$, and it ties exactly when $K_{i-1}\cap K_i\subseteq N(y)$.

Fix such a tied vertex~$y$ and let $C=K'_i\setminus N(y)\ne\varnothing$.  Each vertex in $K'_i\setminus C$ is adjacent to~$y$ and to all of~$C$, so visiting it leaves $y$ tied with the vertices of~$C$.  If $y$ has no witness in~$C$, then $y$ follows every vertex of $C$ in~$\sigma$, so reverse tie-breaking cannot choose the first vertex of $C$ while $y$ remains unvisited.  Hence the sweep cannot finish $K'_i$ before entering a later block.  This proves necessity.

Conversely, suppose the tie-breaking condition holds with respect to~$\mathcal K$, and let $y$ be the first later-block vertex selected before $K'_i$ is finished.  An initial strict label difference cannot be reversed by visits to $K'_i$, so $y$ must have tied with $K'_i$ at entry.  Set $C=K'_i\setminus N(y)$ and choose a witness $b\in C$ with $y<_\sigma b$.  If a vertex of $C$ has already been visited, every remaining block vertex received its label update and~$y$ did not, so $y$ has a smaller label.  If none has, $b$ still ties with $y$ and wins by the $+$ rule.  Each case contradicts the selection of $y$.  Induction over the blocks proves sufficiency.  The final assertion follows from Theorem~\ref{thm:ordering-path}.
\end{proof}

All three $\textsc{lbfs}^+$ orderings in \eqref{eq:main-sweeps-1}, \eqref{eq:main-sweeps-2}, \eqref{eq:main-sweeps-3} start at $22$, so any interval ordering among them must follow the unique clique path of $G^\star$ from right to left in Figure~\ref{fig:the-graph}.  The first four blocks are
\[
\{4,22\},\quad\{20,21\},\quad\{2,8\},\quad\{18,19\}.
\]
At $K'_4=\{18,19\}$, the separator is $K_3\cap K_4=\{2,4,8\}$ and the tied snapshot is $S^\star$.  Vertex $6$ is adjacent to the entire separator but to neither vertex of $K'_4$.  The condition for $y=6$ is therefore
\[
6<_\sigma18\quad\text{or}\quad6<_\sigma19.
\]
Both $\sigma_{1}$ and~$\sigma_{2}$ visit $6$ after both $18$ and~$19$, so $\sigma_{1}^+$ and~$\sigma_{2}^+$ enter $S^\star$ at $6$ and leave the clique path.  Indeed, the ordered triple $(6,9,5)$ violates the interval-ordering condition in both outputs because vertex $6$ is adjacent to $5$ and nonadjacent to $9$.  Thus one $+$ sweep can fail even when it starts at the correct end of the clique path.

In $\sigma_{3}$, vertex $19$ comes last in the input restricted to $S^\star$ and is nonadjacent to every tied vertex in a later block, so it supplies every witness needed for $K'_4$.  The displayed output follows all the blocks and is an interval ordering.  The input $\sigma_3$ starts $S^\star$ at $6$, the only vertex adjacent to its later splitter $5$.  Since $S^\star$ is a snapshot and $6,19$ are its only \textsc{lbfs} end vertices, the restriction $\sigma_3|_{S^\star}$ ends at $19$.  This choice of an anchor therefore orients the next sweep correctly.  Section~\ref{sec:well-anchored} formalizes the rule suggested by this choice.

Each comparison in the condition orients a genuine local module.  Fix a tied later vertex~$y$, and put
\[
C=K'_i\setminus N(y),\qquad M=C\cup\{y\}.
\]
Maximality of $K_i$ ensures $C\ne\varnothing$.  In the induced graph $G[P_{i+1}\cup\{y\}]$, the set~$M$ is a module: vertices of $K_i\setminus C$ are adjacent to all of $M$, and vertices of $P_i\setminus K_i$ are adjacent to none.  The module induces a clique~$C$ and an isolated vertex~$y$.  The tie-breaking condition requires the last vertex of $\sigma|_M$ to lie in~$C$, so reverse tie-breaking selects the clique component first.  Until a vertex of $C$ is selected, vertices already visited in $K'_i\setminus C$ update both components uniformly.  Selecting a vertex of $C$ then separates $y$ from the remaining block.

For instance, at $K'_4$ in $G^\star$, the tied vertex $6$ gives the local module $\{6,18,19\}$, with edge $18$--$19$ and isolated vertex $6$.  In this example $6$ is anticomplete to $K'_4$.  More generally, if $K'_i$ is a module of the current snapshot, every tied vertex in a later block is anticomplete to it by maximality of $K_i$.  Choosing one block vertex then separates them all.  In general the condition permits a different witness for each tied vertex in a later block.

It is known that an \textsc{lbfs}$^+$ sweep preserves interval orderings and reverses the direction of the clique path \cite[Lemma~4.12]{scheffler-25-semi-proper-interval}.  Appendix~\ref{sec:repeated-sweeps} gives a direct proof from the tie-breaking condition (Corollary~\ref{cor:plus-preserves-interval}) and shows that repeated sweeps reach an interval ordering in at most $\lceil n/2\rceil$ sweeps in total, including the initial \textsc{lbfs} (Theorem~\ref{prop:repeated-plus-bound}).  We now turn to constructing a reference ordering that meets the tie-breaking condition without waiting for repeated sweeps.

\subsection{Anchored orderings}\label{sec:well-anchored}

Let $\sigma$ be an \textsc{lbfs} ordering of a graph~$G$, and let $S$ be a snapshot of $\sigma$.  A vertex $v\in S$ is \emph{exposed} from $S$ in~$\sigma$ if
\[
N(v)\setminus\bigl(N_\sigma(S)\cup S\bigr)\ne\varnothing;
\]
that is, $v$ has a neighbor after $S$.
In the main example, $6$ is the only exposed vertex of $S^\star$, and~$11$ is the only exposed vertex of the snapshot $\{11,13,14,15,16\}$ in $\sigma_1,\sigma_3$.

If a snapshot $S$ is not a module, any splitter $x$ of $S$ follows $S$ in~$\sigma$, and every vertex in~$N(x)\cap S$ is exposed.
Thus, a snapshot with no exposed vertex is a module.  The following corollary gives the converse for nonclique snapshots in graphs with no induced four-cycle.

\begin{corollary}\label{cor:nonclique-snapshot-splitters}
Let $S$ be a nonclique snapshot of an \textsc{lbfs} ordering of a graph with no induced $C_4$.  Every vertex that follows $S$ and has a neighbor in~$S$ is a splitter of $S$.
\end{corollary}
\begin{proof}
Suppose $z$ follows $S$ and is complete to it.  At entry to $S$, the unvisited vertex $z$ misses some common earlier neighbor $u$ of $S$.  Otherwise its label would contain the maximum label and hence would tie with it, putting $z$ in~$S$.  Choose two nonadjacent vertices $x,y\in S$.  Then $u,x,z,y,u$ is an induced four-cycle, a contradiction.
\end{proof}

The four-cycle shows why the exclusion is needed.  In any \textsc{lbfs} ordering of $C_4$, the middle two vertices form a nonclique snapshot, and the last vertex is complete to it.

The first vertex visited in a snapshot can determine which vertex comes last in the restriction and thus receives priority in the final sweep.  The choice of $6$ in $S^\star$ illustrates this link between anchoring and reverse tie-breaking.
We now formalize the anchoring rule illustrated by \eqref{eq:main-sweeps-3}, following the ideas of Corneil et al.~\cite{corneil-09-lbfs-strucuture-and-interval-recognition} and Li and Wu~\cite{li-14-lbfs-interval-recognition}.

\begin{definition*}
The ordering $\sigma$ is \emph{anchored} if, for every snapshot~$S$, the restriction $\sigma|_S$ starts from
\begin{enumerate}[label={(A\arabic*)},ref={(A\arabic*)}]
\item\label{cond:anchor-exposed} an exposed vertex if one exists; or
\item\label{cond:anchor-end} an end vertex of $G[S]$ otherwise.
\end{enumerate}
\end{definition*}

Since $V(G)$ is a snapshot, an anchored ordering starts from an end vertex of~$G$.  On interval graphs, Lemma~\ref{lem:localized-return} makes~\ref{cond:anchor-end} equivalent to requiring that $\sigma^+|_S$ end at the first vertex of $\sigma|_S$.  The ordering $\sigma_3$ in \eqref{eq:main-sweeps-3} satisfies these conditions.

For a final illustration, take $\sigma_3$ from \eqref{eq:main-sweeps-3}.  The brackets below mark the four proper non-clique snapshots $S$ of $\sigma_3^+$, starting at $21,19,16,14$.  In $\sigma_3$, we omit the snapshot brackets and use parentheses to mark the first non-universal vertices of $\sigma_3|_S$, respectively $2,6,11,11$.  These marks identify the choices in the reference ordering that orient the next search.

\[\begin{aligned}
  \sigma_3&: 1, (2), 4, 20, 8, (6), 7, 9, 18, 17, 12, (11), 13, 15, 14, 16, 10, 19, 5, 3, 21, 22.
  \\
  \sigma_3^{+}&: 22, 4, [21, 20, 8, 2, [19, 18, 17, 9, 12, [16, 15, 13, [14, 11]], 10, 7, 6], 5, 3], 1.
\end{aligned}
\]

In an interval model we can see which vertices a splitter distinguishes.  Let $S$ be a nonclique snapshot that is not a module.  Its common earlier neighborhood $N_\sigma(S)$ is nonempty.  Indeed, an empty maximum label would make $S$ the entire unvisited set, with no edges to the visited vertices, making $S$ a module.  Each interval of $N_\sigma(S)$ spans the gap between two disjoint intervals of $S$, so these earlier intervals have a common intersection~$J$.  For $S^\star$, the intersection extends from clique point~$4$ through clique point~$14$ in Figure~\ref{fig:the-graph}.  At the start of $S$, an unvisited vertex belongs to $S$ exactly when its interval meets $J$, by the Helly property and maximality of the label.  A splitter's interval lies to one side of $J$ and distinguishes vertices of $S$ according to how far their intervals extend on that side.  For instance, $5$ and~$21$ split $S_{\sigma_2}(20)$ in the main example.

\begin{lemma}
  \label{lem:final-snapshot}
  Let $\sigma$ be an anchored \textsc{lbfs} ordering of an interval graph~$G$, let $S$ be a snapshot of $\sigma^{+}$, and let $M$ be a non-clique module of $G[S]$.  If the first vertex of $\sigma|_M$ is not exposed from $S$ in~$\sigma^{+}$, then $M$ is a module of~$G$.
\end{lemma}
\begin{proof}
Let $z$ be the first vertex of $\sigma|_M$.  Every neighbor of $z$ outside $M$ is adjacent to all of $M$: a neighbor before $S$ in~$\sigma^+$ is uniform on the snapshot, one in $S\setminus M$ is uniform on the module, and none occurs after $S$ by assumption.  In particular, every earlier neighbor of $z$ in~$\sigma$ is adjacent to all of $M$, so $M\subseteq T=S_\sigma(z)$.

A neighbor of $z$ after $T$ in~$\sigma$ would be adjacent to the non-clique $M\subseteq T$, contrary to the perfect elimination theorem (Theorem~\ref{thm:peo}).  Thus $z$ is unexposed from $T$.  Conditions~\ref{cond:anchor-exposed} and~\ref{cond:anchor-end} make $T$ a module of~$G$ and~$z$ an end vertex of $G[T]$.  Lemma~\ref{lem:localized-return}, applied to this global module, gives that $\sigma^+|_T$ ends with $z$.  Consequently, a vertex after $S$ in~$\sigma^+$ lies outside $T$; if it had a neighbor in~$M$, it would be adjacent to all of $T$, including $z$, a contradiction.  Hence no vertex after $S$ has a neighbor in~$M$.  All other vertices outside $M$ are already uniform on $M$, so $M$ is a module of~$G$.
\end{proof}

Modules inherit the anchoring condition.
\begin{lemma}\label{lem:interval-modues}
Let $\sigma$ be an anchored \textsc{lbfs} ordering of an interval graph~$G$, and let $\sigma^+=\textsc{lbfs}^+(G,\sigma)$.  For any module~$M$ of~$G$, the restriction $\sigma|_M$ is anchored in~$G[M]$, and $\sigma^+|_M=\textsc{lbfs}^+(G[M],\sigma|_M)$.
\end{lemma}
\begin{proof}
By the chordal \textsc{lbfs} theorem (Theorem~\ref{cert:thm:chordal-lbfs}), $\sigma|_M$ is an \textsc{lbfs} ordering.  Fix $v\in M$, and let $T=S_\sigma(v)\cap M$.  The earlier vertices outside $M$ update the labels of all vertices of $M$ uniformly, so $T$ is the snapshot at $v$ in $\sigma|_M$.

Suppose $T$ is a module of $G[M]$, hence also of~$G$.  If $T$ is a clique, every vertex of $T$ is an end vertex of $G[T]$, and any neighbor after $T$ in $\sigma|_M$ exposes all of $T$.  If $T$ is nonclique, a neighbor of~$v$ after $S_\sigma(v)$ in~$\sigma$ would be complete to~$T$ and hence would have two nonadjacent earlier neighbors, contrary to the perfect elimination theorem (Theorem~\ref{thm:peo}).  Thus $v$ is unexposed from $S_\sigma(v)$ in~$\sigma$.  It is also unexposed from~$T$ in~$\sigma|_M$ because every vertex of $M$ after $T$ follows $S_\sigma(v)$.  Since $\sigma$ is anchored, condition~\ref{cond:anchor-end} makes $v$ an end vertex of $G[S_\sigma(v)]$.  By Theorem~\ref{cert:thm:chordal-lbfs}, restricting an \textsc{lbfs} of $G[S_\sigma(v)]$ ending at~$v$ to its module~$T$ shows that $v$ is an end vertex of $G[T]$.

Suppose then $T$ is not a module of $G[M]$.  It has a splitter in~$M$ that follows $S_\sigma(v)$.  Thus $S_\sigma(v)$ has an exposed vertex, so $v$ has a neighbor after $S_\sigma(v)$ by condition~\ref{cond:anchor-exposed}.  This neighbor must lie in~$M$.  Indeed, $M$ is not a clique, so $N(M)$ is a clique.  Any unvisited vertex in~$N(M)$ sees all earlier neighbors of $v$, both those in~$M$ and those in~$N(M)$.  Its label contains the maximum label, placing it in~$S_\sigma(v)$.  The neighbor of $v$ after $S_\sigma(v)$ therefore exposes $v$ in $\sigma|_M$ as well.

This proves that $\sigma|_M$ is anchored.  The restriction identity follows from Lemma~\ref{lem:localized-return} applied to $M$ inside the initial snapshot $V(G)$ of $\sigma^+$.
\end{proof}

The next observation identifies the modules that allow two clique paths to place the same maximal clique differently.
For example, switching the first two cliques of the path $(12,14,13,35)$ for the fork in Figure~\ref{fig:module-fork} gives another clique path, and thus
\[
  \left(K_{1}\cup K_{2}\right)\setminus \left(K_{1}\cap K_{2}\right) = \{2, 4\}
\]
is a module.
\begin{lemma}\label{lem:modules}
Let $\mathcal K=(K_1,\ldots,K_\ell)$ and~$\mathcal L$ be clique paths of an interval graph~$G$, with $K_t$ first in~$\mathcal L$.  Choose $e\in\{1,\ell\}$ with $e\ne t$, and let $\mathcal J$ consist of the cliques between $K_t$ and~$K_e$, inclusive, in either path.  Then
\[
 M=\left(\bigcup_{K\in\mathcal J}K\right)\setminus(K_t\cap K_e)
\]
is a module of~$G$ with $N(M)=K_t\cap K_e$.
\end{lemma}
\begin{proof}
Let $D=K_t\cap K_e$.  Every clique of $\mathcal J$ contains $D$, so $D$ is complete to $M$.  We show that every maximal clique containing a vertex $v\in M$ belongs to $\mathcal J$.  Suppose otherwise that $v\in K\notin\mathcal J$.  If $v$ occurs on the $K_t$--$K_e$ segment of $\mathcal K$, then its occurrence in~$K$ forces $v\in K_t$, since $K_e$ is an endpoint of $\mathcal K$.  In $\mathcal L$, which starts at $K_t$, the occurrence in~$K$ then forces $v\in K_e$.  If instead $v$ occurs on the corresponding segment of $\mathcal L$, the same argument in the opposite order first gives $v\in K_e$ and then $v\in K_t$.  Either way $v\in D$, a contradiction.  Hence every neighbor of $v$ outside $M$ lies in~$D$, proving the assertion.
\end{proof}

To show that an anchored ordering meets the tie-breaking condition, we minimize the first-clique positions in the order in which $\sigma^+$ visits the vertices.  A first inversion then leads to a module whose cliques can be rearranged to improve this choice.

\begin{lemma}
  \label{lem:correctness-prime}
  Any anchored \textsc{lbfs} ordering of an interval graph satisfies the tie-breaking condition.
\end{lemma}
\begin{proof}
Let $\sigma$ be an anchored \textsc{lbfs} ordering of an interval graph~$G$.  By Theorem~\ref{thm:final-sweep-criterion}, it suffices to find a clique path consistent with $\sigma^+$.  We induct on $|V(G)|$.  The assertion is immediate for a clique, and hence holds for the base case.  By induction and Lemma~\ref{lem:interval-modues}, for every proper module~$M$ of~$G$, the ordering $\sigma^+|_M$ is an interval ordering of $G[M]$.

Renumber the vertices so that $\sigma^+=(v_1,\ldots,v_n)$.  To choose a clique path $\mathcal K=(K_1,\ldots,K_\ell)$, first minimize $\lp(v_1)$ over all clique paths, then minimize $\lp(v_2)$ among the remaining paths, and continue in the order of $\sigma^+$.  At each step retain only the paths attaining the minimum.  Since $v_1$ is an end vertex of~$G$, Theorem~\ref{lem:end-vertex} gives a clique path beginning with a maximal clique containing it, so $\lp(v_1)=1$.

Suppose that $\mathcal K$ is not consistent with $\sigma^+$.  There exists a pair of vertices $v_p$ and~$v_q$ in~$G$ such that $p < q$ but $\lp(v_p) > \lp(v_q)$.  Let them be chosen such that $p$ is the minimum and $\rp(v_q)$ is minimum with respect to this fixed $p$.  Since $\lp(v_1)=1$, we have $p>1$.  We denote by
  \[
    r=\lp(v_q)\text{ and }t = \lp(v_p),
  \]
  and let
  \[
    S = S_{\sigma^{+}}(v_p)\text{ and }X=N_{\sigma^{+}}(v_p).
  \]
  By the selection of $p$, for all $i = 1, \ldots, p - 1$, we have $\lp(v_i) \le \lp(v_q)$.  Therefore, $X \subseteq N(v_q)$, and~$v_q$ is in the snapshot~$S$.  We argue that $v_q$ is a simplicial vertex of~$G$.  Otherwise, by the definition of clique paths, there exists a vertex $v_j$ with $\rp(v_j) = \lp(v_q) < \rp(v_q)$, and then $j < p$ by the selection of $v_p$.  But since $v_j\in N(v_q)\setminus N(v_p)$, \textsc{lbfs} should visit $v_q$ before $v_p$.  Thus $\rp(v_q)=r<t$, so $v_pv_q\notin E(G)$, and~$X$ is a clique.

We claim that
\begin{equation}\label{eq:no-inversion-module}
 \{v_p,v_q\}\nsubseteq M
 \quad\text{for every module $M$ of $G$ with $M\subseteq S$.}
\end{equation}
Suppose otherwise.  Since $p>1$, this module is proper, and it is non-clique because $v_pv_q\notin E(G)$.  Put $a=\min_{u\in M}\lp(u)$, so $a\le r<t$.  Every earlier vertex $v_j$, $j<p$, has $\lp(v_j)\le a$; otherwise it would already form an inversion with an unvisited member of $M$ attaining $a$.

The neighborhood $N(M)$ is a clique: two nonadjacent vertices there, together with $v_p,v_q$, would induce a hole.  Every maximal clique meeting $M$ is therefore $N(M)\cup L$ for a maximal clique~$L$ of $G[M]$.  Gather these cliques consecutively at their first old position $a$, order them consistently with $\sigma^+|_M$ using induction, and place the intervening cliques after them in their former order (Figure~\ref{fig:gather-module-cliques}).
\begin{figure}[ht!]
  \centering
  \begin{tikzpicture}[x=1.1cm,y=.75cm,
    every node/.style={font=\small},
    module clique/.style={draw=violet,fill=violet!8,rounded corners=2pt,
                          minimum width=.75cm,inner sep=3pt}]
    \node[anchor=east] at (0,1) {Before};
    \node[anchor=east] at (0,0) {After};
    \node[font=\footnotesize] at (2,1.65) {position $a$};
    \foreach \x/\entry in {1/P,3/B_1,5/B_2,7/Q}
      \node at (\x,1) {$\entry$};
    \foreach \x/\entry in {2/C_1,4/C_2,6/C_3}
      \node[module clique] at (\x,1) {$\entry$};
    \foreach \x/\entry in {1/P,5/B_1,6/B_2,7/Q}
      \node at (\x,0) {$\entry$};
    \foreach \x/\entry in {2/C'_1,3/C'_2,4/C'_3}
      \node[module clique] at (\x,0) {$\entry$};
  \end{tikzpicture}
  \caption{Gathering the cliques $C_j=N(M)\cup L_j$ at position $a$.
    The $C'_j$ are the same cliques in the order determined by
    $\sigma^+|_M$. The intervening sequences $B_1,B_2$ retain their
    relative order between the prefix $P$ and suffix $Q$.}
  \label{fig:gather-module-cliques}
\end{figure}
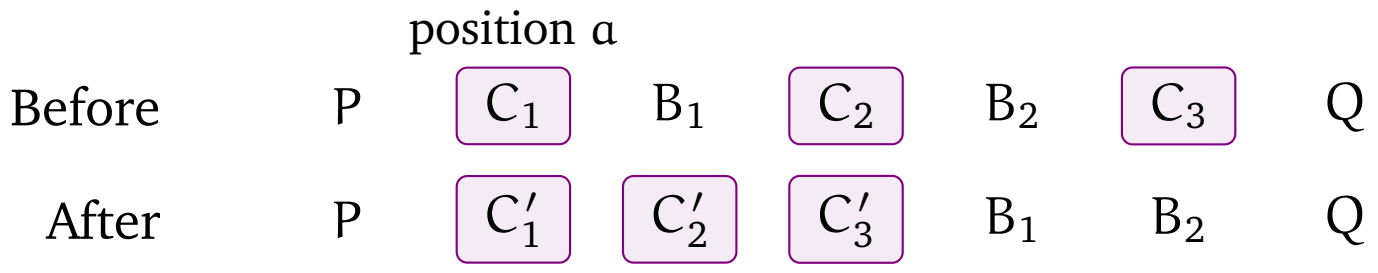

This remains a clique path.  Indeed, $N(M)$ belongs to every clique in the rearranged region, and a vertex outside $N[M]$ occurs in only one gap between cliques meeting $M$.  All $\lp(v_j)$ with $j<p$ remain unchanged: those below $a$ lie in the unchanged prefix, and an earlier vertex starting at $a$ belongs to $N(M)$.  But $v_p$, the first vertex of $\sigma^+|_M$, now starts at $a<t$, contradicting the choice of $\mathcal K$.  This proves \eqref{eq:no-inversion-module}; in particular, $S$ is not a module of~$G$.

Put $H=G[S\cup X]$.  Every unvisited vertex adjacent to all of $X$ has the same maximum label and belongs to $S$.  A previously visited vertex outside $X$ has no neighbor in~$S$.  It follows that the maximal cliques of $H$ are precisely the maximal cliques of~$G$ containing $X$ and meeting $S$.  Let $K_{r'}$ and~$K_{t'}$ be the first and last of these in~$\mathcal K$.  Since $X\subseteq K_r\cap K_t$, we have $r'\le r<t\le t'$.  In fact $r'=r$: otherwise a vertex $u\in K_{r'}\setminus K_{r'+1}$ belongs to $S$ and has $\rp(u)=r'<\rp(v_q)=r$, contradicting the choice of $v_q$.  Every previously visited vertex outside $X$ ends before $K_r$: it starts at or before $r$ and otherwise would be adjacent to $v_q\in S$.  Every unvisited vertex outside $S$ misses a member of $X$.  Thus $K_r,\ldots,K_{t'}$ is a clique path of $H$.  Moreover, a vertex after $S$ in~$\sigma^+$ cannot occur to the left of $K_r$: if its interval reached $K_r$, it would belong to $S\cup X$; if it ended earlier, it would again contradict the choice of $v_q$.  Thus every exposed vertex of $S$ belongs to $K_{t'}$.

Let $U$ be the universal vertices of $G[S]$, and put $R=S\setminus U$ and $W=X\cup U$.  The set~$R$ is a non-clique module of $G[S]$, and~$G[R]$ has no universal vertex.  By the chordal \textsc{lbfs} theorem, $\alpha=\sigma|_R$ is an \textsc{lbfs} ordering.  It ends with $v_p$, since $v_p$ is last in $\sigma|_S$.  Let $z$ be its first vertex.  If $z$ were unexposed from $S$ in~$\sigma^+$, Lemma~\ref{lem:final-snapshot} would make $R$ a module of~$G$ containing $v_p,v_q$, contrary to \eqref{eq:no-inversion-module}.  Hence $z\in K_{t'}$ is exposed.  Since $G[R]$ has no universal vertex, the first and last vertices of $\alpha$ are nonadjacent.  Thus $v_p\notin K_{t'}$ and $t<t'$.  Also, $v_p$ is an \textsc{lbfs} end vertex of $G[S]$, so $H$ has a clique path $\mathcal L$ beginning with $K_t$, by Theorem~\ref{lem:end-vertex}.

Suppose first that $K_r$ precedes $K_{t'}$ in~$\mathcal L$.  Apply Lemma~\ref{lem:modules} to the two paths of $H$, choosing the endpoint $K_r$.  The resulting module~$M$ contains $v_p,v_q$ and is disjoint from $K_{t'}$, since that clique lies in neither of the two segments used to construct $M$.  In particular, $M\subseteq S$ has no exposed vertex.  Vertices before $S$ in~$\sigma^+$ are uniform on $S$, and vertices after $S$ have no neighbor in~$M$, so $M$ is a module of~$G$.  This contradicts \eqref{eq:no-inversion-module}.

Therefore $K_{t'}$ precedes $K_r$ in~$\mathcal L$.  Apply Lemma~\ref{lem:modules} with the endpoint $K_{t'}$, obtaining a module~$M$ of $H$ with $N_H(M)=D=K_t\cap K_{t'}$.  It contains $v_p,z$, and it omits $v_q$, whose only maximal clique $K_r$ lies in neither segment.  Since $W\subseteq D$, we have $M\subseteq R$ and $N_{G[R]}(M)=D'=D\setminus W$.

We claim that $D'=\varnothing$.  Every vertex of $D'$ is adjacent to the first vertex~$z$ of $\alpha$, so it is visited before any vertex outside $N_{G[R]}[M]$.  If such an outside vertex~$w$ missed some $d\in D'$, then, once $D'$ had been visited, every remaining member of $M$ would have a strictly larger label than $w$.  All visited vertices of $D'$ update $M$, and visited vertices of $M$ cannot help $w$.  Thus $w$ would follow $v_p$, contrary to the choice of $\alpha$.  Consequently, $D'$ is complete to the rest of $R$, making each of its vertices universal in~$G[R]$.  Hence $D'=\varnothing$.

Now $M$ is a union of components of $G[R]$.  The components containing $z$ and~$v_p$ are distinct: an \textsc{lbfs} beginning in one component exhausts it before visiting another, and $v_q\notin M$.  Let $M'$ be the union of the components containing $v_p$ and~$v_q$.  It is a module of $G[S]$ and avoids $K_{t'}$, since $z\in K_{t'}$ belongs to a different component of $G[R]$.  Thus $M'$ has no exposed vertex and, as above, is a module of~$G$.  It contains $v_p,v_q$, giving the final contradiction to \eqref{eq:no-inversion-module}.  Therefore $\mathcal K$ is consistent with $\sigma^+$, and~$\sigma$ satisfies the tie-breaking condition with respect to $\mathcal K$.
\end{proof}

\subsection[Constructing the ordering]{Constructing an anchored ordering}\label{sec:construct-anchored}

Let $\tau$ be the first \textsc{lbfs} ordering of~$G$.  For the second sweep, we maintain a rooted forest $F$ on the set~$R$ of unvisited vertices.  A vertex $v\in R$ is a root if $N_\tau(v)\cap R=\varnothing$.  Otherwise its parent is the first vertex of $N_\tau(v)\cap R$ in~$\tau$.  Initially, $R = V(G)$, the forest is the \textsc{bfs} forest of $\tau$, viewed as a \textsc{bfs} ordering.
Figure~\ref{fig:alg-exposure} specifies the exposure sweep $\textsc{lbfs}^{\mathrm{e}}(G,\tau)$.  Initially all vertices are tied, so on a nonempty graph the sweep starts at the last vertex of $\tau$.
See Figure~\ref{cert:fig:the-graph} for an illustration of the execution.

\begin{figure}[ht!]
 \centering
 \begin{tikzpicture}
   \path (0,0) node[text width=.89\textwidth, inner sep=10pt] (a) {
     \begin{minipage}[t]{\linewidth}
       \small
       \begin{tabbing}
         \textbf{Output}\quad\=\kill
         \textbf{Procedure} $\textsc{lbfs}^{\mathrm{e}}(G,\tau)$\\
         \textbf{Input}\> A graph $G$ and an \textsc{lbfs} ordering $\tau$ of $G$.\\
         \textbf{Output}\> An \textsc{lbfs} ordering $\pi$ of $G$, anchored when $G$ is chordal.
       \end{tabbing}
       \begin{tabbing}
         3.\quad\=3.4.\quad\=\quad\=\kill
         0.\> Index the vertices so that $\tau(v_i)=i$ for $i=1,\ldots,n$.\\
         1.\> $R\gets V(G)$.\\
         2.\> \textbf{for} $i=1,\ldots,n$ \textbf{do}\\
         \> 2.1.\> $\mathrm{label}(v_i)\gets\varnothing$ and
         $p(i)\gets\min\bigl(\{i\}\cup\{j\mid v_j\in N_\tau(v_i)\}\bigr)$.\\
         \>\> \` \emph{($p(i)=i$ denotes a root.)}\\
         3.\> \textbf{for} $i=1,\ldots,n$ \textbf{do}\\
         \> 3.1.\> $S\gets$ vertices in $R$ with the lexicographically largest label.\\
         \> 3.2.\> \textbf{if} some $v_j\in S$ satisfies
         $\{v_{p(j)}\}\cup\{v_\ell\in R\mid p(\ell)=j\}\not\subseteq S$\\
         \>\> \textbf{then} $x\gets v_j$ \` \emph{(A parent or child lies outside $S$.)}\\
         \>\> \textbf{else} $x\gets$ the last vertex of $\tau|_S$.\\
         \> 3.3.\> $\pi(x)\gets i$ and remove $x$ from $R$.\\
         \> 3.4.\> \textbf{for each} $v_\ell\in N(x)\cap R$ \textbf{do}\\
         \>\>\> Add $i$ to $\mathrm{label}(v_\ell)$.\\
         \>\>\> \textbf{if} $p(\ell)=\tau(x)$ \textbf{then}
         $p(\ell)\gets\min\bigl(\{\ell\}\cup\{j\mid v_j\in N_\tau(v_\ell)\cap R\}\bigr)$.\\
         4.\> \textbf{return} $\pi$.
       \end{tabbing}
     \end{minipage}
   };
   \draw[draw=gray!60] (a.north west) -- (a.north east) (a.south west) -- (a.south east);
 \end{tikzpicture}
 \caption{The exposure sweep $\textsc{lbfs}^{\mathrm{e}}(G,\tau)$.}
 \label{fig:alg-exposure}
\end{figure}

Step~3.2 of $\textsc{lbfs}^{\mathrm{e}}$ can admit several choices for a fixed graph~$G$ and reference ordering~$\tau$, so the exposure sweep can produce different orderings from the same input.  For example, after the prefix $\langle7,5,3\rangle$ in Figure~\ref{cert:fig:long-claw}, both $4$ and~$2$ are eligible, witnessed by the forest edges $4$--$6$ and~$2$--$1$, respectively.  Example~\ref{ex:exposure-not-upward} gives another instance.  The Java implementation resolves these ties deterministically (Section~\ref{sec:implement-sweeps}).

\begin{lemma}\label{lem:exposure-sweep}
  For any \textsc{lbfs} ordering~$\tau$ of a chordal graph~$G$, the ordering $\textsc{lbfs}^{\mathrm{e}}(G,\tau)$ is anchored.
\end{lemma}
\begin{proof}
Fix a step with unvisited set~$R$ and snapshot~$S$; hence $S\subseteq R$.  Suppose that there is an edge with one endpoint in~$S$ and the other in~$R\setminus S$.  Among these edges choose $uv$ with $u<_\tau v$ and~$v$ as early as possible in~$\tau$.  The vertex~$v$ has a parent $w$ in~$F$ because $u$ is an earlier neighbor of $v$.  If $v$ and~$w$ both belong to~$S$ or both belong to~$R\setminus S$, then $u$ and~$w$ are earlier neighbors of $v$ in different sets.  By the perfect elimination theorem (Theorem~\ref{thm:peo}), $uw$ is an edge between $S$ and~$R\setminus S$.  Both endpoints precede $v$, contradicting the choice of $uv$.  Thus $vw$ is a forest edge between $S$ and~$R\setminus S$, so Step~3.2 chooses an exposed vertex as required by~\ref{cond:anchor-exposed}.

If $F$ has no edge between $S$ and~$R\setminus S$, the preceding argument implies that $G[R]$ has none either.  Visited vertices have uniform adjacency to $S$ by the snapshot property, so $S$ is a module of~$G$.  By module restriction, $\tau|_S$ is an \textsc{lbfs} ordering of $G[S]$.  Its last vertex is an end vertex, as required by~\ref{cond:anchor-end}.
\end{proof}

\begin{corollary}\label{cor:positive-correctness}
Let $G$ be an interval graph and let $\tau$ be an \textsc{lbfs} ordering of~$G$.  For every output $\pi$ of $\textsc{lbfs}^{\mathrm{e}}(G,\tau)$, the ordering $\pi^+=\textsc{lbfs}^{+}(G,\pi)$ is an interval ordering of~$G$.
\end{corollary}
\begin{proof}
Since $G$ is chordal, $\pi$ is anchored by Lemma~\ref{lem:exposure-sweep}.  Lemma~\ref{lem:correctness-prime} gives the tie-breaking condition, and Theorem~\ref{thm:final-sweep-criterion} gives the interval ordering.
\end{proof}

For a connected unit interval graph, the first vertex of $\pi$ is an end vertex, so $\pi^+$ is an umbrella ordering by Theorem~\ref{thm:uig}.

For $G^\star$, take the first sweep obtained by swapping $22$ and~$4$ at the start of $\sigma_1^+$ in \eqref{eq:main-sweeps-1}.
{\small
\[
\tau:\ 4,[22,[21,20,[8,2],[6,7,9,[10,11,[13,12],[14,15],16,17,18],19],5,3]],1.
\]
}Since $22$ has only neighbor $4$, starting with $4,22$ is a valid \textsc{lbfs} prefix and gives the same later label comparisons as starting with $22,4$.  The exposure sweep can produce $\sigma_3$ in \eqref{eq:main-sweeps-3}.  The forest edges $4$--$22$, $20$--$21$, $6$--$5$, $18$--$19$, $11$--$10$, and~$15$--$16$ witness the respective choices of $4$, $20$, $6$, $18$, $11$, and~$15$.  The final sweep then gives the displayed $\sigma_3^+$.  The upward sweep can also produce $\sigma_3$, using the reference $\sigma_1^+$.

\section[Structural lemmas]{Structural lemmas for certification}
\label{sec:chordal-structure}

The certification procedure needs paths avoiding specified neighborhoods and structural information about snapshots.  We establish the path and module properties and use them to obtain asteroidal triples (\textsc{at}s).
An \textsc{at} is an \emph{independent set}, that is, a set of pairwise nonadjacent vertices.

\subsection{Paths avoiding neighborhoods}

We write $u\leadsto v$ in a graph~$H$ when they belong to the same component of $H$, and $u\not\leadsto v$ otherwise.  In particular, $u\leadsto v$ in~$G-N[w]$ means that the two vertices can be joined while avoiding $w$ and all its neighbors.

Let $G$ be chordal with no universal vertices, and let $M$ be a proper nonclique module of~$G$.  We first show that $G-N[x]$ is disconnected whenever $x\in M$ has a nonneighbor in $M\setminus\{x\}$.  The set $N(M)$ is a clique, since nonadjacent pairs in~$M$ and~$N(M)$ would induce a four-cycle.  Some vertex lies outside $N[M]$.  If $N(M)$ is empty, this follows from properness of $M$.  Otherwise, if $N[M]=V(G)$, every vertex of $N(M)$ would be universal.  Deleting $N[x]$ therefore leaves the nonempty sets $M\setminus N[x]$ and $V(G)\setminus N[M]$ with no edges between them.  The next lemma describes the components of $G-N[z]$ for an end vertex~$z$.

\begin{figure}[ht!]
  \centering\small
    \begin{tikzpicture}[yscale=.8]\small
      \foreach \i in {1, 2, 3}
      \node[empty vertex, "$\i$"] (v\i) at (\i, 1) {};
      \foreach \i in {4}
      \node[empty vertex, "$\i$" left] (v\i) at (\i-2, 0) {};
      \foreach \i in {5}
      \node[filled vertex, "$\i$" left] (v\i) at (\i-2, 0) {};
      \foreach \i in {6, 7, 8}
      \node[filled vertex, "$\i$" right] (v\i) at (4, \i-6) {};
      
      \foreach \n in {5, ..., 8} 
      \draw (v3) -- (v\n);
      \foreach \n in {1, 3, 4} 
      \draw (v2) -- (v\n);
      \draw (v5) -- (v6) -- (v7) -- (v8);
    \end{tikzpicture}
  \caption{Illustration for Lemma~\ref{cert:lem:G-N[z]}, where~$\sigma= \langle 1, 2, \ldots, 8\rangle$ and~$z = 8$.  The subgraph~$G - N[8]$ contains two components~$C_{1} = \{1, 2, 4\}$ and~$C_{2} = \{5, 6\}$, and~$R_{1} = \{5, 6, 7, 8\}$ is a module.}
  \label{cert:fig:G-N[z]}
\end{figure}
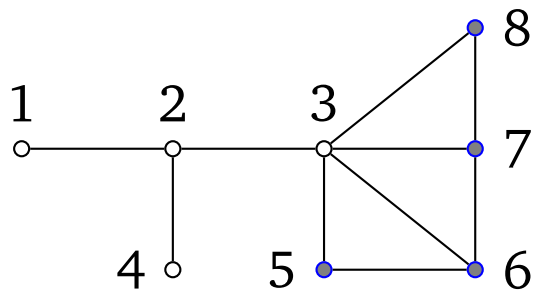

\begin{lemma}[Components of {$G-N[z]$}]\label{cert:lem:G-N[z]}
Let~$\sigma$ be an \textsc{lbfs} ordering of a chordal graph~$G$, and let~$z$ be the last vertex of~$\sigma$.  If~$G - N[z]$ consists of~$t$ components~$C_{1}, C_{2}, \ldots, C_{t}$ ordered so that
  \[
    \min \{\sigma(v)\mid v\in C_{1}\}
    < \min \{\sigma(v)\mid v\in C_{2}\}
    < \cdots
    < \min \{\sigma(v)\mid v\in C_{t}\},
  \]  
  then for all~$s = 1, 2, \ldots, t - 1$,
  \begin{enumerate}[label={\roman*)}] 
  \item $R_{s} = \bigcup_{i=s+1}^{t} C_{i} \cup N[z]\setminus N(C_{s})$ is a module of~$G$;
  \item $x <_\sigma y$ for all~$x\in N[C_{s}]$ and~$y\in R_{s}$; and
  \item for any~$u\in N[C_{s}]$ and~$v\in R_{s}$, we have~$u\not\leadsto v$ in~$G - N(R_{s})$.
  \end{enumerate}
\end{lemma}
\begin{proof}
  The statements hold vacuously when~$t = 0$, which happens if and only if~$G$ is a complete graph.  In the proof, we assume that~$G$ is not complete.

  We start with showing that assertions~(i) and~(ii) hold when~$s = 1$.  Note that~$z\in R_{1}$.  If~$G$ is not connected,~$C_{1}$ is a component of~$G$ with~$N(C_{1}) = \varnothing$, and~$R_{1} = V(G)\setminus C_{1}$ comprises all other components.  Hence, we may assume that~$G$ is connected.  Note that~$R_{1} = V(G)\setminus N[C_{1}]$ and~$N(R_{1}) = N(C_{1}) \subseteq N(z)$; hence, assertion~(i) is equivalent to
  \[
    R_{1} \subseteq N[x] \text{ for all } x\in N(C_{1}).
  \]  
We number the vertices such that~$\sigma(v_{i}) = i$ for all~$i = 1, 2, \ldots, n$.  Suppose for contradiction that assertion~(i) or~(ii) does not hold when~$s = 1$, and let~$p$ be the smallest number such that
  \begin{itemize}
  \item~$v_{p}\in N(C_{1})$ and~$R_{1}\setminus N(v_{p})\ne \varnothing$; or \hfill (i) violated
\item~$v_{p}\in R_{1}$ and there exists~$q > p$ with~$v_{q}\in N[C_{1}]$.  \hfill (ii) violated
  \end{itemize}

  In the first case, let~$v_{t}$ be any vertex in~$R_{1}\setminus N(v_{p})$.  Note that~$t > p$; otherwise, the second case is already satisfied at~$t < p$, violating the selection of~$p$.  Since~$v_{p}\in  N(z)\setminus N(v_{t})$, by the definition of \textsc{lbfs}, there exists some vertex~$v_{r}\in N(v_{t})\setminus N(z)$ with $r < p$.  Note that~$v_{r}\in R_{1}$, and hence the second case is already satisfied at~$r$, a contradiction.

  In the second case, by the selection of~$p$, we have
  \begin{equation}
    \label{cert:eq:1}
    \{v_{1}, v_{2}, \ldots, v_{p-1}\}\subseteq N[C_{1}].
  \end{equation}
We argue that we can always choose~$q$ such that
  \begin{equation}
    \label{cert:eq:2}
    N(v_{p})\cap \{v_{1}, \ldots, v_{p-1}\} \ne N(v_{q})\cap \{v_{1}, \ldots, v_{p-1}\}.    
  \end{equation}
If~$C_{1}\subseteq \{v_{1}, v_{2}, \ldots, v_{p-1}\}$, then we can choose~$v_{q}$ to be any vertex in~$N(C_{1})$: it has a neighbor in~$C_{1}$ but~$v_{p}$ does not.  Otherwise, there must be an edge between~$C_{1}\cap \{v_{1}, v_{2}, \ldots, v_{p-1}\}$ and~$C_{1}\setminus \{v_{1}, v_{2}, \ldots, v_{p-1}\}$ (because~$C_{1}$ is a component), and we can choose~$v_{q}$ to be the end of the edge in the second set: it has a neighbor in~$C_{1}\cap \{v_{1}, v_{2}, \ldots, v_{p-1}\}$ but~$v_{p}$ does not.

  Let~$i$ be the smallest number such that~$|N(v_{i})\cap\{v_{p}, v_{q}\}| = 1$; note that~$i < p$ by~\eqref{cert:eq:2}.  By the definition of \textsc{lbfs} and the fact~$p < q$, the vertex~$v_{i}$ is adjacent to~$v_{p}$, hence~$v_{i}\not\in C_{1}$.  Note that~$v_{i}\in N(C_{1})\subseteq N(z)$ by~\eqref{cert:eq:1}.  Since~$N(v_{q})\cap \{v_{1}, \ldots, v_{i-1}\} = N(v_{p})\cap \{v_{1}, \ldots, v_{i-1}\}$ by the selection of~$i$, we have
  \[
    N(v_{q})\cap \{v_{1}, \ldots, v_{i}\} \subset N(v_{p})\cap \{v_{1}, \ldots, v_{i}\}\subseteq N(z),
  \]
  where the second inequality follows from~\eqref{cert:eq:1}.  But then~$z$ should be visited before~$v_{q}$, a contradiction.

  We show the general case of assertions~(i) and~(ii) by induction.  Suppose that they hold for~$s$.  Then~$R_{s}$ is a module, and~$\sigma|_{R_{s}}$ is an \textsc{lbfs} ordering of~$G[R_{s}]$.  Then~$C_{s+1}$ is the first component of~$G[R_{s}] - N[z]$, numbered in the same manner as in the statement.  The assertions hold by the argument above, applied to the subgraph~$G[R_{s}]$.

  Assertion~(iii) follows from the first two: any \stpath{u}{v} visits a vertex in~$N(R_{s})$.
\end{proof}

Lemma~\ref{cert:lem:G-N[z]} will be crucial for locating \textsc{at}s, and the following is an example of its use.

\begin{corollary}\label{cert:cor:a--z}
  Let~$\sigma$ be an \textsc{lbfs} ordering of a chordal graph~$G$, and let~$z$ be the last vertex of~$\sigma$.  For any two vertices~$x, y\in V(G)\setminus \{z\}$ with~$x<_\sigma y$ such that $\{x,y,z\}$ is independent, if~$x\leadsto z$ in~$G - N[y]$, then~$x\leadsto y$ in~$G - N[z]$.
\end{corollary}
\begin{proof}
  We number the components of~$G - N[z]$ as in Lemma~\ref{cert:lem:G-N[z]}, and let~$C_{i}$ and~$C_{j}$ be the components of~$G - N[z]$ that contain~$x$ and~$y$, respectively.  The statement is equivalent to~$i = j$.  Suppose for contradiction that~$i \ne j$.  Since~$x <_{\sigma} y$, it follows from Lemma~\ref{cert:lem:G-N[z]}(ii) that~$i < j$.  By Lemma~\ref{cert:lem:G-N[z]}(i),~$y\in R_{i}$ and~$N(R_{i})\subseteq N(y)$.  The assumption that~$x\leadsto z$ in~$G - N[y]$ then contradicts Lemma~\ref{cert:lem:G-N[z]}(iii).
\end{proof}

\subsection{Snapshots and asteroidal triples}

In Figure~\ref{cert:fig:cor:a--z}, let $\sigma=\langle1,2,3,4,5,6\rangle$ and take $x=1$, $y=5$, and $z=6$ in the initial snapshot of $\sigma^+$.  The path $1,2,4,6$ avoids $N[5]$, and Corollary~\ref{cert:cor:a--z} gives the path $1,2,3,5$ avoiding $N[6]$.  The unique $5$--$6$ path passes through $2\in N[1]$, so only one of the two required paths from $z=6$ exists.  The next lemma localizes the second avoiding path to the snapshot and establishes an asteroidal triple when both avoiding paths from its first vertex~$z$ exist.

\begin{lemma}
\label{cert:lem:tied-path-completion}
Let $\sigma$ be an \textsc{lbfs} ordering of a chordal graph~$G$, and put $\sigma^+=\textsc{lbfs}^{+}(G,\sigma)$.  Let $S=S(\sigma^+,z)$ and let $x,y,z$ be independent vertices in~$S$.  If $x<_\sigma y$ and $x\leadsto z$ in~$G-N[y]$, then $x\leadsto y$ in~$G[S]-N[z]$.  In particular, if there are paths from $z$ to both other vertices, each avoiding the closed neighborhood of the third, then $\{x,y,z\}$ is an \textsc{at} in~$G[S]$.
\end{lemma}
\begin{proof}
Take a shortest $x$--$z$ path in~$G-N[y]$.  It is induced in~$G$, so Corollary~\ref{cert:cor:induced-path} puts it in the $\sigma^+$-prefix through $x$.  Since $S$ is consecutive in~$\sigma^+$, any first exit from $S$ along the path would be to a vertex preceding $S$.  Such a vertex, having a neighbor in~$S$, is adjacent to all of $S$, including $y$.  Thus the path stays in~$S$.

By Theorem~\ref{cert:thm:chordal-lbfs}, $\sigma|_S$ is an \textsc{lbfs} ordering of $G[S]$, and it ends at $z$ by the reverse tie rule.  Apply Corollary~\ref{cert:cor:a--z} to that ordering.  If both paths from $z$ exist, the same localization argument puts both in~$S$, and the one from the earlier of $x,y$ in~$\sigma$ supplies the hypothesis for the third path.
\end{proof}

In the following application, it suffices to find one path out of the first vertex of the snapshot.

\begin{lemma}\label{cert:lem:4.9}
  Let~$\sigma$ be an \textsc{lbfs}$^{+}$ ordering of a chordal graph~$G$.  Three vertices~$x$,~$y$, and~$z$ form an \textsc{at} if
  \begin{enumerate}[label={\roman*)}] 
  \item~$y, z\in S({\sigma}, x)$;
  \item~$y <_{\sigma} z$; and
  \item~$x\leadsto z$ in~$G - N[y]$.
  \end{enumerate}
\end{lemma}
\begin{proof}
  We first verify that~$\{x,y,z\}$ is independent.  The path in~$G-N[y]$ implies $xy,yz\notin E(G)$.  Put $S=S(\sigma,x)$.  By the chordal \textsc{lbfs} theorem (Theorem~\ref{cert:thm:chordal-lbfs}), $\sigma|_S$ is an \textsc{lbfs} ordering of $G[S]$ starting at $x$.  It is therefore a breadth-first ordering from $x$ in its component.  Since $y<_\sigma z$ and $xy\notin E(G)$, every neighbor of $x$ in~$S$ precedes $y$ in this restricted search.  Consequently $xz\notin E(G)$.  This argument takes place in~$G[S]$; it does not assume that the unrestricted search starts at $x$.

  We may number the vertices such that~$\sigma(v_{i}) = i$ for all~$i = 1, 2, \ldots, n$.  By assumption, there exists an induced \stpath{x}{z}~$P$ in~$G - N[y]$.  By Corollary~\ref{cert:cor:induced-path},~$\sigma(v) \le \sigma(z)$ for all vertices~$v$ on~$P$.  Thus,~$P$ is a path in the graph~$G[\{v_{1}, v_{2}, \ldots, v_{\sigma(z)}\}] - N[y]$.  Let~$U = \{v_{\sigma(x)}, v_{\sigma(x)+1}, \ldots, v_{\sigma(z)}\}$; note that~$y\in U$ by assumptions~(i) and~(ii).  By the definition of \textsc{lbfs},~$U$ is a module of the subgraph~$G[\{v_{1}, v_{2}, \ldots, v_{\sigma(z)}\}]$, and~$U\setminus N[y]$ is one or multiple components in~$G[\{v_{1}, v_{2}, \ldots, v_{\sigma(z)}\}]  - N[y]$.  Since~$x, z\in U\setminus N[y]$, we have~$V(P)\subseteq U\setminus N[y]$, which means
  \begin{equation}
    \label{cert:eq:13}
    x\leadsto z \text{ in } G[U] - N[y].
  \end{equation}
  Thus,~$x\leadsto y$ in~$G[U] - N[z]$ by Corollary~\ref{cert:cor:a--z}---note that~$\langle v_{\sigma(x)}, v_{\sigma(x)+1}, \ldots, v_{\sigma(z)} \rangle$ is an \textsc{lbfs} ordering of~$G[U]$---and in~$G - N[z]$.
  
  The two paths from $x$ now give the third by Lemma~\ref{cert:lem:tied-path-completion}, applied to the snapshot $S(\sigma,x)$.
\end{proof}

Proposition~\ref{prop:modules-obstructions} describes how an obstruction can meet a module.  As noted in Section~\ref{sec:modules}, if $z$ is the last vertex of an \textsc{lbfs} prefix, any snapshot containing $z$ restricts to a module in the graph induced by that prefix.  The following observation focuses us on the last snapshot that is not~$S({\sigma}, z)$ and contains~$z$.

\begin{corollary}\label{cert:lem:last-snapshot}
Let~$\sigma$ be an \textsc{lbfs} ordering of a chordal graph~$G$, let~$z$ be a vertex of~$G$, and let~$x$ be the last vertex such that~$x <_{\sigma} z$ and~$z\in S({\sigma}, x)$.  If~$x z\not\in E(G)$, then
\[
\{v \mid x \le_{\sigma} v \le_{\sigma} z\} \setminus N[z]
\]
is a component of~$G[\{v \mid v \le_{\sigma} z\}] - N[z]$.
\end{corollary}
\begin{proof}
  We may number the vertices such that~$\sigma(v_{i}) = i$ for all~$i = 1, 2, \ldots, n$, and let~$r = \sigma(x)$ and~$t = \sigma(z)$.  Let~$G' = G[\{v_{1}, v_{2}, \ldots, v_{t}\}]$ and~$C = \{v_{i}\mid r \le i \le t\} \setminus N[v_{t}]$.  The set~$C$ is not empty because~$v_{r}\in C$ by assumption.  We need to show that~$C$ is a component of~$G' - N[v_{t}]$.  Note that~$\langle v_{1}, v_{2}, \ldots, v_{t}\rangle$ is an \textsc{lbfs} ordering of~$G'$, of which~$\{v_{r}, v_{r+1}, \ldots, v_{t}\}$ is a snapshot.  For every~$i$ with~$v_{i}\in C$, we have~$N_{G'}(v_{i})\subseteq \{v_{r}, v_{r+1}, \ldots, v_{t}\}\cup N_{\sigma}(v_{r})$.  Thus,
  \[
    N_{G'}(v_{i})\setminus N[v_{t}]\subseteq \{v_{r}, v_{r+1},\ldots, v_{t}\}\cup N_{\sigma}(v_{r}) \setminus N[v_{t}] = \{v_{r}, v_{r+1}, \ldots, v_{t}\}\setminus N[v_{t}] = C.
  \]
  It remains to show that~$G[C]$ is connected.

  Note that~$\langle v_{1}, v_{2}, \ldots, v_{t} \rangle$ is an \textsc{lbfs} ordering of~$G'$, and hence~$\langle v_{r}, v_{r+1}, \ldots, v_{t} \rangle$ is an \textsc{lbfs} ordering of~$G[S({\sigma}, x)]$.  We number the components of~$G[C] = G[\{v_{r}, v_{r+1},\ldots, v_{t}\}] - N[v_{t}]$ as in Lemma~\ref{cert:lem:G-N[z]}, using the ordering~$\langle v_{r}, v_{r+1},\ldots, v_{t}\rangle$.  If~$G[C]$ is not connected, then~$R_{1}$ is a non-clique module of~$G[\{v_{r}, v_{r+1}, \ldots, v_{t}\}]$.  Let~$v_{s}$ be the first vertex in~$R_{1}$; note that~$r < s < t$.  Then~$\{v_{i}\in N(v_{t})\mid i < s\} = N_{\sigma}(v_{s})$ and~$v_{t}\in S({\sigma}, v_{s})$, violating the selection of~$v_{r}$ (i.e.,~$x$).
\end{proof}

\section[Certification and correctness]{The certification procedure and its correctness}\label{sec:certification}\label{cert:sec:algorithm}

The procedure below finds an asteroidal triple on a chordal input rejected by the final sweep.  Section~\ref{cert:sec:minimal} turns the triple into an inclusion-minimal forbidden induced subgraph.

\subsection{The first violating prefix}\label{sec:first-violation}

Let $\pi$ be the second ordering in Figure~\ref{fig:alg-main}, and $\pi^+=\textsc{lbfs}^{+}(G,\pi)$.  If $\pi^+$ is an interval ordering, we construct an interval model.  Otherwise, we test chordality and return a hole if the test fails.  On the chordal inputs that remain, the second sweep guarantees that $\pi$ is anchored.  The analysis of each return statement applies to any \textsc{lbfs} ordering~$\pi$ for which $\pi^+$ fails the interval-ordering test.  The anchoring condition guarantees that one of these statements is reached.

For clarity, we relabel the vertices so that
\[
  \pi^{+} = \langle v_{1}, v_{2}, \ldots, v_{n} \rangle.
\]
For $i=1,\ldots,n$, put
\[
  G_i=G[\{v_1,\ldots,v_i\}], \qquad S_i=S(\pi^+,v_i),
\]
where $S_i$ is the snapshot at $v_i$ in~$\pi^+$.  Steps~5, 7, and~8 are the three return steps in Figure~\ref{cert:fig:alg-certifying}.

\begin{figure}[ht!]
  \centering 
  \begin{tikzpicture}
    \path (0,0) node[text width=.85\textwidth, inner sep=10pt] (a) {
      \begin{minipage}[t]{\linewidth}

      \small\begin{tabbing}
          AAA\=Aaa\=aaa\=Aaa\=MMMMMAAAAAAAAAAAA\=A \kill
          1.\> number the vertices such that~$\pi^{+}(v_{i}) = i$ for all~$i = 1, 2, \ldots, n$;
          \\
          2.\> $t \leftarrow \min\{i \mid i > 1,  N_{\pi^{+}}(v_{i}) \not\subseteq N[v_{i-1}]\}$;  \\
3. \> $p\leftarrow \max \{i < t \mid v_{t}\in S_{i}\}$;
          \\
          4. \> $q\leftarrow \min \{i \mid v_{i}\leadsto v_{t} \text{ in }G - N[v_{t-1}]\}$;
          \\
          5. \> {\bf if}~$p = q$ {\bf then} \textbf{return}~$\{v_{p}, v_{t-1}, v_{t}\}$;
          \\
          6. \> $v_{\ell}\leftarrow$ the vertex in $S_q$ with smallest $\pi$-index such that $S_q \not\subseteq N[v_\ell]$;
\\
          7. \> {\bf if}~$v_{t}\in N(v_{\ell})$ {\bf then} \textbf{return}~$\{v_{q}, v_{t-1}, v_{t}\}$; \\
          8. \> {\bf if} there exists~$z>t$ such that~$v_{z}\in N(v_{\ell})$ {\bf then} \textbf{return}~$\{v_{p}, v_{t}, v_{z}\}$.
        \end{tabbing}
      \end{minipage}
    };
    \draw[draw=gray!60] (a.north west) -- (a.north east) (a.south west) -- (a.south east);
  \end{tikzpicture}
  \caption{Finding an asteroidal triple on a chordal graph from an anchored ordering $\pi$ whose final sweep $\pi^+$ fails the interval-ordering test.}
  \label{cert:fig:alg-certifying}
\end{figure}

We justify the branch tests of Figure~\ref{cert:fig:alg-certifying}.  

\begin{figure}[ht!]
  \centering\small
  \begin{subfigure}[b]{.48\linewidth}
    \centering
    \begin{tikzpicture}[scale=.7]\small
      \draw (-2, 0) -- (2, 0) (0, 0) -- (0, 2);
      \foreach[count=\i from 3] \n in {1, 2, 4, 5, 7} 
      \node[empty vertex, "$\n$" below] (v\i) at (\i - 5, 0) {};
      
      \foreach \i in {1, 2} {
        \node[empty vertex, "$\inteval{3*\i}$" left] (v\i) at (0, \i) {};
      }
      \foreach \i in {4, 6} 
        \draw (v1) -- (v\i);
        \node at (5, 1.) {
    \begin{minipage}{.5\textwidth}
      \[
        \begin{aligned}
       \tau:  1, 2, [4, 3], 5, 6, 7.
      \\
            \pi:  7, 5, [4, 3], 2, 6, 1.
      \\
      \pi^{+}:  1, 2, [3, 4], 5, 6, \error{7}.
    \end{aligned}
\]
        \end{minipage}
      };
    \end{tikzpicture}
    \caption{$p = q = 1, s = {5}, t = 7$}
    \label{cert:fig:dag-3}
  \end{subfigure}
  \quad
  \begin{subfigure}[b]{.42\linewidth}
    \centering
    \begin{tikzpicture}[scale=.9, every label quotes/.style = {inner sep=1.5pt, sloped, auto}]\small

      \foreach[count=\x from -1] \v in {6, 4, 7}
        \node[empty vertex, "$\v$" below] (\v) at (\x, 0) {};
      \foreach[count=\x from -1] \v/\p in {3/, 2/above left, 5/}
        \node[empty vertex, "$\v$" \p] (\v) at (\x, 1) {};
          
      \foreach \v in {6, 3, 2, 5, 7} 
      \draw (4)--(\v);
      \draw (6)--(3)--(2)--(5)--(7);
      \draw (2) -- ++ (0, 1) node[empty vertex, "$1$" left] (1) {};
      \node at (3.6, 1.) {
    \begin{minipage}{.5\textwidth}
      \[\begin{aligned}
       \tau:  1, 2, [3, 4, 5], 6, 7.
      \\
       \pi:  7, [4, 5], 2, 3, 6, 1.
      \\
       \pi^{+}:  1, 2, [3, 4, 5], \error{6}, 7.
    \end{aligned}
\]
        \end{minipage}
      };
    \end{tikzpicture}
    \caption{$p = 1, q = s = {3}, t = 6$}
    \label{cert:fig:whipping-top}
  \end{subfigure}

  \medskip
  \begin{subfigure}[b]{.48\linewidth}
    \centering
    \begin{tikzpicture}[scale=.7, yscale=.7]\small
      \draw (-2, 0) -- (2, 0) (0, 0) -- (0, 3);
      \foreach[count=\i from 3] \n in {7, 4, 5, 6, 8} 
      \node[empty vertex, "$\n$" below] (v\i) at (\i - 5, 0) {};
      
      \foreach \i in {1, 2, 3} {
        \node[empty vertex, "$\i$" left] (v\i) at (0, {4-\i}) {};
      }
      \foreach \i in {4, 6} 
        \draw (v3) -- (v\i);
        \node at (5.25, 1.75) {
    \begin{minipage}{4cm}
    \[\begin{aligned}
       \tau:  1, 2, 3, [4, 5, 6], 7, 8.
      \\
            \pi:  8, 6, [3, 5], 4, 2, 7, 1.
      \\
      \pi^{+}:  1, 2, 3, [4, 5, 6], \error{7}, 8.
    \end{aligned}
\]
        \end{minipage}
      };
    \end{tikzpicture}
    \caption{$p = 1, q = s = 4, t = 7$.}
    \label{cert:fig:step-8-case-2}
  \end{subfigure}
  \caption{Executions of the algorithm on chordal non-interval graphs.  The red vertex in the ordering~$\pi^{+}$ is the first violating the interval ordering.  The indices are defined in Section~\ref{cert:sec:algorithm}.
}
  \label{cert:fig:sun-long-claw}
\end{figure}
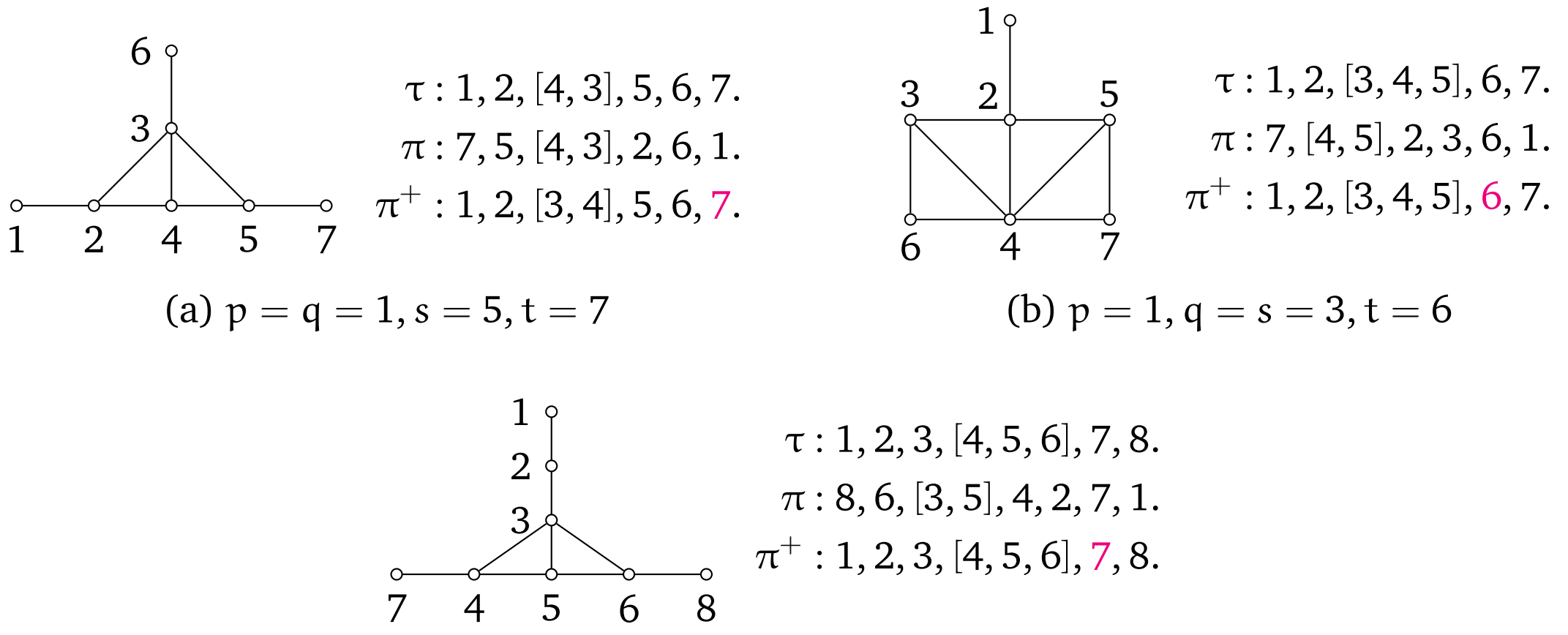

The algorithm begins by identifying the smallest index $t$ such that the interval ordering property is violated at $v_t$:
\[
  N_{\pi^{+}}(v_{t}) \not\subseteq N[v_{t-1}].
\]
By Proposition~\ref{cert:lem:interval-ordering} and the minimality of~$t$, the prefix $\langle v_1,\ldots,v_{t-1}\rangle$ is an interval ordering of~$G_{t-1}$.  The graph~$G_t$ may still be an interval graph.  Corollary~\ref{cert:lem:first-violation} gives $v_{t-1}v_t\notin E(G)$.

We take~$p$ to be the largest number such that \[
  p < t \text{ and }   v_{t}\in S_{p}.
\]
Note that~$p$ exists because~$1 < t$ and~$v_{t}$ is in~$S_{1} = V(G)$.  The following is immediate from Corollaries~\ref{cert:cor:induced-path} and~\ref{cert:lem:last-snapshot}.

\begin{lemma}\label{cert:lem:2.1}
  The vertex~$v_{p}$ is not adjacent to~$v_{t}$, and~$p$ is the smallest number such that~$v_{p}\leadsto v_{t-1}$ in~$G - N[v_{t}]$. \end{lemma}
\begin{proof}
  Suppose that~$v_{p}$ is adjacent to~$v_{t}$.  Then~$p < t-1$ by Corollary~\ref{cert:lem:first-violation}, and~$v_{p}$ is adjacent to~$v_{p+1}$ since~$\pi^{+}$ is an \textsc{lbfs} ordering.  Thus,~$N_{\pi^{+}}(v_{p+1}) = N_{\pi^{+}}(v_{p})\cup \{v_{p}\}\subseteq N(v_{t})$ and~$v_{t}\in S_{p+1}$, violating the selection of~$p$.

  By Corollary~\ref{cert:lem:last-snapshot},~$\{v_{p}, v_{p+1}, \ldots, v_{t}\} \setminus N[v_{t}]$ is a component of~$G_{t} - N[v_{t}]$.  Since neither~$v_{p}$ nor~$v_{t-1}$ is in~$N[v_{t}]$, we have~$v_{p}\leadsto v_{t-1}$ in~$G - N[v_{t}]$.  To show the minimality of~$p$, suppose that there exists some~$x < p$ such that~$v_{x}\leadsto v_{t-1}$ in~$G - N[v_{t}]$.  By Corollary~\ref{cert:cor:induced-path},~$v_{x}\leadsto v_{t-1}$ in~$G_{t} - N[v_{t}]$, violating Lemma~\ref{cert:lem:G-N[z]}(iii).
\end{proof}

\subsection{Locating an asteroidal triple}

Let $q$ be the smallest index such that $v_q\leadsto v_t$ in~$G-N[v_{t-1}]$.  We have $q\ge p$.  Indeed, if $q<p$, Corollary~\ref{cert:cor:induced-path} puts a shortest such path in~$G_t$.  The path would enter the module $\{v_p,\ldots,v_t\}$ of $G_t$ from an outside vertex adjacent to every vertex of the module, including $v_{t-1}$.

Thus Step~5 of Figure~\ref{cert:fig:alg-certifying} tests $p=q$, equivalently $v_p\leadsto v_t$ in~$G-N[v_{t-1}]$.  In this case $\{v_p,v_{t-1},v_t\}$ is an \textsc{at} by Lemma~\ref{cert:lem:4.9}, as illustrated in Figure~\ref{cert:fig:dag-3}.  In Figures~\ref{cert:fig:whipping-top} and~\ref{cert:fig:long-claw}, every $v_p$--$v_t$ path visits a neighbor of $v_{t-1}$.  For the remaining steps, assume that
\begin{equation}
  \label{cert:eq:22}
  v_{p}\not\leadsto v_{t} \text{ in } G - N[v_{t-1}].
\end{equation}
Let $s$ be the smallest index such that $v_s\in N_{\pi^{+}}(v_t)\setminus N[v_{t-1}]$.

\begin{lemma}\label{cert:lem:q-snapshot}
Under assumption~\eqref{cert:eq:22}, the following hold:
\begin{enumerate}[label={\roman*)}] 
  \item $p < q \le s$;
  \item $S_{q} = \{v_{q}, v_{q+1},\ldots, v_{t-1}\}$; and
  \item $N(v_{p}) \cap \{v_{q}, v_{q+1}, \ldots, v_{t}\} = \varnothing$.
  \end{enumerate}
\end{lemma}
\begin{proof}
  (i) Since Step~5 does not return, $p<q$.  The edge $v_sv_t$ lies in~$G-N[v_{t-1}]$, so $q\le s$.

  (ii) By Proposition~\ref{cert:lem:snapshot}, it suffices to show that~$v_{t-1}\in S_{q}$ and~$v_{t}\not\in S_{q}$.  If there exists~$x < q$ such that~$v_{x}\in N(v_{q}) \setminus N(v_{t-1})$, then~$v_{x}\leadsto v_{t}$ in~$G - N[v_{t-1}]$: we can extend a \stpath{v_{q}}{v_{t}} into a \stpath{v_{x}}{v_{t}}.  This would violate the selection of~$q$, and hence~$N_{\pi^{+}}(v_{q}) \subseteq N(v_{t-1})$ and~$v_{t-1}\in S_{q}$.  Since~$p < q$, it follows from the selection of~$p$ that~$v_{t}\not\in S_{q}$.

  (iii) We have seen in Lemma~\ref{cert:lem:2.1} that~$v_{p} v_{t}\notin E(G)$.  Suppose first that~$v_{p}$ is adjacent to~$v_{i}$ for some~$i= q, q+1,\ldots, t-1$.  Since~$p < q$ and~$v_{i}\in S_{q}$, the vertex~$v_{p}$ is also adjacent to~$v_{q}$ and~$v_{t-1}$.  Since~$\pi^{+} = \textsc{lbfs}^{+}(G, \pi)$, the vertex~$v_{p}$ is the last of~$\pi|_{S_{p}}$.  By the perfect elimination theorem (Theorem~\ref{thm:peo}), applied to the \textsc{lbfs} ordering~$\pi$ and the vertex set~$S_{p}$, vertices~$v_{q}$ and~$v_{t-1}$ are adjacent, violating the selection of~$q$.
\end{proof}

In summary, the \textsc{lbfs} ordering~$\pi^{+}$ has the following structure, under assumption~\eqref{cert:eq:22},
\[
 v_{1}, v_{2},\ldots, \underbrace{\big[v_{p}, v_{p+1}, \ldots, \overbrace{[v_{q}, v_{q+1}, \ldots, v_{t-1}]}^{S_{q}}, v_{t}, \ldots \big]}_{S_{p}}, \ldots, v_{n}.
\]

As noted above, the subgraph~$G_{t}$ might be an interval graph, and then we have to go further than~$t$ to locate an \textsc{at}.  For this purpose, we need to use the ordering~$\pi$.  Let~$v_{\ell}$ be the first non-universal vertex of~$G[S_{q}]$ that appears in~$\pi$, i.e.,
\begin{equation}
  \label{cert:eq:23}
  \pi(v_{\ell}) = \min\{\pi(v_{i}) \mid v_{i}\in S_{q}, S_{q}\not\subseteq N[v_{i}]\}.  
\end{equation}
The following lemma says that~$S_{q}\not\subseteq N[v_{\ell}]$ if and only if~$v_{q}\not\in N[v_{\ell}]$.

\begin{lemma}\label{cert:lem:ell}
  It holds that~$q < \ell \le t - 1$, and~$v_{q} v_{\ell}\not\in E(G)$.
\end{lemma}
\begin{proof}
Since~$v_{\ell}$ is selected from~$S_{q}$, it follows from Lemma~\ref{cert:lem:q-snapshot} that~$q \le \ell \le t - 1$.  By the chordal \textsc{lbfs} theorem (Theorem~\ref{cert:thm:chordal-lbfs}),~$\pi|_{S_{q}}$ is an \textsc{lbfs} ordering of~$G[S_{q}]$, and it ends at~$v_{q}$ because~$\pi^{+} = \textsc{lbfs}^{+}(G, \pi)$.  Hence,~$\ell\ne q$.  If~$v_{\ell}$ is adjacent to~$v_{q}$, it is universal in~$G[S_{q}]$, violating~\eqref{cert:eq:23}.
\end{proof}

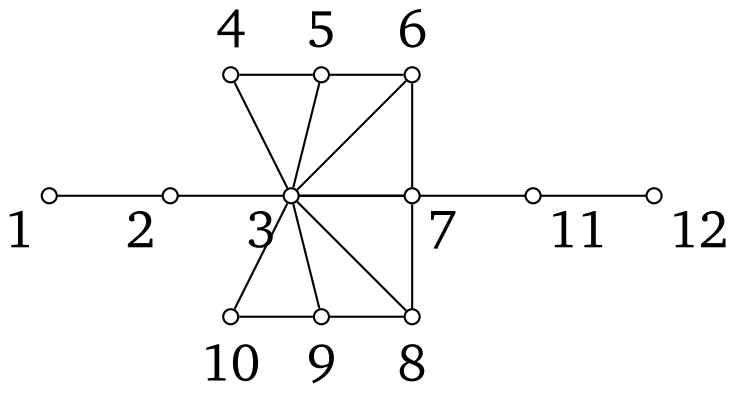
\begin{figure}[ht!]
  \centering\small
    \begin{tikzpicture}[scale=.8, every label quotes/.style = {inner sep=1.5pt, sloped, auto}]\small
      \draw (1, 0) -- (6, 0);
\foreach[count=\i] \n in {1, 2, 3} 
      \node[empty vertex, "$\n$" below left] (v\n) at (\i, 0) {};
      \foreach[count=\i from 4] \n in {7, 11, 12} 
      \node[empty vertex, "$\n$" below right] (v\n) at (\i, 0) {};
      \foreach \i in {1, -1} {
\foreach \j in {0, 1, 2} {
          \pgfmathsetmacro{\n}{int((7+ (\j- 3)*\i))}
          \node[empty vertex, , label={90*\i}:$\n$] (v\n) at (2.5+\j*.75, 0+\i) {};
          }
      }
      \foreach \i in {4, ..., 10} \draw (v3) -- (v\i);
      \foreach \i in {4, ..., 9} \draw (v\i) -- (v\inteval{\i+1});
      \node at (11.5, 0.25) {
        \begin{minipage}{.38\textwidth}
    \[\begin{aligned}
      & \tau: & 1, 2, 3, [10, 9, 8, 7, 6, 5, 4], 11, 12.
      \\
      & \pi: & 12, 11, 7, [3, [8, 6]], 9, 5, 10, 4, 2, 1.
      \\
      & \pi^{+}: & 1, 2, 3, [4, 5, 6, 7, 8, 9, 10], \error{11}, 12.
    \end{aligned}
\]
          \end{minipage}
      };

    \end{tikzpicture}
\caption{Step~7 returns the asteroidal triple $\{4,10,11\}$. Here $p=1$, $q=4$, $\ell=7$, and $t=11$.}
  \label{cert:fig:case-2.1.2}
\end{figure}

If~$v_{\ell}$ is exposed from~$S_{q}$ in~$\pi^{+}$ (i.e.,~$N(v_{\ell})\setminus (N_{\pi^{+}}(S_{q})\cup S_{q})\ne \varnothing$), then its neighbor after~$S_{q}$ is the missing vertex of an \textsc{at}.  By Lemma~\ref{cert:lem:q-snapshot}, $G[S_q]$ is an induced subgraph of the interval graph $G_{t-1}$.  Let $U$ be its universal vertices and put $M=S_q\setminus U$.  The ordering $\pi|_M$ starts at $v_\ell$, whereas $\pi^+|_M$ ends at $v_{t-1}$.  Since $M$ is a module of $G[S_q]$, Lemma~\ref{lem:localized-return} gives
\[
v_\ell=v_{t-1}
\quad\Longleftrightarrow\quad
v_\ell\text{ is an end vertex of }G[M].
\]
Deleting universal vertices preserves end-vertex membership for the remaining vertices: restrict an \textsc{lbfs} ending there in one direction, and prepend the universal vertices in the other.  Thus the same equivalence holds with $G[S_q]$.  We separate into two cases based on whether~$v_{\ell}$ is adjacent to~$v_{t}$; they correspond to steps~7 and 8 of Figure~\ref{cert:fig:alg-certifying}, respectively.  See Figure~\ref{cert:fig:case-2.1.2} for an example of the first case.
\begin{lemma}\label{cert:lem:ell-t}
  If~$v_{\ell}$ is adjacent to~$v_{t}$, then~$\{v_{q}, v_{t-1}, v_{t}\}$ is an \textsc{at}.
\end{lemma}
\begin{proof}
  We first note that~$\{v_{q}, v_{t-1}, v_{t}\}$ is an independent set.  The vertex~$v_{t - 1}$ is nonadjacent to~$v_{q}$ by the selection of~$q$ and nonadjacent to~$v_{t}$ by Corollary~\ref{cert:lem:first-violation}.  By Lemma~\ref{cert:lem:ell},~$q < \ell < t$, and
  \begin{equation}
    \label{cert:eq:9}
    v_{\ell}\in N(v_{t})\setminus N(v_{q}).
  \end{equation}
Hence,~$v_{q}$ and~$v_{t}$ are not adjacent by the perfect elimination theorem (Theorem~\ref{thm:peo}).

  By the selection of~$q$, we have~$v_{q}\leadsto v_{t}$ in~$G - N[v_{t-1}]$.  By Corollary~\ref{cert:lem:last-snapshot},~$v_{q}\leadsto v_{t-1}$ in~$G - N[v_{t}]$.  It remains to show that~$v_{t-1} \leadsto v_{t}$ in~$G - N[v_{q}]$.  Let~$U$ be the set of universal vertices of the subgraph~$G[S_{q}]$.
  Because of~\eqref{cert:eq:9}, it suffices to show \begin{equation}
    \label{cert:eq:11}
    v_{t-1} \leadsto v_{\ell} \text{ in } G[S_{q}] - N[v_{q}] = G[S_{q}\setminus U] - N[v_{q}].
  \end{equation}
  We consider the \textsc{lbfs} ordering~$\pi|_{S_{q}\setminus U}$ of~$G[S_{q}\setminus U]$ (Theorem~\ref{cert:thm:chordal-lbfs}), which starts with~$v_{\ell}$ and ends at~$v_{q}$.  Claim~\eqref{cert:eq:11} holds vacuously if~$G[S_{q}] - N[v_{q}]$ is connected.  Hence, we assume otherwise, and we number the components of~$G[S_{q}] - N[v_{q}]$ as in Lemma~\ref{cert:lem:G-N[z]}, using the ordering~$\pi|_{S_{q}\setminus U}$.  In particular,~$v_{\ell}\in C_{1}$, and Claim~\eqref{cert:eq:11} is equivalent to~$v_{t-1}\in C_{1}$.  Suppose for contradiction that~$v_{t-1}\in C_{i}$ for some~$i > 1$, which means that~$v_{\ell}$ and~$v_{t-1}$ are not adjacent.  Note that
  \[
    v_{q}, v_{t-1}\in R_{1}.
  \]
  By the selection of~$q$, there is an induced \stpath{v_{t}}{v_{q}}~$P$ in~$G - N[v_{t-1}]$; let~$v_{x}$ be the neighbor of~$v_{t}$ on~$P$.  Note that~$x< t$ by Corollary~\ref{cert:cor:induced-path}, and~$x \ge q$ by the selection of~$q$.  Thus,~$v_{x}\in S_{q}\setminus U$.  Note that~$v_{x}$ and~$v_{\ell}$ are adjacent if~$\ell \ne x$ because they are both adjacent to~$v_{t}$ and~$\pi^{+}$ is a perfect elimination ordering.  Hence,~$v_{x}\in N[C_{1}]$.  This contradicts Lemma~\ref{cert:lem:G-N[z]}(iii) because~$v_{x} \leadsto v_{q}$ in~$G[S_{q}] - N[v_{t-1}]$.
\end{proof}

\begin{lemma}\label{cert:lem:ell-z}
If~$v_{\ell}$ is adjacent to~$v_{z}$ for some~$z > t$ but not~$v_{t}$, then~$\{v_{p}, v_{t}, v_{z}\}$ is an \textsc{at}.
\end{lemma}
\begin{proof}
  We first note that~$\{v_{p}, v_{t}, v_{z}\}$ is an independent set.  We have seen in Lemma~\ref{cert:lem:2.1} that~$v_{p} v_{t}\notin E(G)$.  The vertex~$v_{\ell}$ is not adjacent to~$v_{t}$ (by assumption) or~$v_{p}$ (by Lemma~\ref{cert:lem:q-snapshot}).  Since~$p < \ell < t < z$, the vertex~$v_{z}$ cannot be adjacent to~$v_{p}$ or~$v_{t}$ by the perfect elimination theorem (Theorem~\ref{thm:peo}).

  Since~$v_{\ell} \in N(v_{z})\setminus N[v_{t}]$, to show~$v_{p}\leadsto v_{z}$ in~$G - N[v_{t}]$, it suffices to show~$v_{p}\leadsto v_{\ell}$ in~$G - N[v_{t}]$.  By Lemma~\ref{cert:lem:2.1},~$v_{p}\leadsto v_{t-1}$ in~$G - N[v_{t}]$.  Let~$P$ be an induced \stpath{v_{p}} {v_{t-1}} in~$G - N[v_{t}]$.  Note that~$P$ is a path in~$G_{t-1}$ by Corollary~\ref{cert:cor:induced-path}.  Since~$\{v_{p}, v_{p+1}, \ldots, v_{t-1}\}$ and~$\{v_{q}, v_{q+1}, \ldots, v_{t-1}\}$ are modules of~$G_{t-1}$, for every~$v_{i}\in V(P)$ with~$i \ne t-1$, we have~$p \le i < q$.  Thus, replacing~$v_{t-1}$ with~$v_{\ell}$ on~$P$ leads to a \stpath{v_{p}} {v_{\ell}}, which is in~$G - N[v_{t}]$.

Likewise, to show~$v_{z}\leadsto v_{t}$ in~$G - N[v_{p}]$, it suffices to show~$v_{\ell}\leadsto v_{t}$ in~$G - N[v_{p}]$.  Since~$\pi^{+} = \textsc{lbfs}^{+}(G, \pi)$, the orderings~$\pi|_{S_{p}}$ and~$\pi|_{S_{q}}$ end with~$v_{p}$ and~$v_{q}$, respectively.  Together with the selection of~$\ell$, we have
  \begin{equation}
    \label{cert:eq:19}
    v_{\ell}<_{\pi} v_{s} \le_{\pi} v_{q} <_{\pi} v_{p},
  \end{equation}
  where the first inequality is strict because~$v_{\ell} \not\in N(v_{t})$.  We number the components of~$G[S_{p}] - N[v_{p}]$ as in Lemma~\ref{cert:lem:G-N[z]}, using the \textsc{lbfs} ordering~$\pi|_{S_{p}}$.  Let~$C_{i}$ and~$C_{j}$ be the components that contain~$v_{\ell}$ and~$v_{s}$, respectively.  Since~$v_{t}\in N(v_{s})\setminus N(v_{p})$ (Lemma~\ref{cert:lem:q-snapshot}), it is in~$C_{j}$.  We need to show that~$i = j$.  Suppose for contradiction that they are not equal.  By~\eqref{cert:eq:19} and Lemma~\ref{cert:lem:G-N[z]}(ii),~$i < j$, and
  \[
    v_{q}, v_{t} \in R_{i}.
  \]
  Since~$v_{\ell} \in C_{i}$, all the vertices in~$N(v_{\ell})\cap N(v_{q})\cap S_{p}$ are in~$N(R_{i})$, and hence are adjacent to~$v_{t}$ by Lemma~\ref{cert:lem:G-N[z]}(i).  But then~$v_{t}\in S_{q}$, violating Lemma~\ref{cert:lem:q-snapshot}.

  It remains to show~$v_{p}\leadsto v_{t}$ in~$G - N[v_{z}]$.  It follows from Lemma~\ref{cert:lem:4.9} if~$v_{z} \in S_{p}$.  Hence,~$v_{z} \not\in S_{p}$.  There exists a vertex~$v_{x}\in N_{\pi^{+}}(v_{p})\setminus N(v_{z})$.  Then~$v_{p} v_{x} v_{t}$ is a path in~$G - N[v_{z}]$.
\end{proof}

The preceding lemmas justify each of the three return steps.  Anchoring rules out the case in which all three tests fail.

\begin{lemma}\label{cert:lem:AT-complete}
  If $G$ is chordal but not an interval graph, the procedure in Figure~\ref{cert:fig:alg-certifying} returns an asteroidal triple in~$O(n+m)$ time.
\end{lemma}
\begin{proof}
Since $G$ is chordal, $\pi$ is anchored by Lemma~\ref{lem:exposure-sweep}.  Since $G$ is non-interval, $\pi^+$ fails the interval-ordering test.

If $p=q$, then $\{v_p,v_{t-1},v_t\}$ is an asteroidal triple by Lemma~\ref{cert:lem:4.9}, which justifies Step~5.  Steps~7 and~8 are correct by Lemmas~\ref{cert:lem:ell-t} and~\ref{cert:lem:ell-z}, respectively.

Suppose none of these steps returns.  Then $p<q$ and $N(v_\ell)\subseteq\{v_1,\ldots,v_{t-1}\}$.  Put $T=S(\pi,v_\ell)$ and let $W$ consist of the non-universal vertices of $G[S_q]$.  Every earlier neighbor of $v_\ell$ in~$\pi$ that belongs to $S_q$ is universal in~$G[S_q]$, by the choice of $v_\ell$.  Every such neighbor outside $S_q$ precedes $S_q$ in~$\pi^+$ by Lemma~\ref{cert:lem:q-snapshot}, so it is adjacent to $v_q$ by the snapshot property.  Thus $N_\pi(v_\ell)\subseteq N(v_q)$.  The $+$ tie rule puts $v_q$ last in $\pi|_{S_q}$, so $v_q\in T$.  By contiguity, $T$ contains every vertex of $S_q$ at or after $v_\ell$ in~$\pi$, including all of $W$.

If a neighbor $v_i$ of $v_\ell$ follows $T$ in~$\pi$, it lies outside $S_q$ by the preceding observation.  Since $v_i$ precedes $S_q$ in~$\pi^+$, it is adjacent to both $v_q$ and~$v_\ell$.  Both precede $v_i$ in~$\pi$, so the perfect elimination theorem makes them adjacent, contradicting Lemma~\ref{cert:lem:ell}.  Thus $v_\ell$ is unexposed from~$T$.  By condition~\ref{cond:anchor-exposed}, $T$ has no exposed vertex and hence is a module of~$G$.  By condition~\ref{cond:anchor-end}, there is an \textsc{lbfs} ordering $\lambda$ of $G[T]$ ending at $v_\ell$.

The set $W$ is a module of $G[S_q]$ because every vertex of $S_q\setminus W$ is universal there.  By module restriction, $\pi^+|_T$ is an \textsc{lbfs} ordering of $G[T]$.  Its snapshot at $v_q$ is $S_q\cap T$, since vertices outside $T$ update the labels of all vertices of $T$ uniformly.  As $W\subseteq T$, it is also a module of $G[S_q\cap T]$.  The chordal \textsc{lbfs} theorem (Theorem~\ref{cert:thm:chordal-lbfs}), applied inside $G[T]$, makes $\lambda|_W$ an \textsc{lbfs} ordering of $G[W]$ ending at~$v_\ell$.  Now $G[W]$ is an induced subgraph of the interval graph $G_{t-1}$, and $v_{t-1}\in W$ because it misses $v_s\in S_q$.  Lemma~\ref{lem:localized-return} applied to $\pi,\pi^+$ with snapshot $S_q$ and module~$W$ gives $v_\ell=v_{t-1}$.

Both $v_s$ and~$v_{t-1}$ belong to $W$ and therefore to $T$.  Since $v_t$ sees $v_s$ and misses $v_{t-1}$, it belongs to the module~$T$.  For any $y\in T$, every neighbor of $T$ outside $T$ is adjacent to~$y$, so a path in $G-N[y]$ starting in $T$ stays in $T$.  In particular, the path from $v_{t-1}$ to $v_p$ in $G-N[v_t]$ given by Lemma~\ref{cert:lem:2.1} lies in~$G[T]$.

Number the components of $G[T]-N_{G[T]}[v_{t-1}]$ as in Lemma~\ref{cert:lem:G-N[z]}, using $\lambda$, and let $C_i$ and~$C_j$ contain $v_t$ and~$v_p$, respectively.  These components are distinct by the choice of $q$ and $p<q$.  If $j<i$, then $v_t,v_{t-1}\in R_j$ and the module property gives $N_{G[T]}(R_j)\subseteq N(v_t)$.  By Lemma~\ref{cert:lem:G-N[z]}(iii), there is no path from $v_p$ to $v_{t-1}$ in $G[T]-N[v_t]$, a contradiction.  Hence $i<j$.  Now $v_p,v_{t-1}\in R_i$ and $N_{G[T]}(R_i)\subseteq N(v_p)$, so the same lemma rules out a path from $v_t$ to $v_{t-1}$ in $G[T]-N[v_p]$.

The independent vertices $v_{t-1},v_t,v_p$ all belong to $S_p$, and $v_{t-1}<_\pi v_t$ because $v_{t-1}=v_\ell$ is first in $\pi|_T$.  Applying Lemma~\ref{cert:lem:tied-path-completion} to the path from $v_{t-1}$ to $v_p$ avoiding $N[v_t]$ gives $v_{t-1}\leadsto v_t$ in~$G[S_p]-N[v_p]$, a contradiction.

Section~\ref{sec:implementation} proves the $O(n+m)$ running time.
\end{proof}

\section[Minimal forbidden subgraphs]{Extracting minimal forbidden induced subgraphs}\label{cert:sec:minimal}

On a chordal input rejected by the final sweep, Figure~\ref{cert:fig:alg-certifying} returns an \textsc{at} in Step~5, 7, or~8.  We use its avoiding paths to extract a Lekkerkerker--Boland graph.  We say that a set~$U$ of vertices \emph{witnesses} an \textsc{at}~$T$ if~$T$ remains an \textsc{at} in~$G[U]$.  When an \textsc{at} is witnessed by a constant number (no more than ten in the proofs of this section) of vertices, we do not further explain how to extract a Lekkerkerker--Boland graph.  Since the induced subgraph has constant size, we can enumerate all nonempty vertex subsets and all bijections to the Lekkerkerker--Boland templates of order at most ten in Figure~\ref{cert:fig:non-interval}.  Both the candidate order and the number of templates of these orders are bounded by a constant.  The returned induced graph is checked against the complete adjacency pattern of its template, so the procedure returns an inclusion-minimal obstruction.  The two parameterized families in the figure are infinite in general; only their instances of order at most ten are involved in this bounded enumeration.  In other words, we only give an exact description of the Lekkerkerker--Boland graph when it is isomorphic to Figure~\ref{cert:fig:dag} or~\ref{cert:fig:ddag}.  On these bounded chordal candidates, the Java implementation deletes vertices while preserving an asteroidal triple, testing for one by finding components after deleting each closed neighborhood.

By the choice of $t$ and Proposition~\ref{cert:lem:interval-ordering}, the prefix of $\pi^+$ of length $t-1$ is an interval ordering of~$G_{t-1}$.  We use the corresponding interval representation, with endpoints for $1\le i<t$ given by
\[\begin{aligned}
  \lp(v_{i}) &= i,
  \\
  \rp(v_{i}) &= \max\{j\mid j<t,\ v_{j}\in N[v_{i}]\}.
\end{aligned}
\]
See Figure~\ref{cert:fig:find-lb-1} for an example.  All the~$t-1$ left endpoints are distinct, and for~$i, j \in \{1, 2, \ldots, t-1\}$,
\begin{equation}
  \label{cert:eq:10}
  \lp(v_{i}) < \lp(v_{j}) \Longleftrightarrow i < j \Longleftrightarrow v_{i} <_{\pi^{+}} v_{j}.
\end{equation}

We separate the discussion based on how the \textsc{at} was identified in Figure~\ref{cert:fig:alg-certifying}.

\subsection[First prefix (Steps~5 and~7)]{Extraction from the first violating prefix (Steps~5 and~7)}  Recall that~$\{v_{q}, v_{t-1}, v_{t}\}$ is the returned \textsc{at}, where~$p = q$ in step~5.
By Corollary~\ref{cert:cor:induced-path}, the first~$t$ vertices witness the \textsc{at}, and hence~$G_{t}$ is not an interval graph.  We are going to extract a Lekkerkerker--Boland subgraph of~$G_{t}$.  Since the graph~$G_{t-1}$ is an interval graph, the Lekkerkerker--Boland subgraph must contain~$v_{t}$, but not necessarily~$v_{q}$ or~$v_{t-1}$.  Indeed, the vertex~$v_{t}$ has to be in the \textsc{at} of the Lekkerkerker--Boland subgraph.

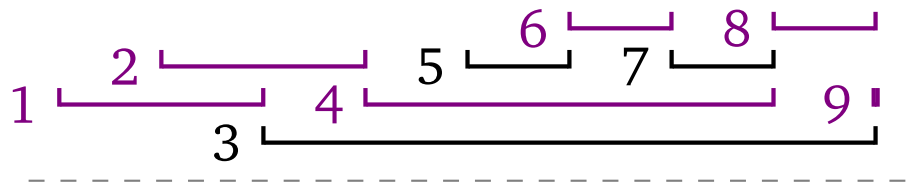
\begin{figure}[ht!]
  \centering\small

    \begin{tikzpicture}[label distance=-2pt, scale=.9,
      obstruction vertex/.style={empty vertex,draw=violet},
      other vertex/.style={empty vertex,draw=gray!65}]\small
      \foreach \x/\lab in {-2/9,-1/8,1/6,2/10}
        \node[obstruction vertex,label=below:$\lab$] (v\lab) at (\x,0) {};
      \node[obstruction vertex,label=below right:$4$] (v4) at (0,0) {};
      \node[obstruction vertex,label=above left:$2$] (v1) at (0,1) {};
      \node[obstruction vertex,label=above left:$1$] (v2) at (0,2) {};
      \node[other vertex,label=above left:$3$] (v3) at (-1,.8) {};
      \node[other vertex,label=above:$5$] (v5) at (1,.8) {};
      \node[other vertex,label=left:$7$] (v7) at (0,-.75) {};
      \node[other vertex,label=right:$11$] (v11) at (0,-1.5) {};
      \begin{scope}[on background layer]
        \foreach \i in {4,6,8} \draw[gray!55] (v7)--(v\i)--(v3);
        \draw[gray!55] (v7)--(v11) (v7)--(v3)--(v5)
          (v1)--(v3) (v2)--(v3)--(v9) (v4)--(v5)--(v6);
        \draw[thick,violet] (v10)--(v6)--(v4)--(v1)--(v2)
          (v4)--(v8)--(v9);
      \end{scope}
      \node[anchor=south] at (6.25, .25) {
    \begin{minipage}{.45\textwidth}
    \[\begin{aligned}
      & \tau: & 10, 6, [5, [4, 3], 7], 8, 2, 9, 1, 11.
      \\
      & \pi: & 11, 7, [6, [4, 3], 8], 5, 10, 2, 9, 1.
      \\
      & \pi^{+}: & 1, [2, 3], 4, [5, 6, 7, 8], 9, \error{10}, 11.
    \end{aligned}
\]
        \end{minipage}
      };
      \node[anchor=north] at (0, -2.5) {(a)};
      \node[anchor=north] at (6.25, 0) {(b) $p = q = 1$,~$s = 6, t = 10$.};
      \node[anchor=north] at (6.5, -2.5) {(c)};      
    \begin{scope}[shift={(3, -2.3)}, xscale=.75, yscale=1.4]
      \begin{scope}[every path/.style={{|[right]}-{|[left]}}]
\foreach[count=\i] \l/\r/\y/\c in {1/3/2/violet, 2/4/3/violet, 
3/9/1/, 4/8/2/violet, 5/6/3/, 6/7/4/violet, 7/8/3/, 8/9/4/violet, 
          8.98/9.02/2/violet}{
          \draw[\c, thick] (\l-.02, \y/5) node[left] {$\i$} to (\r+.02, \y/5);
        }
      \end{scope}
      \draw[dashed, gray] (.7, 0) -- (9.3, 0);
    \end{scope}
    \end{tikzpicture}
  
\caption{(a) The graph; (b) the \textsc{lbfs} orderings produced; (c) the interval model of~$G_{t-1}$.  The paths~$10,6,4, 8, 9$ and~$10,6,4, 2, 1$ share the first three vertices.}
  \label{cert:fig:find-lb-1}
\end{figure}

We start with finding in~$G_{t} - N[v_{t-1}]$ a shortest \stpath{v_{t}}{v_{q}}
\[
  P_{t, q} = u_{1} u_{2} \cdots u_{a},
\]
where~$u_{1} = v_{t}$ and~$u_{a} = v_{q}$, and in~$G_{t} - N[v_{q}]$ a shortest \stpath{v_{t}}{v_{t-1}}
\[
  P_{t, t-1} = w_{1} w_{2} \cdots w_{b},
\]
where~$w_{1} = v_{t}$ and~$w_{b} = v_{t-1}$.  They exist because~$\{v_{q}, v_{t-1}, v_{t}\}$ is an \textsc{at} of $G_t$.  Note that~$a>2$ and~$b>2$ since~$\{v_{q}, v_{t-1}, v_{t}\}$ is an \textsc{at}.  The two paths may share the first three vertices, i.e., $u_{2} = w_{2}$ and~$u_{3} = w_{3}$, but not more.  More specifically, we have the following observations on the paths~$P_{t, q}$ and~$P_{t, t-1}$.  It is worth noting that we cannot be sure about the relation between~$\lp(w_{2})$ and~$\lp(w_{3})$.

\begin{proposition}\label{cert:lem:remark1}
  \begin{enumerate}[label={\roman*)}] 
  \item $\{u_{2}, u_{3}, \ldots, u_{a}\}\cup\{w_{2}, w_{3}, \ldots, w_{b}\} \subseteq S_{q}$.
  \item Vertices~$u_{2}$ and~$w_{2}$ are either identical or adjacent.  \item $\lp(w_{3}) < \lp(w_{4}) < \cdots < \lp(w_{b})$.
  \item $\lp(u_{a}) < \lp(u_{a-1}) < \cdots < \lp(u_{2})$.
\item If~$u_{i} w_{j}\in E(G)$ with~$j > i+1$, then~$i = a - 1$; if~$u_{i} w_{j}\in E(G)$ with~$j < i - 1$, then~$j = b - 1$.
  \end{enumerate}
\end{proposition}
\begin{proof}
  (i) By Corollary~\ref{cert:cor:induced-path}, $u_{i} <_{\pi^{+}} v_{t}$ for all~$i = 2, 3, \ldots, a$.  By definition, the path~$P_{t, q}$ cannot visit any vertex in~$N_{\pi^{+}}(v_{q})\subseteq N(v_{t-1})$.  Thus,~$\{u_{2}, u_{3}, \ldots, u_{a}\} \subseteq S_{q}$.  Similarly, $\{w_{2}, w_{3}, \ldots, w_{b}\} \subseteq S_{q}$.
  
(ii) It follows from Claim (i) and the perfect elimination theorem (Theorem~\ref{thm:peo}).

(iii) Since~$w_{b-1}\in \{v_{q+1}, v_{q+2},\ldots, v_{t-2}\}$,
\[
  \lp(w_{b-1}) < \lp(w_{b}) = t - 1 = \rp(w_{b-1}) = \rp(w_{b}).
\]
If~$b > 4$, then~$N[w_{b-2}]\cap V(G_{t-1})\not\subseteq N[w_{b-1}]$, and
\[
  \lp(w_{b-2}) < \lp(w_{b-1}) \le \rp(w_{b-2}) < \rp(w_{b-1}).
\]
The claim follows by inductively applying the same argument.

(iv) Since~$v_{t-1}\in S_{q}$, we have~$u_{a-1}\in V(G_{t-1})\cap N(v_{q})\setminus N(v_{t-1}) \subseteq S_{q}$.  Thus,~$\lp(u_{a}) = q < \lp(u_{a-1})\le \rp(u_{a}) < \rp(u_{a-1})$, where the last inequality is strict because~$N[u_{a-1}]\cap V(G_{t-1})\not\subseteq N[u_{a}]$.  The rest is similar to claim~(iii).

 (v) We show the first part of the claim and the second is similar.  Note that~$i < a$ because~$w_{j}$ is from~$G_t - N[v_{q}]$ and~$v_{q} = u_{a}$.  If~$i < a - 1$, then~$u_{i}\not\in N[v_{q}]$, and then~$u_{1} u_{2} \cdots u_{i} w_{j} \cdots w_{b}$ is a shorter path than~$P_{t, t-1}$ in~$G_t - N[v_{q}]$, which is impossible.
\end{proof}

To finish the Lekkerkerker--Boland graph, we need one more vertex.  Let
\[
  r = \min\{i\mid v_{i}\in N(v_{t-1})\setminus N(v_{t}) \}.
\]
For example,~$r = 3$ in Figure~\ref{cert:fig:find-lb-1}.  It is possible that~$r < q$, and in this case,~$v_{r}$ is the only vertex of the Lekkerkerker--Boland graph that is before~$v_{q}$.  Since~$v_r\in N_{\pi^{+}}(v_{t-1})$ and $\langle v_1,v_2,\ldots,v_{t-1} \rangle$ is an interval ordering of~$G_{t-1}$, we see $\{v_r,v_{r+1},\ldots,v_{t-1}\}\subseteq N[v_r]$.  It is simple when~$v_{q}$ and~$v_{r}$ are not adjacent.

\begin{proposition}
  If~$v_{q} v_{r}\not\in E(G)$, then the subgraph~$G[\{v_{t-1}, v_{r}, u_{1}, \ldots, u_{a'}\}]$, where~$a' = \min\{i\mid i > 1, u_{i}\not\in N(v_{r}) \}$, is isomorphic to Figure~\ref{cert:fig:dag}.
\end{proposition}
\begin{proof}
Note that~$a'$ exists because~$u_{a} = v_{q}$ is not adjacent to~$v_{r}$ by assumption.  By the selection of the path~$P_{t, q}$, the only neighbor of~$v_{t-1}$ in this subgraph is~$v_{r}$.  By selection,~$v_{r}$ is not adjacent to~$v_{t}$.  Thus, the neighborhood of~$v_{r}$ in this subgraph is~$\{v_{t-1}, u_{2}, \ldots, u_{a'-1}\}$.  It remains to show that~$a'\ge 4$; i.e.,
  \[
    u_2, u_3\in N(v_{r}).
  \]
  Note that~$v_{r} <_{\pi^{+}}u_{2}$ because~$u_{2}\in N(v_{t})\setminus N[v_{t-1}]$; otherwise,~${\pi^{+}}$ should visit~$v_{t}$ before~$v_{t-1}$.  By~\eqref{cert:eq:10},~$\lp(v_{r}) < \lp(u_{2}) < \lp(v_{t-1}) = \rp(v_{r})$, and hence~$u_{2}\in N(v_{r})$.  By Proposition~\ref{cert:lem:remark1}(iv),~$\lp(u_{3}) < \lp(u_{2})$, and hence~$u_{3}\in N(v_{r})$ by the perfect elimination theorem (Theorem~\ref{thm:peo}).
\end{proof}

It is more complicated when~$v_{q}$ and~$v_{r}$ are adjacent, e.g., Figure~\ref{cert:fig:find-lb-1}.  We need to consider the neighbors of~$u_{a-1}$ on the path~$P_{t, t-1}$ and the neighbors of~$w_{b-1}$ on the path~$P_{t, q}$.  We say that a path~$P$ \emph{avoids} a vertex set~$U$ if~$V(P)\cap U = \varnothing$.

\begin{proposition} Suppose that~$v_{q}$ and~$v_{r}$ are adjacent.
  \begin{enumerate}[label={\roman*)}] 
  \item If $a=3$, then~$G[\{v_{q}, u_{2}, v_{r}, w_{1}, w_{2}, \ldots, w_{b'}\}]$, where~$b'=\min\{j \mid w_j\notin N(u_2)\}$, is isomorphic to Figure~\ref{cert:fig:ddag}.
  \item If~$b \ge a=4$ and~$u_{3} w_{4}\in E(G)$, then~$G[\{v_{q}, u_{3}, w_{1}, w_{2}, \ldots, w_{b'}\}]$, where~$b'=\min\{j\mid j > 4, w_{j}\notin N(u_3)\}$, is isomorphic to Figure~\ref{cert:fig:dag}.
  \item If~$b=3$, then~$G[\{v_{t-1}, w_{2}, v_{r}, u_{1}, u_{2}, \ldots, u_{a'}\}]$, where~$a' = \min\{i\mid u_{i}\notin N(w_2)\}$, is isomorphic to Figure~\ref{cert:fig:ddag}.
  \item If $a \ge b = 4$ and~$u_{4} w_{3}\in E(G)$, then~$G[\{v_{t-1}, w_{3}, u_{1}, u_{2}, \ldots, u_{a'}\}]$, where~$a' = \min\{j\mid j > 4, u_j\notin N(w_3)\}$, is isomorphic to Figure~\ref{cert:fig:dag}.
  \item If none of the above applies, then~$\{v_{t}, u_{a'}, w_{b'}\}$, where~$a'=\min\{a,5\}$ and $b'=\min\{b,5\}$, is an \textsc{at}, witnessed by at most ten vertices.
  \end{enumerate}
\end{proposition}
\begin{proof}
  We note first that
  \begin{equation}
    \label{cert:eq:14}
    \{u_{2}, u_{3},\ldots, u_{a}, w_{2}, w_{3}, \ldots, w_{b}\}\subseteq N(v_{r}). \end{equation}
  By assumption,~$\lp(v_{r}) \le \rp(v_{q})$ and~$\rp(v_{r}) = t - 1$.  For each vertex in~$\{u_{2}, u_{3}, \ldots, u_{a-2}, w_{2}, w_{3}, \ldots, w_{b}\}$, its left endpoint lies in~$[\rp(v_{q}), t - 1]$ because the vertex is in~$S_{q}\setminus N[v_{q}]$ by Proposition~\ref{cert:lem:remark1}(i).  For~$u_{a-1}$, note that it is adjacent to~$u_{a-2}$, and hence its right endpoint lies in~$[\rp(v_{q}), t - 1]$.  Thus, the claim~\eqref{cert:eq:14} holds.

  (i)  Note that~$b'$ exists because~$w_{b}\not\in N(u_{2})$.  Let~$U = \{v_{q}, u_{2}, v_{r}, w_{1}, w_{2}, \ldots, w_{b'}\}$.  Since~$w_{1} = v_{t} = u_{1}$, it is in~$N(u_{2})$.  Since~$v_{q} = u_{3}$  is adjacent to~$u_{2}$ but not~$w_{2}$, we have~$u_{2}\ne w_{2}$.  By Proposition~\ref{cert:lem:remark1}(ii),~$w_{2}\in N(u_{2})$, and hence~$b' > 2$.  The vertex~$v_{q}$ is adjacent to~$u_{2}$ (since~$v_{q} = u_{a} = u_{3}$) and~$v_{r}$ (by assumption), and no other vertex in~$U$ by the selection of the path~$P_{t, t-1}$.  The only non-neighbor of~$v_{r}$ in~$G[U]$ is~$w_{1} = v_{t}$ by~\eqref{cert:eq:14}, and the only non-neighbor of~$u_{2}$ in~$G[U]$ is~$w_{b'}$ by the selection of~$b'$.

(ii) Let~$U = \{v_{q}, u_{3}, w_{1}, w_{2}, \ldots, w_{b'}\}$.  Note that~$N(v_{q})\cap U = \{u_{3}\}$: since~$v_{q} = u_{4}$ and by the selection of the path~$P_{t, t-1}$.  Since~$u_{3}$ is adjacent to~$w_{4}$ and not to~$w_{b} = v_{t-1}$, we have~$b > 4$ and~$b'$ exists.  Thus, it suffices to show that~$w_{2}, w_{3}\in N(u_{3})$.  Note that~$w_{4}$ is not adjacent to~$u_{2}$ (by Proposition~\ref{cert:lem:remark1}(v)) or~$w_{2}$ (because the path is induced).  By Proposition~\ref{cert:lem:remark1}(ii, iii, iv), $\lp(u_{3}) <\lp(u_{2}) \le \rp(u_{2}) < \lp(w_{4})$.  Since~$u_{3}$ and~$w_{4}$ are adjacent, we have~$\lp(u_{3}) < \lp(u_{2}) \le \rp(w_{2}) < \lp(w_{4}) \le \rp(u_{3})$.  Thus,~$w_{2}\in N(u_{3})$.  Since all the four edges between $\{w_{2}, w_{4}\}$ and~$\{u_{3}, w_{3}\}$ are present, while~$w_{2}w_{4}$ is not,~$u_{3}$ and~$w_{3}$ must be adjacent.

(iii) and (iv) The arguments are similar to Claims~(i) and~(ii), respectively, and hence omitted.

(v) Note that~$a' \ge 4$ and~$b' \ge 4$; otherwise we would be in case (i) or (iii).  Since~$u_{1} u_{2} \cdots u_{a'}$ and~$w_{1} w_{2} \cdots w_{b'}$ are induced paths,~$v_{t} = u_{1} = w_{1}$ is not adjacent to~$u_{a'}$ or~$w_{b'}$.  We now argue that~$u_{a'} w_{b'}\not\in E(G)$.  By Proposition~\ref{cert:lem:remark1}(ii, v),~$u_{2}$ and~$w_{2}$ are either identical or adjacent, and neither of them is adjacent to~$u_{a'}$ (because~$a' \ge 4$).  Thus,~$\rp(u_{a'}) < \lp(w_{2}) < \lp(w_{b'})$, from which~$u_{a'} w_{b'}\not\in E(G)$ follows.

  By~\eqref{cert:eq:14},~$u_{a'} v_{r} w_{b'}$ is a path, which avoids~$N[v_{t}]$ by~$a', b' \ge 4$ and the selection of the paths and of~$r$.  We then show that the path~$u_{1} u_{2}\cdots u_{a'}$ avoids~$N[w_{b'}]$.  It follows from the selection of the path~$P_{t, q}$ when~$b' = b$.  Hence,~$b > b' = 5$.  By Proposition~\ref{cert:lem:remark1}(v),~$u_{2}\not\in N(w_{5})$.  Thus, for all~$i = 4, 5, \ldots, a'$, we have~$\rp(u_{i}) < \lp(u_{2}) < \lp(w_{5})$ and~$u_{i}\not\in N(w_{5})$.  If~$u_{3}\in N(w_{5})$, then~$a = 4$ by Proposition~\ref{cert:lem:remark1}(v), and~$u_{3}\in N(w_{4})$ by the perfect elimination theorem (Theorem~\ref{thm:peo}).  But then it should have been in (ii), a contradiction.  In a similar way, we can show that the path~$w_{1} w_{2}\cdots w_{b'}$ avoids~$N[u_{a'}]$.  This concludes the proof.
\end{proof}

\begin{figure}[ht!]
  \centering\small

  \begin{tikzpicture}[label distance=-2pt, scale=.9,
    obstruction vertex/.style={empty vertex,draw=violet},
    other vertex/.style={empty vertex,draw=gray!65}]\small
    \foreach \x/\lab in {0/3,1.2/4,2.4/6,3.6/9}
    \node[obstruction vertex,label=below:$\lab$] (v\lab) at (\x,0) {};
    \node[obstruction vertex,label=left:$5$] (v5) at (1.2,1.25) {};
    \node[obstruction vertex,label=above right:$7$] (v7) at (2.4,1.25) {};
    \node[obstruction vertex,label=above:$8$] (v8) at (1.8,2.2) {};
    \node[other vertex,label=below left:$2$] (v2) at (1.55,-.75) {};
    \node[other vertex,label=below:$1$] (v1) at (1.55,-1.5) {};
    \node[other vertex,label=right:$10$] (v10) at (3.55,1.65) {};
    \begin{scope}[on background layer]
      \foreach \i in {1,3,4,5,6,7,8,9}
      \draw[gray!55] (v2)--(v\i);
      \draw[gray!55] (v7)--(v10);
      \draw[violet] (v4)--(v5)--(v7)--(v6)--(v5)
      (v4)--(v7);
      \draw[very thick,violet] (v3)--(v4)--(v6)--(v9)
      (v3)--(v5)--(v8)--(v7)--(v9);
    \end{scope}
    \node[anchor=south] at (8.25, .5) {
      \begin{minipage}{.45\textwidth}
        \[\begin{aligned}
          \tau  &:\ 1,2,[8,[5,7],[6,4],3,9],10,\\
          \pi   &:\ 10,7,[2,[5,[4,6,8],9]],3,1,\\
          \pi^+ &:\ 1,2,[3,[4,5],[6,7],8,\error{9}],10.
        \end{aligned} \]
    \end{minipage}
  };
  \node[anchor=north] at (2, -2.5) {(a)};
  \node[anchor=north] at (8.25, 0.25) {(b) $p = q = 3$,~$s = 6, t = 9$.};
  \node[anchor=north] at (8.5, -2.5) {(c)};      
  \begin{scope}[shift={(5, -2.)}, xscale=.75, yscale=1.4]
    \draw[dashed,gray] (.65,0)--(8.35,0);
    \foreach \i in {1,...,8}
    \node[below,gray,font=\scriptsize] at (\i,0) {$\i$};
    \begin{scope}[every path/.style={{|[right]}-{|[left]}}]
      \foreach \i/\r/\y/\c in {1/2/2/black,2/8/1/black,3/5/2/violet,
        4/7/3/violet,5/8/4/violet,6/7/2/violet,7/8/5/violet,8/8/2/violet}
        \draw[\c,thick] (\i-.04,\y/5) node[left] {$\i$} to (\r+.04,\y/5);
    \end{scope}
  \end{scope}
\end{tikzpicture}

\caption{(a) The graph. (b) The \textsc{lbfs} orderings produced. (c) The interval
  model of~$G_{t-1}$. Violet marks the extracted double dagger and the
  intervals of its vertices in $G_{t-1}$.}
\label{cert:fig:DD-example}
\end{figure}
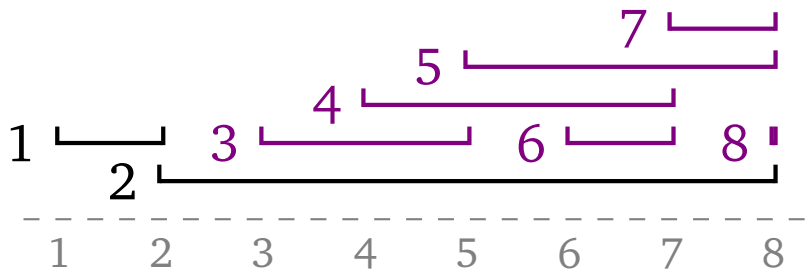

Figure~\ref{cert:fig:DD-example} illustrates case~(iii) of the preceding proposition.

\subsection[Later vertex (Step~8)]{Extraction using a later vertex (Step~8)}  The \textsc{at} found is~$\{v_{p}, v_{t}, v_{z}\}$, where~$t < z$.
Recall that~$S_{q} = \{v_{q}, v_{q+1},\ldots, v_{t-1}\}$ (Lemma~\ref{cert:lem:q-snapshot}).  Let
\[\begin{aligned}
  \bar t &= \min \{i \mid v_{i}\in N_{\pi^{+}}(v_{q})\setminus N(v_{t})\},
  \\
  \bar z &= \min \{i \mid v_{i}\in N_{\pi^{+}}(v_{q})\setminus N(v_{z})\},
\end{aligned}
\]
which exist because~$v_{t}, v_{z}\not \in S_{q}$.  We note that
\begin{equation}
  \label{cert:eq:8}
  \bar z \le \bar t, \text{ with equality if and only if }v_{\bar z} v_{t}\not\in E(G).\end{equation}
If~$\bar t < \bar z$, then~$v_{\bar t}$ must be adjacent to~$v_{z}$.  As~$t < z$, there must be a vertex~$v_{i}\in N(v_{t})\setminus N(v_{z})$ with~$i < \bar t$.  By the definition of~$\bar t$ it follows~$v_{i}\in N(v_{q})\setminus N(v_{z})$.  Since~$i < \bar t < \bar z$, this contradicts the definition of~$\bar z$.

The second observation is that
\[
  N_{\pi^{+}}(v_{\bar t})\setminus N(v_{q}) \ne \varnothing.
\]
Since~$v_{q}, v_{t}\in S_{p}$ and~$v_{p}v_{q}\not\in E(G)$ (Lemma~\ref{cert:lem:q-snapshot}), we have~$p < \bar t$.  By Lemma~\ref{cert:lem:2.1}, there exists a \stpath{v_{p}}{v_{t-1}}~$P$ in~$G_{t} - N[v_{t}]$, and it is in~$G_{t-1}$.  The interval of at least one vertex on~$P$ contains~$\lp(v_{\bar t})$.  Let~$v_{i}$ be the first vertex on~$P$ such that~$\lp(v_{i}) < \lp(v_{\bar t}) \le \rp(v_{i})$.  Note that~$i \ne \bar t$ (in the case that~$v_{\bar t}$ is on~$P$, one of its neighbors on~$P$ would be~$v_{i}$) and hence~$i < \bar t$.  By the selection of~$\bar t$, the vertex~$v_{i}$ cannot be adjacent to~$v_{q}$.

Let~$v_{j}$ be a vertex in~$N_{\pi^{+}}(v_{\bar t})\setminus N(v_{q})$.  As we will see, both~$v_{t}$ and~$v_{z}$ can reach~$v_{j}$ via short paths avoiding the neighborhood of the other.  Thus, we are done if some vertex in~$S_{q}$ is adjacent to both~$v_{t}$ and~$v_{z}$, e.g., vertex~$4$ in Figure~\ref{cert:fig:whipping-top}.

\begin{proposition}\label{cert:lem:step8-1}
If~$S_{q}\cap N(v_{t})\cap N(v_{z}) \ne \varnothing$, then~$\{v_{j}, v_{t}, v_{z}\}$ is an \textsc{at}, witnessed by at most ten vertices.
\end{proposition}
\begin{proof}
  Let~$v_{k}$ be a vertex in~$S_{q}\cap N(v_{t})\cap N(v_{z})$.  The path~$v_{t} v_{k} v_{z}$ avoids~$N[v_{j}]$, and the path~$v_{j}v_{\bar t} v_{\ell} v_{z}$ avoids~$N[v_{t}]$.  Let~$v_{i}$ be a vertex in~$N_{\pi^{+}}(v_{t})\setminus N(v_{z})$, which exists because~$\{v_{p}, v_{t}, v_{z}\}$ is an  \textsc{at} and by Corollary~\ref{cert:cor:induced-path}.  We note that~$v_{i} v_{\bar z}\in E(G)$: if~$v_{i}\in S_{q}$, it follows from~$v_{\bar z}\in N_{\pi^{+}}(v_{q})$; otherwise, it follows from the perfect elimination theorem (note that~$v_{i}\in N(v_{t-1})$ by the selection of~$v_{q}$).  The path~$v_{j}v_{\bar z} v_{i} v_{t}$ avoids~$N[v_{z}]$; it can be shortened to~$v_{j} v_{\bar z} v_{t}$ if~$v_{\bar z}$ and~$v_{t}$ are adjacent.
\end{proof}

Henceforth, no vertex in~$S_{q}$ is adjacent to both~$v_{t}$ and~$v_{z}$.  In the next case, there is an induced \stpath{v_{t}}{v_{z}} with all internal vertices from~$S_{q}$, e.g., Figure~\ref{cert:fig:step-8-case-2}, where~$z = {8}, \bar t = \bar z = 3, j = 2$.

\begin{proposition}\label{cert:lem:step8-2}
  If~$S_{q}\cap N(v_{t})\cap N(v_{z}) = \varnothing$ and there exists an induced \stpath{v_{t}}{v_{z}}~$P$ with all internal vertices from~$S_{q}$, then
  \begin{itemize}
  \item $G[\{v_{j}, v_{\bar t}\}\cup V(P)]$ is isomorphic to Figure~\ref{cert:fig:dag} when~$\bar t = \bar z$; or \item $G[\{v_{j}, v_{\bar t}, v_{\bar z}\}\cup V(P)]$ is isomorphic to Figure~\ref{cert:fig:ddag} otherwise.
  \end{itemize}
\end{proposition}
\begin{proof}
  Let~$U = V(P) \cap S_{q}$, i.e., the set of internal vertices of~$P$.  Since~$v_{\bar t}, v_{\bar z}\in N_{\pi^{+}}(v_{q})$, we have~$U\subseteq S_{q}\subseteq N(v_{\bar t})\cap N(v_{\bar z})$.  As a result,~$v_{\bar t}$ and~$v_{\bar z}$ are either identical or adjacent by the perfect elimination theorem (Theorem~\ref{thm:peo}).  Moreover,~$v_{j}$ is adjacent to~$v_{\bar t}$ by its selection, and is adjacent to~$v_{\bar z}$ by~\eqref{cert:eq:8} and the perfect elimination theorem (Theorem~\ref{thm:peo}).  Since~$j < \bar t < q$ and~$v_{j}\not\in N(v_{q})$, we have~$N(v_{j})\cap U \subseteq N(v_{j})\cap S_{q} = \varnothing$.  Further,~$v_{j}$ cannot be adjacent to~$v_{t}$ or~$v_{z}$ because~$G$ is chordal.

  If~$v_{\bar t}$ is not adjacent to~$v_{z}$, then~$G[\{v_{j}, v_{\bar t}\}\cup V(P)]$ is isomorphic to Figure~\ref{cert:fig:dag}.  Otherwise,~$\bar t\ne \bar z$, and~$v_{\bar z}\in N(v_t)$ by the selection of~$\bar t$.  Hence, $G[\{v_{j}, v_{\bar t}, v_{\bar z}\}\cup V(P)]$ is isomorphic to Figure~\ref{cert:fig:ddag}.
\end{proof}

If neither of Propositions~\ref{cert:lem:step8-1} and~\ref{cert:lem:step8-2} applies, we are in the last case, e.g., Figure~\ref{cert:fig:long-claw}.  Let
\[
  P_{t-1, p} = u_{1} u_{2} \cdots u_{a},
\]
where~$u_{1} = v_{t-1}$ and~$u_{a} = v_{p}$, be a shortest \stpath{v_{t-1}}{v_{p}} in~$G_{t-1} - N[v_{t}]$, which exists because of Lemma~\ref{cert:lem:2.1} and Corollary~\ref{cert:cor:induced-path}.  Since~$v_{t-1}\in S_{p}$, we have~$u_{i}\in S_{p}$ for all~$i = 1, \ldots, a$.  Similar to Proposition~\ref{cert:lem:remark1}(iv), we have
\begin{equation}
  \label{cert:eq:15}
  \lp(u_{a}) < \lp(u_{a-1}) < \ldots < \lp(u_{2}).
\end{equation}
Recall that~$v_{s}\in S_{q}\cap N(v_{t})\setminus N(v_{z})$ and~$v_{\ell}\in S_{q}\cap N(v_{z})\setminus N(v_{t})$.

\begin{proposition}\label{cert:lem:step8-3}
  If the condition of neither of Propositions~\ref{cert:lem:step8-1} and~\ref{cert:lem:step8-2} holds true, then
  \begin{itemize}
  \item $\{u_{3}, v_{t}, v_{z}\}$ is an \textsc{at}, witnessed by at most eight vertices, when~$N_{\pi^{+}}(v_{q})\not\subseteq N(u_{3})$; or
  \item $\{u_{4}, v_{t}, v_{z}\}$ is an \textsc{at}, witnessed by at most nine vertices, otherwise.
  \end{itemize}
\end{proposition}
\begin{proof}
  Since~$S_{q}$ is a module of~$G_{t-1}$ and~$v_{p}\not\in S_{q}$, the only vertex on~$P$ from~$S_{q}$ is~$u_{1} = v_{t-1}$, and the only vertex on~$P$ from~$N_{\pi^{+}}(v_{q}) = N(S_{q})\cap V(G_{t-1})$ is~$u_{2}$.  Thus,~$u_{i}v_{\ell}\not\in E(G)$ for~$i = 3, \ldots, a$, which further implies that~$u_{i}v_{z}\not\in E(G)$ by the perfect elimination theorem (Theorem~\ref{thm:peo}).

  We argue that~$v_{\bar z}, v_{\bar t}\in N(u_{3})$.  By the perfect elimination theorem (Theorem~\ref{thm:peo}), both~$N_{\pi^{+}}(u_{1})$ and~$N_{\pi^{+}}(u_{2})$ are cliques.  Since~$v_{\bar z}, v_{\bar t}, u_{2}\in N_{\pi^{+}}(u_{1})$, they are pairwise adjacent.  By~\eqref{cert:eq:8} and the selection of~$v_{\bar t}$, we have~$\bar z \le \bar t \le \lp(u_{2})$.  Hence,~$v_{\bar z}, v_{\bar t} \in N_{\pi^{+}}(u_{2})$.  By~\eqref{cert:eq:15},~$u_{3} \in N_{\pi^{+}}(u_{2})$.  Thus,~$u_{3}$ is adjacent to~$v_{\bar z}$ and~$v_{\bar t}$.

  The path~$v_tv_sv_{\bar z}u_3$ avoids~$N[v_z]$, and the path~$v_zv_{\ell}v_{\bar t}u_3$ avoids~$N[v_t]$.  If there exists a vertex~$x\in N_{\pi^{+}}(v_{q})\setminus N(u_{3})$, then~$v_tv_{s}xv_{\ell}v_z$ is a path and it avoids~$N[u_3]$.  In the rest,~$N_{\pi^{+}}(v_{q})\subseteq N(u_{3})$.  Since~$\{v_{p}, v_{t}, v_{z}\}$ is an \textsc{at},~$v_{t}\leadsto v_{z}$ in~$G - N[v_{p}]$.  Thus,~$v_{s}\leadsto v_{\ell}$ in~$G - N[v_{p}]$, and in~$G_{t-1} - N[v_{p}]$ by Corollary~\ref{cert:cor:induced-path}.  Since there does not exist any \stpath{v_{t}}{v_{z}} with all internal vertices from~$S_{q}$, any \stpath{v_{s}}{v_{\ell}} in~$G_{t-1}$ visits a vertex in~$N_{\pi^{+}}(v_{q})\subseteq N(u_{3})$.  Thus,~$u_{3}\ne v_{p}$, and~$a > 3$.  The path~$v_tv_sv_{\bar z}u_3u_4$ avoids~$N[v_z]$, the path~$v_zv_{\ell}v_{\bar t}u_3u_4$ avoids~$N[v_t]$, and the path~$v_tv_{s}u_2v_{\ell}v_z$ avoids~$N[u_4]$.  This concludes the proof.
\end{proof}

\section{Implementation and running time}\label{sec:implementation}

\subsection[Implementing the sweeps]{Implementing the recognition sweeps}
\label{sec:implement-sweeps}
All three sweeps use partition refinement~\cite{habib-00-LBFS-and-partition-refinement} and are implemented in \href{https://github.com/yixincao/interval-graph-recognition/tree/main/src/graph/algorithms/GraphSearch.java}{\texttt{GraphSearch}}.  Maintain an ordered list of buckets, initially containing all vertices in one bucket.  At each step the first bucket is the current snapshot.  Visiting a vertex~$x$ removes it from that bucket.  Scan the adjacency list of $x$ and move each unvisited neighbor to a new bucket immediately before its old one.  A pointer from each vertex locates its bucket, and a timestamped record for each affected bucket identifies the destination for all neighbors moved from it at this step.  Linked lists support each move and the removal of an empty bucket in constant time.

The adjacency scans examine $\sum_{x\in V(G)}\deg(x)=2m$ entries in a sweep.  Each move is charged to the scanned edge from $x$ to the unvisited neighbor being moved, and each new bucket receives at least one such vertex.  Initializing the buckets and visiting the vertices take another $O(n)$ time.  Thus the partition refinement takes $O(n+m)$ time per sweep.

The second and third sweeps keep every bucket in the order of a fixed reference ordering, $\tau$ or $\pi$, respectively.  To prepare adjacency lists in this order, scan the vertices in the reference order and append each vertex to its neighbors' lists.  During a split, move neighbors in the resulting list order and append them to their new bucket.  This preserves the reference order in both parts.  The last vertex in a bucket is then available in constant time.  The degree-based sweep \textsc{lbfs}$^\delta$ of Section~\ref{sec:uig-warmup} uses the same stable refinement with a reference ordering in nonincreasing degree, obtained by counting sort.  Thus the last vertex has minimum degree.

For $\textsc{lbfs}^{\mathrm{e}}(G, \tau)$, keep a cursor in each vertex's $\tau$-ordered list of earlier neighbors.  The cursor for an unvisited vertex $v$ points to its first unvisited earlier neighbor, its \emph{parent}, or to the end of the list if it has none.  The \emph{parent edge} joins $v$ to its parent.  The \emph{children} of a vertex are those vertices that currently have it as their parent.  Keep each vertex's children in a doubly linked list and store a handle to the corresponding list entry with each parent edge.

When visiting $x$, mark it visited and remove its incident forest edges.  Advance each child's cursor past visited entries and add an edge to its new parent if one exists.  Every other unvisited vertex keeps its current parent.  For instance, at Step~2 in Figure~\ref{cert:fig:the-graph}, visiting $4$ deletes the parent edge $4$--$10$.  The cursor for $10$ advances to $9$, its first remaining earlier neighbor in~$\tau$, and the forest gains the edge $9$--$10$.  These forest updates precede bucket refinement.  Each cursor passes through its list only once, and each edge can serve as a parent edge only for its later endpoint in~$\tau$.  The cursor advances and forest-edge insertions and deletions therefore take $O(m)$ time in total.

We now describe how to find an exposed vertex.  Classify a forest edge as internal if both endpoints lie in the same bucket and crossing otherwise.  For each unvisited vertex, keep a linked list of its internal forest edges and a count of its incident crossing forest edges.  Keep a linked list in each bucket of the vertices with positive counts.  Store two list handles for each internal forest edge and a list handle for each vertex with positive count.  A forest-edge insertion or deletion then updates these lists and counts in constant time.  Likewise, when moving a vertex to a new bucket, move its entry in the positive-count list if present.  When the first bucket's positive-count list is nonempty, it suffices to select its first vertex, as done by the Java implementation.  Otherwise it selects the last vertex of that bucket in~$\tau$.

To update the forest when splitting a bucket, first move the entire neighbor part $A$ and update its bucket pointers.  Then scan the internal forest edges incident with vertices of $A$.  Each edge with both endpoints in~$A$ remains internal.  The edges of this kind form a forest on $A$, so they cost $O(|A|)$ to scan, counting edges at both endpoints.  Every other edge scanned becomes crossing.  Remove it from the internal lists of both endpoints and increment their crossing counts, updating the bucket lists when a count first becomes positive.  In Figure~\ref{cert:fig:the-graph}, visiting $4$ moves its neighbor $2$ to a new bucket while $1$ stays in the old one.  The edge $2$--$1$ thus becomes crossing and witnesses the choice of $2$ from the next snapshot.

A crossing edge stays crossing until deleted because buckets only split.  Thus each newly crossing edge is charged once to its insertion into the forest.  The split work sums to $O(n+m)$ from the number of moved vertices and forest-edge insertions.  A cycle of parent edges would give its last vertex in~$\tau$ two earlier parents, so these edges form a forest on every input.  The time bound therefore holds before the chordality check.  The adjacency lists and all auxiliary lists and counters use $O(n+m)$ space.

\subsection[Extraction bookkeeping]{Certificate-extraction bookkeeping}

The Java implementation at \href{https://github.com/yixincao/interval-graph-recognition/tree/main/src/graph/perfect/IntervalGraph.java}{\texttt{IntervalGraph}} tests the final ordering and constructs a certificate.  A successful interval ordering yields the intervals $[i,r_i]$ in a single scan of the adjacency lists.  A checker can verify these intervals directly.  It checks that the supplied left endpoints are a permutation of $1,\ldots,n$, that each right endpoint $r_i$ is an integer with $i\le r_i\le n$, and that each edge of~$G$ joins intersecting intervals.  Exactly $r_i-i$ intervals with larger left endpoints intersect $[i,r_i]$, so the checker compares $\sum_i(r_i-i)$ with $m$ to rule out intersections for nonedges.  The checks take $O(n+m)$ time.

We reuse the first \textsc{lbfs} ordering $\tau$ for the chordality test.  For a vertex $v$ with earlier neighbors, let $f(v)$ be its last earlier neighbor in $\tau$.  Test whether every other earlier neighbor of $v$ is adjacent to $f(v)$.  If the tests pass through $v$, all its earlier neighbors form a clique by induction, since the neighbors compared with $f(v)$ are earlier neighbors of $f(v)$ itself.  If all tests pass, the reverse of $\tau$ is a perfect elimination ordering and $G$ is chordal.  Conversely, Theorem~\ref{thm:peo} guarantees that every test passes on a chordal graph.  Find all $f(v)$ by scanning adjacency lists, group the vertices by $f(v)$, and mark each used neighborhood $N(f(v))$ just once to process its group.  The scans take $O(n+m)$ time.

If a test fails, take the first failing vertex $z$ in $\tau$ and let $H$ be the graph induced by the vertices preceding $z$.  The graph $H$ is chordal.  Its extension by $z$ is nonchordal because the restriction of $\tau$ to this prefix is an \textsc{lbfs} ordering and the earlier neighbors of $z$ do not form a clique.  A hole in the extended prefix must contain $z$.  Its two neighbors on the hole are nonadjacent vertices in the boundary $B_C=N_H(C)\cap N(z)$ of a component $C$ of $H-N(z)$, since the rest of the hole lies in $C$.

Find the components and form their boundary lists by scanning the edges from each component and marking its distinct neighbors in $N(z)$.  The total list size is $O(n+m)$.  A nonempty boundary is a clique exactly when its last vertex in $\tau$ is adjacent to all other vertices of the boundary, since the earlier neighbors of that vertex in $H$ form a clique.  Group the nonempty boundary lists by their last vertex and mark its neighborhood once for each group.  This finds a component $C$ and nonadjacent vertices $a,b\in B_C$ in $O(n+m)$ time.  One breadth-first search in $H[C\cup\{a,b\}]$ finds a shortest $a$--$b$ path.  Its internal vertices are nonadjacent to $z$, so adjoining $z$ gives an induced cycle of length at least four.  The Java implementation also reuses $\tau$.  It selects the witness for its shortest-path search by a reverse scan of $\tau$.

The sweeps keep the current buckets and discard their history.  To recover one requested snapshot at $v$ after a sweep with ordering~$\sigma$, mark $N_\sigma(v)$ and scan adjacency lists to count its members adjacent to each vertex at or after $v$ in $\sigma$.  Such a vertex belongs to $S(\sigma,v)$ exactly when its count is $|N_\sigma(v)|$.  Only a constant number of snapshots are needed for the extraction.

For each $i>1$, mark $N[v_{i-1}]$ with a fresh timestamp and scan the earlier neighbors of $v_i$ to find the first violating index $t$.  The total lengths of the marked and scanned lists are $O(n+m)$.  To find $p$, mark $N(v_t)$ and count, for each $i<t$, the earlier neighbors of $v_i$ outside this marked set.  The largest $i<t$ whose count is zero is $p$, since $v_t$ is then in~$S_i$.  A breadth-first search in $G_t-N[v_{t-1}]$ gives $q$.  Compute induced degrees in~$S_q$ and minimize the $\pi$-position among its non-universal vertices to find $v_\ell$.  Scan the adjacency list of $v_\ell$ for a later neighbor $v_z$ if required.  Each avoiding path uses a breadth-first search with a vertex-membership mask.  The extraction in Section~\ref{cert:sec:minimal} uses a constant number of such searches and adjacency-list scans.  Its bounded-size enumeration takes constant time once the candidate vertices are known.

With each returned obstruction, retain its family name and the vertex roles or path order produced during extraction.  A checker marks the certificate vertices, scans their adjacency lists, tests each induced edge against the specified pattern, and counts induced degrees.  Matching the expected degrees while rejecting every unexpected edge verifies both edges and nonedges.  For the variable-size families, the path order and center roles determine the allowed neighbors in constant time per edge.

\begin{proof}[Proof of Theorem~\ref{cert:thm:certifier}]
Compute $\tau=\textsc{lbfs}(G)$, $\pi=\textsc{lbfs}^{\mathrm{e}}(G,\tau)$, and $\pi^+=\textsc{lbfs}^{+}(G,\pi)$.  Whenever the interval-ordering test succeeds, the intervals $[i,r_i]$ certify acceptance.

If the test fails, $G$ is non-interval by Corollary~\ref{cor:positive-correctness}.  Test chordality.  On nonchordal input, the chordality test returns an induced hole.  On chordal input, Lemma~\ref{cert:lem:AT-complete} gives an asteroidal triple from Figure~\ref{cert:fig:alg-certifying}.  The corresponding construction in Section~\ref{cert:sec:minimal} turns the triple and its avoiding paths into an induced Lekkerkerker--Boland graph.

The three sweeps, the ordering and chordality tests, and the certificate extraction take $O(n+m)$ total time on every input.  The certificate checks described above have the same bound.
\end{proof}

\section{Concluding remarks}\label{sec:conclusion}

The problem of finding a \emph{smallest} non-interval induced subgraph is different from the inclusion-minimal certificate constructed here.  Such a procedure would detect an induced $C_4$: among four-vertex graphs, $C_4$ is the only non-interval graph, and all graphs on at most three vertices are interval.  This connects the optimization problem with induced-subgraph detection~\cite{dalirrooyfard-22-induced-cycles-paths}.

Let $G'$ be obtained from an arbitrary graph~$G$ by subdividing every edge once.  The graph $G'$ is bipartite and has no cycle of length four.  It contains a $C_6$ exactly when $G$ contains a triangle.  A non-interval induced subgraph of $G'$ on at most six vertices must contain a $C_6$.  Otherwise it is a forest, and each component is a caterpillar and hence an interval graph.  Indeed, a tree that is not a caterpillar has a vertex with three neighbors remaining after the leaves are removed, and hence has at least seven vertices.  Thus a linear-time algorithm for the smallest obstruction would imply linear-time triangle detection, since subdivision produces only $O(n+m)$ vertices and edges.

Can a smallest Lekkerkerker--Boland subgraph of a chordal graph be found in linear time?

\section*{Use of generative AI}
We used OpenAI's ChatGPT and Codex to help edit the exposition, prepare figures, explore examples and proof approaches, and revise the accompanying Java implementation.  The authors take responsibility for the final manuscript and code.

\appendix
\section{Unit interval recognition}
\label{sec:uig}

The search proofs work component by component.

\subsection[Structural proofs]{Representations and structural properties}

\paragraph{Umbrella orderings and representations.}
In a proper interval model, sorting the intervals by left endpoint also sorts them by right endpoint.  In this order, an interval between two intersecting intervals meets both, so the order is an umbrella ordering.

Conversely, let $\langle v_1,\ldots,v_n\rangle$ be an umbrella ordering and let $\lambda_i$ be the smallest index of a vertex in $N[v_i]\cap\{v_1,\ldots,v_i\}$.  The earlier neighbors of $v_i$ are $v_{\lambda_i},\ldots,v_{i-1}$.  We construct increasing coordinates $x_i$ so that earlier neighbors are within distance one and earlier nonneighbors are farther away.  Put $x_1=0$.  If $\lambda_i=i$, put $x_i=x_{i-1}+2$.  Otherwise choose $x_i$ strictly between
\[
\max\bigl(\{x_{i-1}\}\cup\{x_{\lambda_i-1}+1:\lambda_i>1\}\bigr)
\quad\text{and}\quad x_{\lambda_i}+1.
\]
The interval of choices is nonempty.  The coordinates are increasing by induction, so $x_{\lambda_i-1}+1<x_{\lambda_i}+1$ when $\lambda_i>1$.  If $\lambda_i<i-1$, the umbrella condition makes $v_{\lambda_i}$ adjacent to $v_{i-1}$, so $x_{i-1}<x_{\lambda_i}+1$ by induction.  The same inequality is immediate when $\lambda_i=i-1$.  The intervals $[x_i,x_i+1]$ realize the graph and have their left endpoints in the prescribed order.

\begin{proposition}[Folklore]\label{prop:ui-ordering-reversal}
An ordering of a unit interval graph is an umbrella ordering if and only if its reversal is an umbrella ordering.
\end{proposition}
\begin{proof}
Reversing the order exchanges the two outer vertices of each triple.  The umbrella condition is symmetric in these vertices.
\end{proof}

A unit interval graph has no induced claw.  Its three disjoint leaf intervals would force the center interval to properly contain the middle leaf interval.

\begin{proposition}\label{prop:claw-free}
  Let $G$ be a unit interval graph, and let $\langle K_1, K_2, \ldots, K_{\ell}\rangle$ be a clique path of~$G$.
  \begin{enumerate}[(i)]
  \item If $K_p$, $1\le p\le \ell$, contains a simplicial vertex, then for every $v\in K_p$, at least one of $\lp(v)$ and $\rp(v)$ is $p$.
  \item If $G$ is connected, then for any $p = 2, \ldots, \ell$, there is a vertex~$v$ with $\lp(v) < \rp(v) = p$.
  \end{enumerate}
\end{proposition}
\begin{proof}
  Suppose for contradiction to assertion (i) that there exists $v\in K_p$ such that~$\lp(v) < p$ and $\rp(v) > p$.  Since both $K_{p-1}$ and~$K_{p+1}$ are maximal cliques of~$G$, there must be a vertex $x\in K_{p-1}\setminus K_{p}$, and a vertex $z\in K_{p+1}\setminus K_{p}$.  By assumption, there is a simplicial vertex~$y$ with $\lp(y) = \rp(y) = p$.  But then $\{v, x, y, z\}$ induces a claw, which is impossible.

  For assertion (ii), since $K_{p}$ is a maximal clique, there exists $x$ with $\rp(x) = p$.  If $\lp(x) < p$, then we are done.  Now that $\lp(x) = p$, then $x$ is simplicial.  By assertion (i), every vertex $v\in K_{p-1}\cap K_{p}$, which is nonempty because $G$ is connected, is not in~$K_{p+1}$.  Then $\lp(v) \le p - 1 < p = \rp(v)$.
\end{proof}

\begin{theorem}[\cite{panda-09-bicompatible-elimination-ordering}]
  \label{thm:unique-clique-path}
  A connected unit interval graph has a unique clique path, up to full reversal.
\end{theorem}
\begin{proof}
  Let $G$ be a connected unit interval graph with $\ell$ maximal cliques, and let $\langle K_1, K_2, \ldots, K_{\ell}\rangle$ be a clique path of~$G$, denoted by $\mathcal{K}$.  Suppose to the contradiction of the theorem that there is another clique path $\mathcal{K}'$ of~$G$ that is neither $\mathcal{K}$ nor its reversal.  We can find a minimal subsequence $\langle K_{p}, \ldots, K_{q}\rangle$, $1\le p \le q \le \ell$ such that they appear neither in this order or in its reversal in $\mathcal{K}'$.  Let $G'$ be the subgraph induced by $\bigcup_{i=p}^{q}K_{i}$, and let $\mathcal{K}''$ denote the sequence of these cliques as they appear in $\mathcal{K}'$.  It is easy to use the definition of clique paths to verify that both $\langle K_{p}, \ldots, K_{q}\rangle$ and $\mathcal{K}''$ are clique paths of $G'$.  By the minimality, one of $K_{p}$ and~$K_{q}$ is at the end of $\mathcal{K}''$.  We may assume without loss of generality that $K_{p}$ is at one end of $\mathcal{K}''$, then by the minimality, $\mathcal{K}''$ has to be
\[
  K_{p}, K_{p+1}, \ldots, K_{r-1}, K_{q}, K_{q-1}, \ldots, K_{r+1}, K_{r}
  \]
  for some $r$ with $p < r< q$.  Since $G$ is connected, there is a vertex~$v$ in $K_{r-1}\cap K_{q}$, and by the definition of clique paths, $v$ is also in~$K_{r}$.  On the other hand, since $K_{r}$ is the last clique in $\mathcal{K}''$, it contains a simplicial vertex of $G'$.  We have thus a contradiction to Proposition~\ref{prop:claw-free}(i).
\end{proof}

Read the maximal cliques from left to right in the unit interval model constructed from an umbrella ordering~$\sigma$.  Both endpoints of the intervals are in~$\sigma$-order, so the first and last clique indices are nondecreasing in that ordering.  By Theorem~\ref{thm:unique-clique-path}, this determines the ordering relative to either orientation of the clique path.  Equal pairs of indices identify true twins.  Thus in the orientation corresponding to $\sigma$, two vertices $u,v$ with distinct pairs satisfy
\begin{equation}\tag{UO}\label{eq:ui-ordering}
u<_\sigma v
\quad\Longleftrightarrow\quad
(\lp(u),\rp(u))<_{\mathrm{lex}}(\lp(v),\rp(v)).
\end{equation}

\begin{corollary}\label{cor:ui-ordering}
  Let $G$ be a connected unit interval graph, and let $\sigma_1$ and~$\sigma_2$ be umbrella orderings of~$G$.  Then $\sigma_2$ can be obtained from $\sigma_1$ or its reversal by re-ordering true twins.
\end{corollary}

\begin{proof}
For each orientation the order of distinct pairs is fixed by \eqref{eq:ui-ordering}.  Within a pair, arbitrary permutations of the true twins preserve the ordering property.
\end{proof}

When there are no true twins, this recovers the uniqueness statement of Deng et al.~\cite{deng-96-proper-interval-and-cag}.

\begin{lemma}\label{lem:uig-snapshot}
  Let $G$ be a connected unit interval graph with $\ell$ maximal cliques.  Let $\langle K_1, K_2, \ldots, K_{\ell}\rangle$ be a clique path, and~$\sigma$ an \textsc{lbfs} ordering of~$G$.
  \begin{enumerate}[(i)]
\item The last vertex of $\sigma$ is a simplicial vertex in~$K_{1}$ or $K_{\ell}$.
\end{enumerate}    
  Moreover, if $\sigma$ starts from a simplicial vertex in~$K_1$, then
  \begin{enumerate}[(i)]
    \setcounter{enumi}{1}
  \item for $i=1, \ldots, \ell-1$, vertices in~$K_{i}$ are visited by $\sigma$ before those in $K_{i+1} \setminus K_{i}$; and
\item for each proper snapshot~$S$ of $\sigma$ with $S\not\subseteq K_1$, there is $p\in \{2, \ldots, \ell\}$ such that $S\subseteq K_{p}\setminus K_{p-1}$.
  \end{enumerate}
\end{lemma}
\begin{proof}
  All the assertions hold trivially or vacuously when $G$ is complete.  Henceforth we assume that $G$ is not complete, hence $\ell > 1$.  Let $v$ be the first vertex of $\sigma$.
  We first show that for every pair of vertices $x$ and $y$, \begin{equation}
    \label{eq:3}\tag{$\star$}
    \rp(v) < \lp(x) < \lp(y) \Longrightarrow x<_{\sigma} y.    
  \end{equation}
  Suppose for contradiction that $\rp(v) < \lp(x) < \lp(y)$ but $y<_{\sigma} x$, and let $x,y$ be chosen in way that (A1) $\lp(x)$ is the smallest among all such pairs; and (A2) $y$ is the first in~$\sigma$ for the fixed $x$.  By assumption (A2), $\lp(u) \le \lp(x)$ for every vertex $u\in N_{\sigma}(y)\setminus N(v)$.  Then by the definition of clique paths, every vertex in~$N_{\sigma}(y)$ has to be adjacent to $x$ as well.  By Proposition~\ref{prop:claw-free}(ii), there exists some vertex~$w$ with $\lp(w) < \rp(w) = \lp(x)$, then $w\in N(x) \setminus N(y)$.  Note that $w<_{\sigma} y$: It follows from the procedure \textsc{lbfs} if $w$ is adjacent to $v$, and by assumption (A1) otherwise.  In summary, the label of $y$ is a proper subset of that of $x$ when it is visited, which is impossible.  By Proposition~\ref{prop:ui-ordering-reversal} and a symmetric argument as above, we can conclude that for every pair of vertices $x$ and~$y$, if $\rp(y) < \rp(x) < \lp(v)$, then $x<_{\sigma} y$.

  (i) We may assume that $v$ is not a universal vertex.  Otherwise we may produce another ordering $\sigma'$ from $\sigma$ by exchanging the first non-universal vertex in~$\sigma$ and~$v$.  It is easy to verify that $\sigma$ is an \textsc{lbfs} ordering of~$G$ if and only if $\sigma'$ is.  Note that the last vertex of $\sigma'$ is the last vertex of $\sigma$.  By procedure \textsc{lbfs}, the last vertex~$z$ of $\sigma$ is not adjacent to $v$.  Suppose without loss of generality that $\lp(z) > \rp(v)$.  Then by \eqref{eq:3}, we must have $\lp(z) = \ell$; in other words, $z$ is a simplicial vertex in~$K_{\ell}$.  A symmetric argument concludes that $z$ is a simplicial vertex in~$K_{1}$ if $\rp(z) < \lp(v)$.

  (ii) For $i = 1$, it is because all vertices in~$K_1$ are adjacent to the first vertex in~$\sigma$ while vertices in $K_2\setminus K_1$ are not.  For $i \ge 2$, the statement follows from \eqref{eq:3}.

  (iii)  Suppose that $w$ is the first vertex in $\sigma|_{S}$, i.e., $S=S_{\sigma}(w)$, and we show that $p = \lp(w)$ is the required index.  By Proposition~\ref{prop:claw-free}(ii), there exists a vertex~$u$ with $\lp(u) < \rp(u) = \lp(w)$.  By assertion (ii),  $u<_{\sigma}w$, and~$S$ is disjoint from $K_1, \ldots, K_{p-1}$.  Thus, $S\subseteq N(u)\setminus \bigcup_{i=1}^{p-1}K_{i}\subseteq K_{p}\setminus K_{p-1}$.
\end{proof}

\subsection[Sweep correctness]{Correctness of the recognition sweeps}
\label{sec:uig-recognition}

\begin{theorem}\label{thm:uig}
    Let $G$ be a connected unit interval graph, and let $\sigma$ be an \textsc{lbfs} ordering of~$G$.  If $\sigma$ starts from an end vertex of~$G$, then $\textsc{lbfs}^{+}(G, \sigma)$ is an umbrella ordering of~$G$.
\end{theorem}
\begin{proof}
  The conclusion is immediate for a complete graph.  Otherwise, orient the clique path $\langle K_1,\ldots,K_\ell\rangle$ so that the first vertex of $\sigma$ is simplicial in~$K_\ell$.  This is possible by Lemma~\ref{lem:uig-snapshot}(i), since that vertex is an end vertex.  By part~(ii) applied in the reverse orientation, $\sigma$ visits all vertices of $K_\ell$ before any vertex of $K_{\ell-1}\setminus K_\ell$.  Thus its last vertex is simplicial in~$K_1$ by part~(i), and this vertex starts $\sigma^{+}=\textsc{lbfs}^{+}(G,\sigma)$.

  By~\eqref{eq:ui-ordering}, it suffices to show that $u<_{\sigma^+}v$ whenever $(\lp(u),\rp(u))<_{\mathrm{lex}}(\lp(v),\rp(v))$.  If $\lp(u)<\lp(v)$, this follows from Lemma~\ref{lem:uig-snapshot}(ii).  Otherwise, let $p=\lp(u)=\lp(v)$, so $\rp(u)<\rp(v)$.  Just before $\sigma^+$ visits the first of $u$ and~$v$, every visited vertex $w$ has $\lp(w)\le p$ by part~(ii).  Such a vertex sees both $u$ and~$v$ if $\rp(w)\ge p$, and sees neither otherwise.  Thus $u$ and~$v$ tie at that step.  Part~(ii) applied in the reverse orientation gives $v<_{\sigma}u$, so the $+$ sweep chooses $u$ first.
\end{proof}

\begin{theorem}\label{thm:uig-degree}
    Let $G$ be a connected unit interval graph.  If $u$ is an end vertex of~$G$, then $\textsc{lbfs}^{\delta}(G, u)$ is an umbrella ordering of~$G$.
\end{theorem}
\begin{proof}
Work in one connected component, and choose a clique path with $u$ simplicial in its first clique, using Lemma~\ref{lem:uig-snapshot}(i).  By parts~(ii) and~(iii) of that lemma, the search visits vertices in nondecreasing order of their first clique, and every bucket after the initial choice of $u$ consists of vertices with the same first-clique index $p$.  For such vertices $x,y$, if $\rp(x)<\rp(y)$, then $N[x]\subsetneq N[y]$.  Inclusion follows from their clique-path intervals $[p,\rp(x)]\subset[p,\rp(y)]$.  It is strict because maximality gives a vertex in $K_{\rp(x)+1}\setminus K_{\rp(x)}$, adjacent to $y$ but not to $x$.  Thus $\deg(x)<\deg(y)$, and choosing a minimum-degree vertex orders each tied bucket by nondecreasing last-clique index.  Equal first and last indices describe true twins and need no further distinction.  The starting vertex~$u$ already has first and last index one.  Consequently the search satisfies~\eqref{eq:ui-ordering} and is an umbrella ordering.
\end{proof}

For comparison, maximum cardinality search (\textsc{mcs}) chooses an unvisited vertex with the largest number of visited neighbors \cite{tarjan-84-chordal-recognition}.  Write $\textsc{mcs}^{\delta}(G,u)$ for \textsc{mcs} starting at $u$ and breaking subsequent ties by minimum degree.

\begin{corollary}
If $u$ is an end vertex of a connected unit interval graph~$G$, then $\textsc{mcs}^{\delta}(G,u)$ is an umbrella ordering of~$G$.
\end{corollary}
\begin{proof}
Work in the component of $u$.  Consider a prefix $P$ of $\textsc{lbfs}^{\delta}(G,u)$ and let $K_i$ be the first clique whose first-clique block has unvisited vertices.  By Lemma~\ref{lem:uig-snapshot}(ii), the remaining vertices in that block have visited neighborhood $K_i\cap P$.  A vertex in a later block has visited neighborhood contained in $K_i\cap P$.  Indeed, each of its visited neighbors spans $K_i$ on the way to a clique containing the later vertex.  Thus the highest-cardinality choices are exactly the maximum-label choices.  With the same starting vertex and degree rule, each step of $\textsc{mcs}^{\delta}$ is consequently a possible step of $\textsc{lbfs}^{\delta}$.  The result follows from Theorem~\ref{thm:uig-degree}.
\end{proof}

\section{Anchored orderings and sweep outputs}\label{sec:limits-anchoredness}

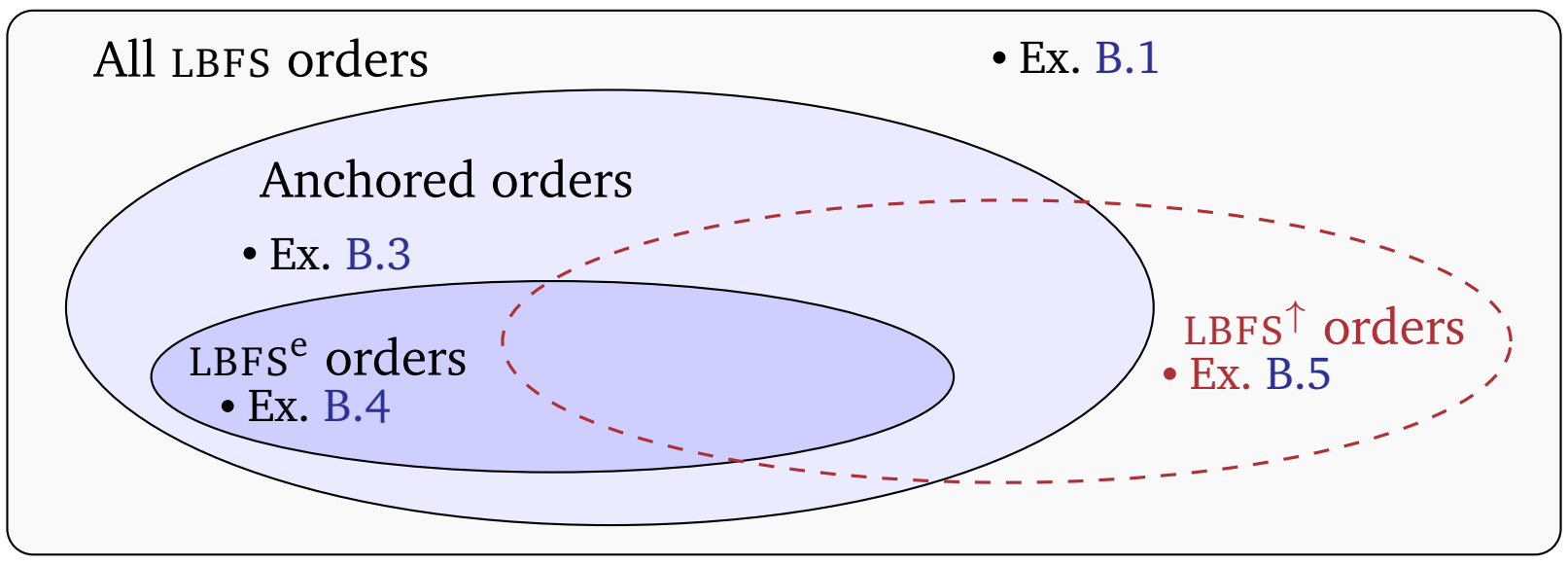
\begin{figure}[ht]
  \centering
  \begin{tikzpicture}[font=\small]
    \draw[rounded corners=5pt,fill=gray!5] (-4.95,-1.78) rectangle (5.62,1.92);
    \draw[fill=blue!8] (-.85,-.10) ellipse (3.70cm and 1.48cm);
    \draw[fill=blue!19] (-1.24,-.57) ellipse (2.73cm and .65cm);
    \draw[Maroon,dashed,semithick] (1.85,-.33) ellipse (3.43cm and .96cm);
    \node at (-3.22,1.60) {All \textsc{lbfs} orders};
    \node at (-1.96,.78) {Anchored orders};
    \node at (-2.77,-.43) {\textsc{lbfs}$^{\mathrm{e}}$ orders};
    \node[Maroon] at (4.01,-.20) {\textsc{lbfs}$^{\uparrow}$ orders};
    \fill (1.80,1.60) circle (1.2pt)
      node[right,font=\footnotesize] {Ex.~\ref{ex:block-not-anchored}};
    \fill (-3.30,.27) circle (1.2pt)
      node[right,font=\footnotesize] {Ex.~\ref{ex:anchored-not-exposure}};
    \fill (-3.45,-.77) circle (1.2pt)
      node[right,font=\footnotesize] {Ex.~\ref{ex:exposure-not-upward}};
    \fill[Maroon] (2.96,-.55) circle (1.2pt)
      node[right,font=\footnotesize,text=Maroon] {Ex.~\ref{ex:upward-not-anchored-chordal}};
  \end{tikzpicture}
  \caption{Ordering classes on chordal graphs.  The dashed region consists of upward-sweep outputs with an \textsc{lbfs}$^+$ reference.  The marked points show which regions the examples witness.  On an interval graph, every such output can also be produced by \textsc{lbfs}$^{\mathrm{e}}$, possibly with a different reference (Theorem~\ref{thm:upward-contained-in-exposure}).  See Figure~\ref{fig:criterion-and-certification} for the containments on interval graphs.}
  \label{fig:chordal-sweep-outputs}
\end{figure}

Figure~\ref{fig:chordal-sweep-outputs} compares the ordering classes on chordal graphs.  By Lemma~\ref{lem:exposure-sweep}, every \textsc{lbfs}$^{\mathrm{e}}$ ordering of such a graph is anchored.  The converse holds on unit interval graphs (Proposition~\ref{prop:exposure-unit-interval-range}) and can fail on interval graphs (Example~\ref{ex:anchored-not-exposure}).

On interval graphs, every \textsc{lbfs}$^\uparrow$ output with an \textsc{lbfs}$^+$ reference can be reproduced by \textsc{lbfs}$^{\mathrm{e}}$ with some \textsc{lbfs} reference (Theorem~\ref{thm:upward-contained-in-exposure}), so it is anchored.  On a chordal non-interval graph, \textsc{lbfs}$^\uparrow$ can produce an unanchored ordering (Example~\ref{ex:upward-not-anchored-chordal}).  Every anchored ordering of an interval graph satisfies the tie-breaking condition (Lemma~\ref{lem:correctness-prime}).  Figure~\ref{fig:criterion-and-certification} shows the three containments on interval graphs, and Examples~\ref{ex:block-not-anchored}, \ref{ex:anchored-not-exposure}, and~\ref{ex:exposure-not-upward} show that each can be strict.

\begin{example}[An ordering satisfying the tie-breaking condition without anchoring]
\label{ex:block-not-anchored}
The ordering $\sigma=\langle1,2,3,4,5\rangle$ for the bull in Figure~\ref{fig:bull} is an \textsc{lbfs} ordering starting at an end vertex.  After visiting $1,2$, its snapshot is $S=\{3,4\}$.  Vertex $4$ is exposed through $5$.  The choice of the unexposed vertex $3$ violates condition~\ref{cond:anchor-exposed}.  Its $+$ sweep
\[
\textsc{lbfs}^{+}(G,\sigma)=\langle5,4,3,2,1\rangle
\]
is consistent with the clique path $\langle\{4,5\},\{2,3,4\},\{1,2\}\rangle$.  By Theorem~\ref{thm:final-sweep-criterion}, $\sigma$ satisfies the tie-breaking condition with respect to this path.  Thus the tie-breaking condition is strictly weaker than the anchoring condition, even among \textsc{lbfs} orderings starting at end vertices.
\end{example}

\begin{proposition}\label{prop:exposure-unit-interval-range}
Let $\sigma$ be an anchored ordering of a unit interval graph~$G$, and let $\sigma^+=\textsc{lbfs}^+(G,\sigma)$.  Then the exposure sweep $\textsc{lbfs}^{\mathrm{e}}(G,\sigma^+)$ can produce $\sigma$.
\end{proposition}
\begin{proof}
The orderings $\sigma$ and $\sigma^+$ each visit every connected component consecutively.  At a component boundary, the snapshot consists of all remaining vertices.  The $+$ sweep chooses the last vertex of $\sigma$ among them, so $\sigma^+$ visits the components in reverse order of $\sigma$.  The exposure sweep can therefore enter each component at the intended vertex by taking the last remaining vertex of $\sigma^+$, provided that the $+$ sweep within the component ends at its first vertex in~$\sigma$.

Fix a component and orient its clique path $K_1,\ldots,K_\ell$ so that the first vertex of $\sigma$ there is simplicial in~$K_1$.  This vertex is an end vertex by~\ref{cond:anchor-end} at the component boundary and restriction to the component.  By Lemma~\ref{lem:uig-snapshot}, $\sigma$ processes the vertices in increasing order of their first-clique indices.  Within each first-clique block, the unvisited vertices have identical labels.  They form a clique and a vertex in an earlier block sees them exactly when it reaches their first clique.  Thus each snapshot after entry into the component is the unvisited remainder of a single first-clique block, by Lemma~\ref{lem:uig-snapshot}(iii).

The restriction of $\sigma^+$ is the $+$ sweep of the restricted $\sigma$.  It starts in~$K_\ell$ and is an umbrella ordering by Theorem~\ref{thm:uig}.  In our orientation of the clique path it visits vertices in nonincreasing order of both clique indices by~\eqref{eq:ui-ordering}, and it reverses the order of true twins, which always tie until visited.  In particular it ends with the first vertex of $\sigma$ in this component, whose clique indices are $(1,1)$.

At a snapshot~$S$ within the component, suppose that $\sigma$ chooses an exposed vertex~$x$.  Its unvisited neighbor outside $S$ belongs to a later first-clique block.  It therefore precedes all of $S$ in~$\sigma^+$, so the forest parent of $x$ lies outside $S$.  If $S$ has no exposed vertex and its first-clique index is $i$, every vertex in~$S$ has last-clique index $i$.  Otherwise a vertex of $K_{i+1}\setminus K_i$ would expose it.  Hence $S$ consists of true twins, and the last vertex of $\sigma^+|_S$ is the choice of $\sigma$.
\end{proof}

\begin{example}[An anchored ordering that cannot be produced by \textsc{lbfs}$^{\mathrm{e}}$]
\label{ex:anchored-not-exposure}
The interval graph below contains an induced claw with center~$3$ and leaves~$1,4,5$.
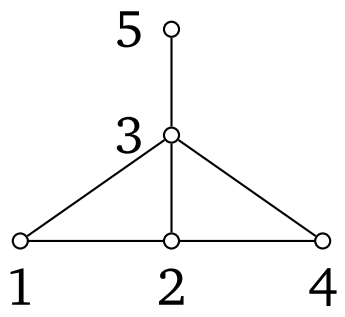
\begin{center}
  \begin{tikzpicture}[yscale=.7]\small
    \draw (-1, 0) -- (1, 0);
    \foreach \i in {1, 2} {
      \node[empty vertex, "$\inteval{2*\i+1}$" left] (v\i) at (0, \i) {};
    }
    \foreach[count=\i from 3] \n in {1, 2, 4} {
      \node[empty vertex, "$\n$" below] (v\i) at (\i - 4, 0) {};
      \draw (v1) -- (v\i);
    }
    \draw (v1) -- (v2);
  \end{tikzpicture}
\end{center}
The ordering $\langle1,2,3,4,5\rangle$ is anchored.  Vertex~$1$ is an end vertex, and in the only proper nonsingleton snapshot $\{2,3\}$, the chosen vertex~$2$ is exposed through~$4$.

Suppose that $\langle1,2,3,4,5\rangle$ can be produced by $\textsc{lbfs}^{\mathrm{e}}(G, \sigma)$ for some reference ordering~$\sigma$.
The ordering~$\sigma$ would have to end at $1$.  Starting at $2$ puts $1$ before $5$.  Starting at $4$ visits $2$ and~$3$ next, after which $1$ has both labels and~$5$ has only the label from $3$.  Thus~$\sigma$ starts at $3$ or $5$; in either case, it puts $3$ before both $2$ and~$4$.  After the exposure sweep visits $1$, the parents of $2$ and~$4$ are both $3$.  The only edge from $2$ to the unvisited vertices outside $\{2,3\}$ is $2$--$4$.  The forest omits this edge and has the edge $3$--$4$, so the exposure sweep must choose $3$.
\end{example}

We now compare the outputs of the upward sweep with anchored orderings and with the outputs of the exposure sweep.
The upward sweep uses the following rule, adapted from Li and Wu~\cite{li-14-lbfs-interval-recognition}.  Its reference is $\sigma^+ = \textsc{lbfs}^+(G, \sigma)$ for an \textsc{lbfs} ordering~$\sigma$.  At each snapshot~$S$, let $a$ and~$b$ be the first and last vertices of $S$ in~$\sigma^+$.
\begin{enumerate}[label=\arabic*.,ref=\arabic*,itemsep=0pt]
  \item\label{step:upward-first} If $a$ has an unvisited neighbor before $a$ in~$\sigma^+$, choose $a$.
  \item\label{step:upward-second} Otherwise, if a vertex in~$S$ has an unvisited neighbor after $b$ in~$\sigma^+$, choose any such vertex in~$S$.
  \item Otherwise, choose $b$.
\end{enumerate}
For a fixed reference ordering, Step~\ref{step:upward-second} can admit more than one choice.

The restriction to an \textsc{lbfs}$^+$ reference matters even for unit interval graphs.  Take the triangle on $1,3,4$ with a pendant vertex~$2$ adjacent to~$1$.  A unit interval model is $I_2=[0,1]$, $I_1=[1,2]$, and $I_3=I_4=[2,3]$.  If we use the \textsc{lbfs} ordering $\langle 1,2,3,4\rangle$ as the reference, the upward rule starts at~$4$.  In the next snapshot $\{1,3\}$, vertex~$1$ has no earlier neighbor in the reference, and the only unvisited vertex outside the snapshot is~$2$, which precedes~$3$.  Thus neither Step~\ref{step:upward-first} nor Step~\ref{step:upward-second} applies, and the rule chooses~$3$ although only~$1$ is exposed.  The resulting ordering $\langle 4,3,1,2\rangle$ is unanchored, so the exposure sweep cannot produce it by Lemma~\ref{lem:exposure-sweep}.

\begin{example}[An \textsc{lbfs}$^{\mathrm{e}}$ ordering that cannot be produced by \textsc{lbfs}$^{\uparrow}$]
\label{ex:exposure-not-upward}
Consider the unit interval graph below.
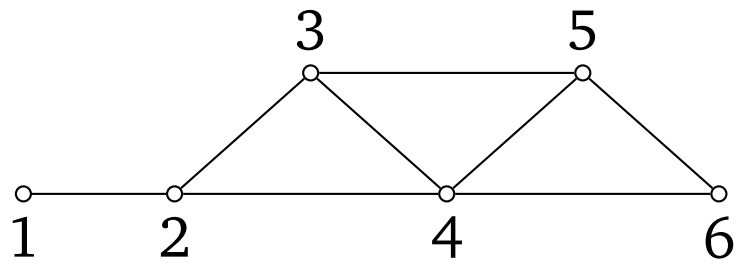
\begin{center}
  \begin{tikzpicture}[every node/.style={empty vertex}]
    \node["$1$" below] (v1) at (0,0) {};
    \node["$2$" below] (v2) at (1,0) {};
    \node["$3$" above] (v3) at (1.9,.8) {};
    \node["$4$" below] (v4) at (2.8,0) {};
    \node["$5$" above] (v5) at (3.7,.8) {};
    \node["$6$" below] (v6) at (4.6,0) {};
    \draw (v1)--(v2)--(v4)--(v6)
          (v2)--(v3)--(v5)--(v6)
          (v3)--(v4)--(v5);
  \end{tikzpicture}
\end{center}
The \textsc{lbfs} ordering $\sigma=\langle1,2,3,4,5,6\rangle$ gives the reference $\sigma^+=\langle6,5,4,3,2,1\rangle$.  Then $\textsc{lbfs}^{\mathrm{e}}(G, \sigma^+)$ first visits $1,2$ and reaches the snapshot $\{3,4\}$, when it can choose either.  The forest parents of $3$ and~$4$ are $5$ and~$6$, respectively, both outside the snapshot.  Thus, the result can be $\sigma$ or $\langle1,2,4,3,5,6\rangle$.
Suppose the upward sweep with an admissible reference~$\pi^+$ can produce $\sigma$.  The reference~$\pi^+$ must end at $1$, the first vertex of $\sigma$.  Since $\pi^+$ is itself a $+$ sweep, it starts at an end vertex.  The only simplicial vertices are $1$ and~$6$, so $\pi^+$ starts at $6$.  Every \textsc{lbfs} starting there visits $4$ before $3$.  At the snapshot $\{3,4\}$ the upward rule would therefore choose $4$, whose earlier neighbor $6$ is still unvisited.
\end{example}

\begin{example}[An \textsc{lbfs}$^{\uparrow}$ ordering that is not anchored]\label{ex:upward-not-anchored-chordal}
The split graph below is chordal, with clique $\{2,4,5,6,7\}$ and independent set $\{1,3,8,9,10,11\}$.  The vertices $\{2,3,4,7,8,9\}$ induce the six-vertex double dagger of Figure~\ref{cert:fig:ddag}, so the graph is non-interval.
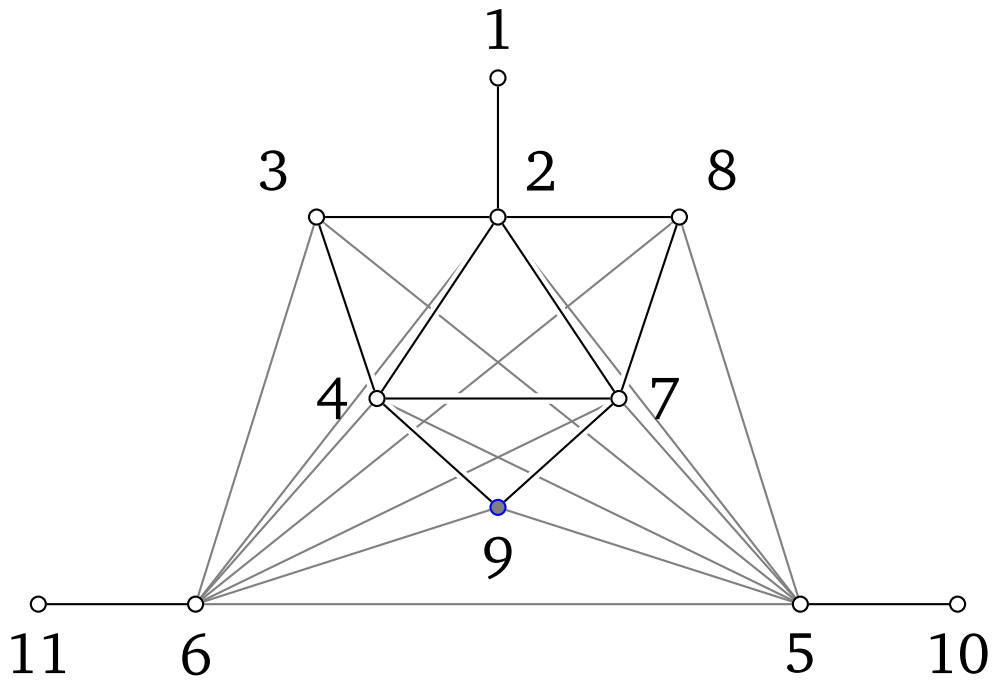
\[
\begin{tikzpicture}[baseline=(current bounding box.center),scale=.80]
  \node[empty vertex,"$1$"] (v1) at (0,2.65) {};
  \node[empty vertex,"$2$" above right] (v2) at (0,1.5) {};
  \node[empty vertex,"$3$" above left] (v3) at (-1.5,1.5) {};
  \node[empty vertex,"$4$" left] (v4) at (-1,0) {};
  \node[empty vertex,"$5$" below] (v5) at (2.5,-1.7) {};
  \node[empty vertex,"$6$" below] (v6) at (-2.5,-1.7) {};
  \node[empty vertex,"$7$" right] (v7) at (1,0) {};
  \node[empty vertex,"$8$" above right] (v8) at (1.5,1.5) {};
  \node[filled vertex,"$9$" below] (v9) at (0,-.9) {};
  \node[empty vertex,"$10$" below] (v10) at (3.8,-1.7) {};
  \node[empty vertex,"$11$" below] (v11) at (-3.8,-1.7) {};
  \begin{scope}[on background layer]
    \foreach \i in {2,3,4,7,8,9} {
      \draw[gray] (v5)--(v\i) (v6)--(v\i);
    }
    \draw[gray] (v5)--(v6);
    \draw[preaction={draw=white,line width=2pt}]
      (v2)--(v4)--(v7)--(v2)
      (v3)--(v4)--(v9)--(v7)--(v8)--(v2)--(v3);
    \draw (v1)--(v2) (v10)--(v5) (v11)--(v6);
  \end{scope}
\end{tikzpicture}
\qquad
\begin{aligned}
  \sigma &:\ 8,[7,[6,[2,5]]],4,9,3,11,1,10,\\
  \sigma^+ &:\ 10,5,[3,[4,[2,6]],7,9,8],1,11,\\
  \pi &:\ 11,6,[5,[2,[8,7,4,3],9]],10,1.
\end{aligned}
\]
Here $\sigma$ is an \textsc{lbfs} ordering, $\sigma^+=\textsc{lbfs}^+(G,\sigma)$, and $\pi$ is one upward-sweep output with reference~$\sigma^+$.  In the first two proper nonsingleton snapshots of $\pi$, the sweep chooses $5$ through its earlier unvisited neighbor $10$, then $2$ through its unvisited neighbor $1$, which follows the last tied vertex $8$ in~$\sigma^+$.

The next snapshot consists of $3,4,7,8$ in that order in~$\sigma^+$.  Vertex $3$ has no earlier unvisited neighbor, and no vertex in the snapshot has an unvisited neighbor after $8$ in~$\sigma^+$.  Vertex $9$ lies between $7$ and~$8$ in the reference, so neither rule uses it.  The sweep chooses $8$, which has no unvisited neighbor outside the snapshot, although $4$ and~$7$ both see $9$ outside it.  This violates condition~\ref{cond:anchor-exposed}.
\end{example}

\begin{theorem}\label{thm:upward-contained-in-exposure}
Let $\sigma$ be an \textsc{lbfs} ordering of an interval graph~$G$, and put $\sigma^+=\textsc{lbfs}^+(G,\sigma)$.  For every ordering~$\pi$ that the upward sweep $\textsc{lbfs}^{\uparrow}(G,\sigma^+)$ can produce, there is an \textsc{lbfs} ordering~$\sigma'$ such that the exposure sweep $\textsc{lbfs}^{\mathrm{e}}(G,\sigma')$ can produce $\pi$.
\end{theorem}
\begin{proof}
Fix an upward-sweep output~$\pi$ with reference~$\sigma^+$.  We prove two claims by induction on $|V(G)|$.  If $G$ is nonempty, then $\pi$ ends at the first vertex of $\sigma^+$.  There is an \textsc{lbfs} ordering~$\sigma'$ such that at every snapshot~$S$ of~$\pi$, the vertex chosen by~$\pi$ is first in $\sigma'|_S$ if $S$ has an exposed vertex, and last in $\sigma'|_S$ otherwise.

First, $\textsc{lbfs}^{\uparrow}$ chooses an exposed vertex whenever there is one.  The choices in Steps~\ref{step:upward-first} and~\ref{step:upward-second} are exposed by definition.  If Step~\ref{step:upward-first} fails, all vertices in~$N_{\sigma^+}(a)$ are already visited in~$\pi$, so all of $S$ sees them.  Since $a$ is the first vertex of $S$ in~$\sigma^+$, all of $S$ is unvisited just before $\sigma^+$ visits $a$.  The labels of these vertices contain the label of $a$, which is maximum.  Thus $S\subseteq S_{\sigma^+}(a)$.

Suppose both tests fail and $y$ is an unvisited vertex outside $S$ with a neighbor in $S$.  Put $T=S_{\sigma^+}(a)$, which contains $S$.  A vertex before $a$ in $\sigma^+$ is adjacent to all or none of $T$.  Thus if $y$ preceded $a$, it would see $a$ and make the first test succeed.  The second test rules out $y$ following $b$.  Hence $a<_{\sigma^+}y<_{\sigma^+}b$, and $y\in T$ by contiguity.  By Lemma~\ref{lem:localized-return}, $\sigma|_T$ is an \textsc{lbfs} ordering ending at $a$, so $a$ is an end vertex of $G[T]$ and is simplicial there.  The restriction $\sigma^+|_T$ starts at $a$ and visits its neighbors before its nonneighbors.

If $S$ is a clique, then $b$ sees $a$ and so does $y$, which precedes $b$ in $\sigma^+$.  Since $a$ is simplicial in $G[T]$, $y$ sees $b$.  Thus the last rule chooses the exposed vertex $b$.

If $S$ is not a clique, it contains a nonneighbor of $a$, so its last vertex $b$ in $\sigma^+$ misses $a$.  As $y$ has a smaller label than the vertices of $S$ in $\pi$, some visited vertex $d$ sees all of $S$ and misses $y$.  Such a vertex cannot precede $a$ in $\sigma^+$, since it sees $a\in T$ and misses $y\in T$.  Nor can it follow $b$, since its earlier neighbors $a$ and $b$ are nonadjacent.  Hence $d\in T$, and simpliciality of $a$ gives that $y$ misses $a$ as well.

By the end vertex theorem, choose an interval model of $G[T]$ with $a$ leftmost.  Both $b$ and $y$ lie to the right of $a$.  The interval of $d$ meets $a$ and $b$ and stops before $y$, so the left endpoint of $b$ lies before that of $y$.  Every neighbor of $a$ that sees $y$ in $G[T]$ therefore sees $b$, and $d$ sees $b$ and misses $y$.  After $\sigma^+|_T$ visits the neighbors of $a$, the label of $b$ strictly contains that of $y$.  This forces $b<_{\sigma^+}y$, a contradiction.

The claimed priorities in~$\sigma'$ suffice to reproduce~$\pi$.  At a snapshot with an exposed vertex, let $x$ be the upward choice and let $y$ be an unvisited neighbor of $x$ outside $S$.  If $y<_{\sigma'}x$, then $x$ has a forest parent preceding it and hence outside $S$.  If $x<_{\sigma'}y$ and $y$ has parent $x$, the edge $xy$ witnesses exposure in the forest.  Otherwise the parent of $y$ precedes $x$ and is adjacent to $x$ by the perfect elimination theorem applied to the earlier neighbors of~$y$.  Hence $x$ has a parent preceding it and outside $S$ in this case as well.  At a snapshot without an exposed vertex, the exposure sweep takes the last vertex in $\sigma'|_S$.

In an interval model in which $q$ has the unique smallest left endpoint, all \textsc{lbfs} orderings starting at $q$ process the same sequence of sets, which we call \emph{reference blocks}.  The first block is $\{q\}$, and each next block is the entire snapshot at entry.  Once the visited vertices form an initial segment by left endpoint, their neighborhoods among the unvisited vertices are initial segments of the remaining left-endpoint order.  Hence the unvisited labels are nested by inclusion in that order, and the maximum-label set is another initial segment.  The partition therefore depends only on the sets of vertices visited at the block boundaries.  Every \textsc{lbfs} ordering within a block is admissible there, since its vertices share the label at entry and all later blocks have smaller labels at that point.  In particular, the last block is a module.

The empty graph is immediate.  On a nonempty complete graph every snapshot consists of all remaining vertices, so the upward sweep reverses $\sigma^+$ and we can take $\sigma'=\sigma^+$.  Now suppose $G$ is noncomplete, and let $q$ and $p$ be the first and last vertices of $\sigma^+$.  By the end vertex theorem, there is a clique path whose first clique contains $q$ as a simplicial vertex.  Use its interval model with $q$ having the unique smallest left and right endpoints, and form the reference blocks of $\sigma^+$.  The last block~$L$ is anticomplete to $q$.  Indeed, $q$ is simplicial and hence is not universal in a noncomplete graph, and its neighbors, if any, form the block immediately after $\{q\}$.

The restriction of $\sigma^+$ to the module~$L$ ends at $p$, so $p$ is an end vertex of $G[L]$.  Give $G[L]$ a new model of positive-length intervals wholly to the right of the outside intervals, with $p$ having the unique largest right endpoint.  Extend the right endpoint of each outside neighbor of $L$ to the largest new left endpoint.  Each such interval originally met $L$, so it already reached at least as far as every outside left endpoint.  The extensions preserve the edges among outside vertices and make each extended interval meet every new interval of $L$.  All other intervals outside $L$ keep their endpoints, including that of $q$.

Reflect the resulting model.  The upward sweep starts at $p$, now the vertex with the unique smallest left endpoint.  Hence $\pi$ visits the blocks of this reflected model, ending in a proper terminal block~$C$ containing $q$, the vertex with the largest left endpoint.  As $C$ is a module, $\sigma^+|_C$ is the $+$ sweep of $\sigma|_C$ by Lemma~\ref{lem:localized-return}.  At entry to $C$, all vertices outside $C$ have been visited and the vertices in $C$ have equal labels.  Thus $\pi|_C$ is an upward run on $G[C]$ with reference $\sigma^+|_C$.  Induction makes $q$ the last vertex of $\pi$.  Consequently, every snapshot of $\pi$ containing $q$ is a suffix and has no exposed vertex.

Return to the reference blocks of $\sigma^+$.  At a snapshot~$S$ of $\pi$ with an exposed vertex, the choice lies in the earliest reference block meeting $S$.  If Step~\ref{step:upward-first} succeeds, it chooses $a$.  Otherwise, $S\subseteq S_{\sigma^+}(a)$ as shown above.  Here $a\ne q$, and $S_{\sigma^+}(a)$ is contained in the reference block of $a$, since the labels at entry to that block distinguish it from all later blocks.

For each snapshot $S_0$ without an exposed vertex, let $M(S_0)=S_0\cap B$, where $B$ is the last reference block meeting $S_0$.  The upward choice at $S_0$ is its last vertex in $\sigma^+$, which belongs to $M(S_0)$.  The snapshot $S_0$ is a module of $G$.  Every vertex of $S_0\setminus M(S_0)$ precedes $B$ in $\sigma^+$ and sees all or none of $B$, because $B$ is a snapshot at entry.  Thus $M(S_0)$ is a module of $G$, proper because it lies in one reference block.

Let $M=M(S_0)$.  The reference $\sigma^+|_M$ is the $+$ sweep of $\sigma|_M$ by Lemma~\ref{lem:localized-return}.  For a choice $x\in M$ at a snapshot~$T$ of $\pi$, we have $T\subseteq S_0$, and the restricted snapshot is $T\cap M$ by module uniformity.  If $T$ has no exposed vertex, the restricted snapshot also has none, and taking the last vertex in the reference restricts to the same choice.  If $T$ has an exposed vertex, its choice $x$ lies in the earliest reference block meeting $T$.  Because $x\in B$, the last block meeting $S_0$, this gives $T\subseteq M$.

When $M$ is not a clique, its neighbors outside $M$ form a clique.  Two nonadjacent such neighbors and two nonadjacent vertices in $M$ would induce a four-cycle.  Any unvisited neighbor outside $M$ would see every visited neighbor of $x$, by module uniformity inside $M$ and by the clique outside it.  Its label would contain the maximum label of $x$, putting it in $T\subseteq M$.  Thus in this case all unvisited neighbors of vertices of $M$ lie in $M$, so both upward tests and the exposed status of $T$ are preserved under restriction.  When $M$ is a clique, its vertices are true twins.  The last vertex of $S_0$ in $\sigma^+$ belongs to $M$ and is simplicial in $G[S_0]$, so all vertices in $M$ are simplicial there.  Since $S_0$ has no exposed vertex at entry, an unvisited neighbor of $x$ is in $S_0$ and shares every visited neighbor of $x$.  It is therefore in $T$.  Since $x$ is unexposed, the upward rule's exposure property implies that $T$ has no exposed vertex.  In both cases $\pi|_M$ is an upward run with reference $\sigma^+|_M$.

To construct $\sigma'$, start with $\pi|_B$ in each reference block~$B$, an \textsc{lbfs} ordering by the chordal \textsc{lbfs} theorem.  The snapshots $S_0$ are disjoint or nested.  The sets $M(S_0)$ inherit this property, since distinct reference blocks are disjoint.  In each block substitute the internal orderings given by induction in the inclusion-maximal modules $M(S_0)$.  A substitution preserves the exterior vertex order and the position of the first visit to the module relative to exterior vertices.  To see this, keep the old prefix until the first visit to the module and then choose its new first vertex, which has the same label.  The relative priority of two exterior vertices depends only on the visits to exterior vertices and the first visit to the module.  If the first visit distinguishes them, later visits to the module cannot change that distinction.  Otherwise their adjacencies to the module agree.  The exterior priority thus permits the prescribed exterior order, while the uniform exterior label updates permit the prescribed internal order.  After the first visit, choose the higher-labeled of the two next prescribed vertices whenever both remain.  The substitutions can be made successively because the maximal modules are disjoint.  Concatenate the resulting block orderings to obtain $\sigma'$.

If a snapshot~$S$ has an exposed vertex and its choice $x$ lies in a substituted module, then $S$ lies in the module and stays exposed there.  Induction therefore puts $x$ first in $\sigma'|_S$.  Otherwise, only a substitution in the block of $x$ could place another member of $S$ before $x$.  If $S$ meets such a substituted module $M(S_0)$, it strictly contains $S_0$, since $S\subseteq S_0$ would give $x\in M(S_0)$.  Thus $x$ originally precedes the first visit to $M(S_0)$ and keeps that precedence.  Finally, if $S$ has no exposed vertex, its intersection with the substituted module containing $M(S)$ is exactly $M(S)$.  The restricted snapshot also has no exposed vertex, so induction puts the choice last there.  All other vertices of $S$ are in earlier reference blocks, which puts the choice last in $\sigma'|_S$.
\end{proof}

\section[Repeated sweeps]{Repeated \textsc{lbfs}$^+$ sweeps}\label{sec:repeated-sweeps}

Corneil et al.~\cite[Corollary~2.14]{corneil-16-graph-searching-cocomparability} showed that \textsc{lbfs}$^+$ preserves cocomparability orderings.  On interval graphs, the perfect elimination theorem gives the clique property of earlier neighborhoods, so a cocomparability ordering produced by \textsc{lbfs}$^+$ is an interval ordering.  For connected interval graphs, reversal of the given clique path follows from Scheffler's result for strictly monotone searches~\cite[Lemma~4.12]{scheffler-25-semi-proper-interval}.  The clique-path criterion (Theorem~\ref{thm:final-sweep-criterion}) gives a direct proof of the reversal property.

\begin{corollary}[Preservation of interval orderings]
\label{cor:plus-preserves-interval}
Let $\sigma$ be an interval ordering of~$G$, consistent with a clique path $K_1,\ldots,K_k$.  Then $\textsc{lbfs}^{+}(G,\sigma)$ is consistent with $K_k,\ldots,K_1$ and is an interval ordering of~$G$.
\end{corollary}
\begin{proof}
Put $K_{k+1}=\varnothing$.  At original index $i$, the reversed path has first-clique block $K_i\setminus K_{i+1}$ and preceding separator $K_i\cap K_{i+1}$.  Let $y$ belong to a later block of the reversed path, so $\rp(y)<i$, and suppose $K_i\cap K_{i+1}\subseteq N(y)$.  Maximality of $K_i$ gives a vertex $b\in K_i\setminus N(y)$, and the separator inclusion ensures $b\in K_i\setminus K_{i+1}$.  Since $b,y$ are nonadjacent and $b\in K_i$, their clique occurrences give
\[
\lp(y)\le\rp(y)<\lp(b).
\]
Consistency of $\sigma$ with the original path implies $y<_\sigma b$.  Thus $\sigma$ satisfies the tie-breaking condition with respect to the reversed path, and Theorem~\ref{thm:final-sweep-criterion} applies.
\end{proof}

In the tree in Figure~\ref{cert:fig:cor:a--z}, a first sweep starting at vertex $1$ visits $2$, then $3,4$ in either order, then their respective leaves in the same order.  Up to reflection, the first \textsc{lbfs} and the next two $+$ sweeps give
\begin{equation}
  \label{trace:repeated-plus-three}
  \begin{aligned}
    \sigma_1&=\langle1,2,3,4,5,6\rangle,\\
    \sigma_2&=\langle6,4,2,3,1,5\rangle,\\
    \sigma_3&=\langle5,3,2,1,4,6\rangle.
  \end{aligned}
\end{equation}

Both $\sigma_1$ and~$\sigma_2$ place a nonneighbor of $3$ between $3$ and its neighbor $5$.  The intervening vertex is $4$ in~$\sigma_1$ and~$1$ in~$\sigma_2$.  The third ordering follows the clique path $\langle\{5,3\},\{3,2\},\{2,1\},\{2,4\},\{4,6\}\rangle$.  Thus a run starting at $1$ requires three sweeps in total.

For an interval graph~$G$, start from an arbitrary \textsc{lbfs} ordering~$\sigma_1$ and put $\sigma_{i+1}=\textsc{lbfs}^{+}(G,\sigma_i)$.  Define the \emph{sweep count} $s(G)$ to be the least integer $t\ge1$ for which $\sigma_t$ is an interval ordering for every choice of $\sigma_1$.  The initial \textsc{lbfs} counts as sweep~$1$.  By Corollary~\ref{cor:plus-preserves-interval}, the order at sweep~$t$ is an interval ordering exactly when the run has reached one by that sweep.  The orderings in~\eqref{trace:repeated-plus-three} give $s(G)\ge3$ for that tree.
Dusart and Habib~\cite[Theorem~4.14]{dusart-17-cocomparability-recognition} proved $s(G)\le n$ for every interval graph on $n$ vertices.
We improve the bound to $\lceil n/2\rceil$ and show that it is attained for every $n\ge2$ except $3$ and $5$.  Moreover, every interval graph is an induced subgraph of an interval graph~$G'$ with $s(G')=2$ (Proposition~\ref{prop:two-sweep-extension}).

An ordering~$\sigma$ is a \emph{cocomparability ordering} if $a<_\sigma b<_\sigma c$ and $ac\in E(G)$ imply $ab\in E(G)$ or $bc\in E(G)$.  A graph admitting such an ordering is a \emph{cocomparability graph}.  Dusart and Habib~\cite[Theorem~4.13]{dusart-17-cocomparability-recognition} used companion partitions to show that $\sigma_n$ is a cocomparability ordering on this class.  The last children of the parts have a module property that lets us account for two vertices per sweep.

\begin{theorem}\label{prop:repeated-plus-bound}
Let $G$ be a cocomparability graph on $n\ge1$ vertices, let $\sigma_1$ be any \textsc{lbfs} ordering, and put $\sigma_{i+1}=\textsc{lbfs}^{+}(G,\sigma_i)$.  Then $\sigma_{\lceil n/2\rceil}$ is a cocomparability ordering.  If $G$ is an interval graph, it is also an interval ordering, so $s(G)\le\lceil n/2\rceil$.
\end{theorem}
\begin{proof}
We use the companion-partition induction of Dusart and Habib~\cite[proof of Theorem~4.9]{dusart-17-cocomparability-recognition}, with a modified initialization.  Recall that an ordered partition is left-modular if vertices in the same part have identical neighborhoods in the union of earlier parts.  It is \emph{compatible} with an ordering if every nonadjacent pair in different parts appears in the order of its parts.

Let $s$ be the last vertex of $\sigma_1$.  For $n\ge2$, initialize
\[
\mathcal P_0=\langle V(G)\rangle,\qquad
\mathcal P_1=\langle V(G)\setminus\{s\},\{s\}\rangle.
\]
The induction in the cited proof maintains left-modular partitions $\mathcal P_i$ compatible with both $\sigma_i$ and some cocomparability ordering.  Its additional invariant says that, within each old part, the order of the new parts agrees with $\sigma_i$ for all vertex pairs.  These induction hypotheses do not require the initial partition to have only one part.  For $i\ge2$, the subsequent \emph{Partition} step refines the reversal of $\mathcal P_{i-1}$ and makes the first child of each old part a singleton.  Our initialization satisfies these hypotheses.  The singleton $\{s\}$ comes last in~$\sigma_1$ and in some cocomparability ordering~\cite[Theorem~3.2]{dusart-17-cocomparability-recognition}.  Thus $\mathcal P_1$ is compatible with both orderings.  Left-modularity of $\mathcal P_0,\mathcal P_1$ is immediate.  We use the same subsequent \emph{Partition} steps.

\medskip\noindent\textbf{The last child is a module.}
Let $L$ be the last new part obtained from an old part $A$.  Every vertex in an earlier old part has uniform adjacency to $A$ by old left-modularity.  Every vertex in a later old part precedes $L$ in the new partition, because the old parts are reversed, and therefore has uniform adjacency to $L$ by new left-modularity.  The same holds for vertices in the other children of $A$, all of which precede $L$.  These cases exhaust $V(G)\setminus L$, so $L$ is a module of~$G$.

\medskip\noindent\textbf{A violation stays in one part.}
Suppose an ordering $\sigma_i$ contains an umbrella $a<_{\sigma_i}b<_{\sigma_i}c$, where $ac\in E(G)$ and $ab,bc\notin E(G)$.  We claim that $a,b$ lie in the same part of $\mathcal P_i$.  Otherwise, if $b,c$ lie in different parts, compatibility with $\sigma_i$ places their three parts in the order $a,b,c$.  Compatibility with a cocomparability ordering would then preserve this umbrella, a contradiction.  If $b,c$ lie in the same part, the part of $a$ precedes it, and left-modularity contradicts $ab\notin E(G)$ and $ac\in E(G)$.

\medskip\noindent\textbf{Two vertices per transition.}
We prove the theorem by strong induction on $n$; the cases $n\le2$ are immediate.  Put $t=\lceil n/2\rceil$.  For every proper module~$M$, the restricted sequence $\sigma_i|_M$ starts with an \textsc{lbfs} and continues with successive $+$ sweeps on $G[M]$.  Outside vertices update all labels in~$M$ uniformly, so the internal label comparisons and $+$ tie rule are preserved.  Cocomparability orderings restrict to induced subgraphs and are preserved by $+$ sweeps~\cite[Proposition~5.2]{dusart-17-cocomparability-recognition}.  The induction hypothesis thus gives a cocomparability ordering $\sigma_t|_M$.

If $\sigma_t$ has an umbrella $a<_{\sigma_t}b<_{\sigma_t}c$, then $a,b$ lie in a common part of $\mathcal P_t$ by the preceding claim.  Any module containing both must also contain $c$, which distinguishes them.  Thus no proper module contains both $a,b$, since its restriction of $\sigma_t$ would have the umbrella.

For $1\le i\le t$, let $A_i$ be the ancestor part containing $a,b$ in~$\mathcal P_i$.  We have $|A_1|\le n-1$.  At every transition, $A_i$ is neither the first child, which is a singleton, nor the last child, which is a proper module.  Hence at least two vertices of $A_{i-1}$ lie outside $A_i$.  Consequently
\[
2\le |A_t|\le n-1-2(t-1)=n-2t+1\le1,
\]
a contradiction.  On an interval graph, the perfect elimination theorem turns this cocomparability ordering into an interval ordering.  If $a<_{\sigma_t}b<_{\sigma_t}c$, $ac\in E(G)$, and $ab\notin E(G)$, the cocomparability condition gives $bc\in E(G)$.  The earlier neighbors $a,b$ of $c$ would then have to be adjacent.
\end{proof}

The clique-path criterion describes the stopping condition for this refinement argument, and Corollary~\ref{cor:plus-preserves-interval} describes every subsequent sweep by reversing a consistent clique path.  Theorem~\ref{prop:repeated-plus-bound} still uses the companion-partition progress argument; a proof tracking clique-path blocks alone would give a more direct explanation.

\begin{proposition}[Three and five vertices]
\label{prop:repeated-plus-small}
The worst-case number of total sweeps is one on three vertices for both interval and cocomparability graphs.  On five vertices it is two for interval graphs and three for cocomparability graphs.
\end{proposition}
\begin{proof}
On three vertices, the complete and edgeless graphs are immediate, and the ends of a single edge occur consecutively in an \textsc{lbfs} ordering.  On $P_3$, an \textsc{lbfs} starting at a leaf visits the center second.  Starting at the center allows either order of the leaves.  All these orders are interval orderings.

On five vertices, the disconnected case follows from Theorem~\ref{prop:repeated-plus-bound} applied to each component, since each sweep visits a component consecutively and restricts to the corresponding sweep there.  Suppose $G$ is connected, and let $s$ be last in the initial sweep.  By Theorem~\ref{lem:end-vertex}, some clique path begins with $N[s]$.  The $+$ sweep starts at $s$ and visits this entire clique first.  If at most two vertices remain, their neighborhoods in~$N[s]$ are nested along the clique path.  The label rule puts the vertex with the larger neighborhood first when the inclusion is strict.  Thus every vertex of $N[s]$ sees a prefix of the remaining vertices, as required.

Otherwise $s$ is a leaf with neighbor $u$, and the $+$ sweep has order $\langle s,u,x,y,z\rangle$.  All remaining neighbors of $u$ precede its nonneighbors, so a violation of the interval-ordering condition must occur on $(x,y,z)$.  Then $xz$ is an edge and~$xy$ is absent, and Theorem~\ref{thm:peo} rules out $yz$.  The label rule forces $ux$ and connectivity forces $uy$.  If $uz$ were an edge, the label from $x$ would put $z$ ahead of $y$.  Hence $G$ is the path $s$--$u$--$x$--$z$ with the extra leaf $y$ at $u$.  An initial sweep starting at $u$ or $y$ would visit $s$ before the more distant $z$.  It must therefore start at $x$ or $z$, so $x$ precedes $y$ in that sweep.  The $+$ rule would then pick $y$ before $x$ after $s,u$, a contradiction.

On the path $1$--$2$--$3$--$4$--$5$, the initial \textsc{lbfs} ordering $\langle2,3,1,4,5\rangle$ violates the condition on $(3,1,4)$.  Its $+$ sweep gives $\langle5,4,3,2,1\rangle$.

For cocomparability graphs on five vertices, the house attains the upper bound of three.  It has the cycle $a,b,c,d,a$ and a vertex~$x$ adjacent exactly to $c,d$.  Its complement is the path $c,a,x,b,d$, which admits a transitive orientation from one bipartition class to the other.  The initial \textsc{lbfs} $\langle c,b,d,x,a\rangle$ gives the $+$ sweep $\langle a,d,b,c,x\rangle$.  These orderings have the umbrellas $(b,x,a)$ and $(d,b,x)$, respectively.
\end{proof}

Ma's seventeen-vertex graph is an earlier example that requires several $+$ sweeps~\cite[Figure~5]{dusart-17-cocomparability-recognition}.  The following family attains the general bound in Theorem~\ref{prop:repeated-plus-bound}.

\begin{proposition}[Tight examples for odd orders]
\label{prop:repeated-plus-tight}
For every odd $n\ge7$, there is a connected interval graph~$G$ on $n$ vertices with $s(G)=(n+1)/2$.
\end{proposition}
\begin{proof}
Write $n=2k+1$ with $k\ge3$.  Take a clique $C=\{c_1,\ldots,c_k\}$ and an independent set $\{x_1,\ldots,x_{k+1}\}$.  Set
\[
N(x_j)=\{c_i:1\le i\le j-2\}\cup \{c_j\}
\qquad(1\le j\le k),
\]
and set $N(x_{k+1})=\{c_1,\ldots,c_{k-1}\}$.  The graph is connected, and Figure~\ref{fig:repeated-plus-tight} shows the case $k=4$.

\begin{figure}[ht]
  \centering\small
  \begin{tikzpicture}[x=1.35cm,y=.44cm]
    \foreach \i in {1,...,6}
      \draw[gray,densely dotted] (\i,.25)--(\i,4.35);
    \begin{scope}[every path/.style={{|[right]}-{|[left]}}]
      \draw[thick] (1,4) node[left] {$c_1$} -- (5,4);
      \draw[thick] (3,3) node[left] {$c_2$} -- (6,3);
      \draw[thick] (2,2) node[left] {$c_3$} -- (4,2);
      \draw[violet,very thick] (4,1) node[left] {$c_4$} -- (5,1);
    \end{scope}
    \foreach \i/\j in {1/1,2/3,6/2}
      \fill (\i,.25) circle (1.35pt) node[below] {$x_{\j}$};
    \foreach \i/\j in {3/5,5/4}
      \fill[violet] (\i,.25) circle (1.65pt) node[below] {$x_{\j}$};
    \node[below] at (4,.25) {$C$};
  \end{tikzpicture}
  \caption{The nine-vertex interval graph from
    Proposition~\ref{prop:repeated-plus-tight}. The dotted lines mark
    the maximal cliques. In the fourth sweep, the highlighted vertices
    occur in the order $c_4,x_5,x_4$, with $c_4$ adjacent to $x_4$
    and nonadjacent to $x_5$.}
  \label{fig:repeated-plus-tight}
\end{figure}
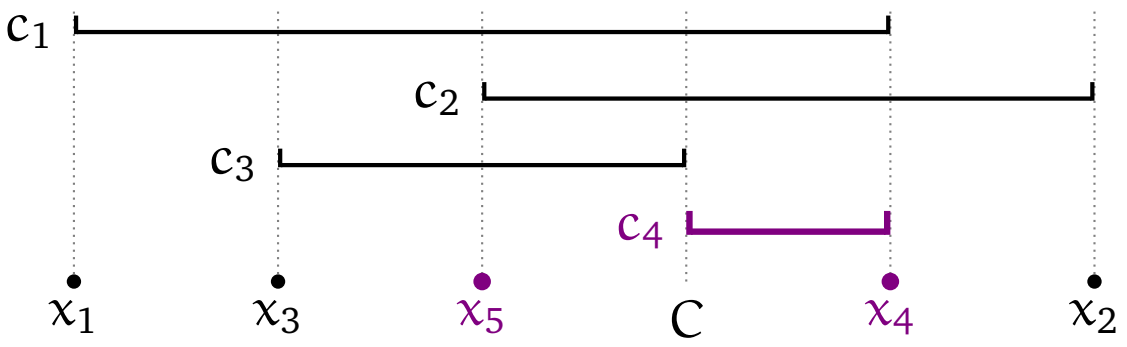

For $i = 1, 2$,
\[
  \{c_{i}\} = N(x_{i}) \subset N(x_{i+2}) \subset \cdots.
\]
The maximal cliques are $C$ and the sets $N[x_j]$.  The nesting gives a clique path consisting of the odd-indexed $N[x_j]$ in increasing order, then $C$, then the even-indexed $N[x_j]$ in decreasing order.

Start $\sigma_1$ with $c_3,c_2,c_1$ followed by the remaining core vertices in increasing index order.  Then list the independent vertices in decreasing order of their labels.  Every unvisited core vertex has the full label during the clique prefix, and afterwards the labels of the independent vertices stay fixed.  This makes $\sigma_1$ a legal \textsc{lbfs} ordering.  For $k=4$, it is
\[
  \langle c_3,c_2,c_1,c_4,x_5,x_3,x_4,x_2,x_1\rangle.
\]
Vertex $x_1$ is last because it alone among the $x_j$ misses both $c_3$ and~$c_2$.  The subsequent sweeps alternate between starting at $x_1$ and starting at $x_2$.  From $x_1$ the next vertex is $c_1$, which sees all other vertices except $x_2$.  From $x_2$ the next vertex is $c_2$, whose only remaining nonneighbors are $x_1$ and~$x_3$.  The vertex $c_3$ is visited before either and gives $x_3$ priority over $x_1$.

After selecting any $x_j$, the search visits all its unvisited core neighbors consecutively.  Indeed, between such choices every unvisited core vertex sees all visited core vertices and none of the previously selected $x_i$.  The core vertices are therefore tied for the largest label; choosing $x_j$ gives its unvisited core neighbors priority over all others.  Call this visit to $x_j$ and its newly visited core neighbors a block.

We claim that for $2\le t\le k$, sweep $\sigma_t$ starts with the blocks of $x_1,x_3,\ldots,x_{t-1}$ if $t$ is even, and of $x_2,x_4,\ldots,x_{t-1}$ if $t$ is odd.  When $t<k$, its next block is that of $x_{t+2}$.  For $t=2$, after $x_1,c_1$, the tied independent vertices are $x_3,\ldots,x_{k+1}$.  Of these, only $x_4$ misses $c_3$, so it is last among them in~$\sigma_1$.  All core vertices precede $x_4$ there as well, and the $+$ rule picks $x_4$.

For the induction, the alternating starts give the first block.  After a block of $x_i$ in the stated parity prefix, the visited core vertices are precisely $c_1,\ldots,c_{i-2},c_i$, and the unvisited independent vertices tied with the remaining core are exactly $x_{i+2},\ldots,x_{k+1}$.  To select the next prescribed vertex $x_j$ of the parity prefix, with $j=i+2$, compare these candidates in~$\sigma_{t-1}$.  That sweep visits $c_{j-1}$ in its block of $x_{j-1}$, before any core vertex with index at least $j$.  Every competing $x_h$ with $h>j$ sees $c_{j-1}$ and all earlier core vertices, whereas $x_j$ misses $c_{j-1}$.  Any candidate core vertex also sees those core vertices, unless it has already been visited.  Earlier independent vertices cannot favor $x_j$, as they have no edges to it.  Consequently $x_j$ follows all other candidates in~$\sigma_{t-1}$ and is chosen by the $+$ rule.

After completing the block of $x_{t-1}$, the tied independent vertices start at $x_{t+1}$.  When $3\le t<k$, the preceding sweep has already chosen $x_{t+1}$ as its first block after its parity prefix.  In that block it visits $c_{t+1}$ before any core vertex with higher index.  The same comparison, now with $j=t+2$, puts $x_{t+2}$ after every candidate in~$\sigma_{t-1}$: $x_{t+1}$ itself was selected before $c_{t+1}$, and the remaining candidates have priority over $x_{t+2}$ through $c_{t+1}$.  This proves the induction.

In sweep $\sigma_k$, after the block of $x_{k-1}$, the tie consists of $c_{k-2},c_k,x_{k+1}$.  In $\sigma_{k-1}$, the block of $x_{k+1}$ precedes $c_k$, which is not one of its neighbors.  Thus $c_k$ has priority over $x_{k+1}$ in~$\sigma_k$.  Even if $c_{k-2}$ is chosen first, both see it and remain tied.  Also $x_{k+1}$ precedes $x_k$ by the earlier label from $c_{k-1}$.  Hence $(c_k,x_{k+1},x_k)$ is an umbrella in~$\sigma_k$.  By Corollary~\ref{cor:plus-preserves-interval}, no earlier sweep can have produced an interval ordering.  Theorem~\ref{prop:repeated-plus-bound} then gives equality on sweep $k+1$.
\end{proof}

\begin{corollary}[Tight examples for even orders]
\label{cor:repeated-plus-even}
For every even $n\ge2$, there is a connected interval graph~$G$ on $n$ vertices with $s(G)=n/2$.
\end{corollary}
\begin{proof}
For $n=2$, use $P_2$, which has $s(P_2)=1$ because both orderings are interval orderings.  For $n=4$, use the path $P_4$ with vertices $1,2,3,4$ in path order.  The initial \textsc{lbfs} ordering $\langle2,3,1,4\rangle$ violates the interval-ordering condition on $(3,1,4)$, so $s(P_4)=2$ by Theorem~\ref{prop:repeated-plus-bound}.  For $n=6$, the tree in Figure~\ref{cert:fig:cor:a--z} has sweep count three by the \eqref{trace:repeated-plus-three} and the same theorem.

For even $n\ge8$, take the example~$H$ on $n-1$ vertices from Proposition~\ref{prop:repeated-plus-tight}, so $s(H)=n/2$.  Adding a universal vertex $u$ gives a connected interval graph~$H'$ by adding an interval that covers all the original intervals.  Deleting $u$ from a sweep on $H'$ removes a common label entry whenever $u$ has been visited, so it preserves the label comparisons among the vertices of $H$.  The $+$ tie rule also restricts to $H$.  Conversely, any initial \textsc{lbfs} ordering of $H$ extends to one of $H'$ by placing $u$ first.

In any \textsc{lbfs} ordering of $H'$, the vertices preceding $u$ form a clique.  While $u$ is unvisited it has the full label, so each vertex chosen before it sees every earlier vertex.  A violation of the interval-ordering condition involving $u$ would require two nonadjacent vertices preceding $u$.  Thus a sweep on $H'$ gives an interval ordering exactly when its restriction to $H$ does.  Since every run on $H'$ restricts to a run on $H$ and every run on $H$ extends as above, $s(H')=s(H)=n/2$.
\end{proof}

\begin{corollary}\label{cor:odd-half-sweeps}
If $G$ is an interval graph, $n\ge3$ is odd, and the last two vertices of $\sigma_1$ are adjacent, then $\lfloor n/2\rfloor$ sweeps in total suffice to reach an interval ordering.
\end{corollary}
\begin{proof}
Write these vertices as $r,s$, in this order.  In the companion-partition argument of Theorem~\ref{prop:repeated-plus-bound}, initialize $\mathcal P_1=\langle V(G)\setminus\{r,s\},\{r\},\{s\}\rangle$.  Choose a clique path with $s$ simplicial in its last clique.  Since $r\in N(s)$, it also belongs to that clique.  Every nonneighbor of either $r$ or $s$ lies to its left in the interval model given by the path.  Thus an ordering consistent with this path witnesses compatibility of the new initialization.  The other invariants hold as before.  At $t=\lfloor n/2\rfloor$, every proper module already has an interval restriction, since its order is at most $n-1$.  The ancestor-part argument now starts with $|A_1|\le n-2$, giving $|A_t|\le n-2-2(t-1)=1$.
\end{proof}

Every interval graph embeds as an induced subgraph of an interval graph with a unique clique tree \cite[Theorem~3.18]{scheffler-25-semi-proper-interval}.  The following proof derives a sweep guarantee for such an extension directly from the tie-breaking condition.
\begin{proposition}[A two-sweep extension]\label{prop:two-sweep-extension}
Every interval graph~$H$ is an induced subgraph of a connected interval graph~$G$ with $s(G)=2$.
\end{proposition}
\begin{proof}
Start with the disjoint union of $H$ and a four-vertex path, and let $C_1,\ldots,C_k$ be a clique path of this union.  Represent each vertex~$v$ by $[\lp(v),\rp(v)]$, and add vertices $a_i$ represented by $[i,i+1]$ for $1\le i<k$.  The resulting interval graph~$G$ has maximal cliques
\[
D_i=C_i\cup\{a_{i-1},a_i\}\qquad(1\le i\le k),
\]
with nonexistent boundary vertices omitted.  Every $a_i$ belongs to exactly $D_i,D_{i+1}$, so these cliques must be consecutive in every clique path.  Thus $D_1,\ldots,D_k$ is unique up to reversal.  The graph is connected, since consecutive cliques share $a_i$.

Let $z$ be the last vertex of an arbitrary \textsc{lbfs} ordering~$\sigma$.  By the end vertex theorem, we may orient the unique clique path so that $z$ belongs exclusively to $D_1$, reversing the indices and relabeling the added vertices if necessary.  For its first block, $z$ is a nonneighbor of every later-block vertex and is last in~$\sigma$, so it supplies the witness required by \eqref{eq:lbfs-plus-block-condition}.  For every block $i\ge2$, the preceding separator contains $a_{i-1}$, which is adjacent to no vertex of a later block.  The inclusion hypothesis in the tie-breaking condition is therefore false.  By Theorem~\ref{thm:final-sweep-criterion}, $\textsc{lbfs}^{+}(G,\sigma)$ is an interval ordering.

Finally, the retained induced path $a-b-c-d$ permits an initial \textsc{lbfs} beginning with $b,c$.  The first label forces $a$ before $d$, so the triple $c,a,d$ violates the interval-ordering condition.  Thus $s(G)=2$.
\end{proof}
The six-vertex tree has sweep count three by Theorem~\ref{prop:repeated-plus-bound} and embeds in a graph of sweep count two by this proposition.  Thus taking an induced subgraph can increase the sweep count.

\section{Limits of two sweeps}\label{sec:lbfs-limits}

\subsection[Fixed final sweep]{A fixed final \textsc{lbfs}$^+$ sweep}

In the \eqref{trace:repeated-plus-three} in Appendix~\ref{sec:repeated-sweeps}, every initial \textsc{lbfs} starting at vertex~$1$ fails to give an interval ordering after a single $+$ sweep.  We next allow preprocessing to choose the first starting vertex while keeping the final sweep fixed.

A preprocessing step may inspect the entire labeled graph~$G$.  It passes only the starting vertex to the first \textsc{lbfs}.  The deterministic tie-breaking policy is given the vertex labels and the degree of every vertex.  At each step it may also use the search history, including the neighborhoods of all vertices already visited.  The neighborhood of the next vertex is revealed as a set of labels only after that vertex is selected.  If $\sigma$ is the first ordering, the second sweep is \textsc{lbfs}$^+(G,\sigma)$.

\begin{proposition}[Two-sweep lower bound with known degrees]
\label{prop:degree-aware-two-sweep-lower-bound}
For every deterministic first-sweep policy in this access model, there is a connected interval graph on $55$ vertices for which the second sweep fails to produce an interval ordering for every choice of starting vertex.
\end{proposition}
\begin{proof}
Let $H$ consist of the path $a,b,x,c,e$, two leaves $d_1,d_2$ adjacent to $x$, and a two-vertex clique $\{f,g\}$ whose only neighbor outside the clique is $x$, adjacent to both vertices.  The clique path
\[
  \langle \{a,b\},\{b,x\},\{x,d_1\},\{x,d_2\},\{x,f,g\},
  \{x,c\},\{c,e\}\rangle
\]
shows that $H$ is interval.  Its degree classes are $\{a,e,d_1,d_2\}$ of degree one, $\{b,c,f,g\}$ of degree two, and $\{x\}$ of degree six.

Consider a first \textsc{lbfs} that starts in one of $D\in\{\{d_1\},\{d_2\},\{f,g\}\}$, or starts at $x$ and selects a vertex in~$D$ next.  In either case, $x$ and all of $D$ precede $b$ and~$c$.  All neighbors of $x$ precede $a$ and~$e$ because the label from $x$ is earlier than either endpoint's label.  By reflection, assume that $b$ precedes $c$.  Then the first sweep ends with $a,e$, so the $+$ sweep starts with $e,c,x$.  Vertex $b$ and the vertices in~$D$ are then tied, and~$b$ has priority because it comes later in the first ordering.  Visits to the other attached cliques leave this comparison unchanged.  After $b$ is visited, $D$ precedes $a$ because the label from $x$ is earlier than the label from $b$.  For every $d\in D$, the edge $ba$ and the nonedge $bd$ violate the interval-ordering condition on $(b,d,a)$.

Take $k$ disjoint copies of $H$ and add a universal vertex~$u$.  Concatenating the clique paths and adding $u$ to every clique shows that the resulting graph~$G$ is interval.  Each copy is a module.  The first sweep restricts to an \textsc{lbfs} of the copy, and its $+$ sweep restricts to the $+$ sweep of that ordering by Lemma~\ref{lem:localized-return} with $S=V(G)$.  A violation inside any copy is therefore a violation in the full ordering.  Apart from a possible visit to $u$, the first sweep exhausts each copy before entering another.  Indeed, until the current copy is exhausted, its connectivity gives an unvisited vertex with a visited neighbor in that copy.  Its label is larger than those of vertices in untouched copies, which have only the possible label from $u$.

Fix the label sets of the copies and independently permute the labels within each degree class of each copy.  The degree associated with every label is fixed throughout this experiment.  Fix a starting label for the deterministic policy.  When the sweep enters a copy, the exposed neighborhoods give no information about its internal labeling.  This also holds for the copy that contains the fixed starting label.  If the entry vertex has local degree one or two, it belongs to one of the attached cliques $D$ with conditional probability $1/2$.  If the entry vertex is $x$, the next vertex visited in the copy must be its neighbor.  Both of its degree-one neighbors give a failing order.  Its neighborhood contains all four degree-two labels, so their roles as $b,c,f,g$ remain uniformly random.  Choosing a degree-two neighbor therefore also gives a failing order with conditional probability $1/2$.

For each fixed starting label, the probability of success is at most $2^{-k}$ by the conditional bound on all $k$ copies.  By the union bound, the probability that any starting label succeeds is at most $(9k+1)2^{-k}$.  For $k=6$, this is $55/64<1$, so some labeling defeats every start for the fixed policy.
\end{proof}

\subsection[Degrees known to the final sweep]{A final sweep with known degrees}

We now prescribe an arbitrary first \textsc{lbfs} ordering~$\sigma$.  The final sweep receives $\sigma$, the vertex labels, and the degree of each vertex.  It may select any unvisited vertex at each step, and the selected vertex's neighborhood is revealed after that choice.  The final policy may use only the information it received at the start and the neighborhoods revealed during its own sweep.  The order of selection is the output.

\begin{proposition}[Degrees known to the final sweep]
\label{prop:degree-aware-final-sweep}
There are five connected interval graphs on the same nine labels with a common labeled degree vector and a common first \textsc{lbfs} ordering, such that every deterministic final-sweep policy in this model fails to produce an interval ordering on at least one of the five graphs.
\end{proposition}
\begin{proof}
Let $S=\{a,b,c,d\}$.  On the common vertex set $S\cup\{x,r,u,w,z\}$, all five graphs have $x$ adjacent to every vertex in $S\cup\{r\}$.  For each $e\in S$, let $G_e$ have the additional edges $rw,wz,eu$ and the following induced graph on $S$.
\begin{center}
\begin{tabular}{@{}cl@{}}
\toprule
Graph & Induced graph on $S$ \\
\midrule
$G_a$ & Path $a$--$b$--$c$--$d$ \\
$G_b$ & Path $b$--$a$--$c$--$d$ \\
$G_c$ & Path $c$--$a$--$b$--$d$ \\
$G_d$ & Triangle on $\{a,b,c\}$ and isolated vertex $d$ \\
\bottomrule
\end{tabular}
\end{center}
The fifth graph~$H$ has the same edges at $x$, the path $d$--$b$--$c$--$r$, and the edges $au,aw,wz$.

A clique path of $G_e$ starts with $\{w,z\},\{r,w\},\{x,r\}$, continues through the maximal cliques of $G_e[S\cup\{x\}]$ toward the one containing $e$ at that end, and finishes with $\{e,u\}$.  For $H$, a clique path is
\[
  \langle\{x,d,b\},\{x,b,c\},\{x,c,r\},\{x,a\},
  \{a,u\},\{a,w\},\{w,z\}\rangle.
\]
Thus all five graphs are interval.

The following table gives their shared first \textsc{lbfs} ordering and labeled degrees.
\[
\begin{array}{c|ccccccccc}
\sigma & x & a & b & c & d & r & u & w & z\\
\deg   & 5 & 3 & 3 & 3 & 2 & 2 & 1 & 2 & 1
\end{array}
\]
The label from $x$ puts $S\cup\{r\}$ ahead of $u,w,z$.  The four graphs on $S$ in the table permit the order $a,b,c,d$ before $r$.  In $H$, once $a,b$ have been visited, $c,d$ tie via $b$, whose label keeps $d$ ahead of $r$ after $c$ is visited.  The order $u,w,z$ at the end is valid because in each $G_e$ the label from $e$ precedes the label from $r$, and in~$H$ vertices $u,w$ tie via $a$.

In any clique path of $G_e$, the maximal cliques containing $x$ form a consecutive block.  The cliques $\{r,w\},\{w,z\}$ must attach to one end of that block through $r$, and $\{e,u\}$ to the other through $e$.  By Theorem~\ref{thm:ordering-path}, an interval ordering of $G_e$ must therefore start in $\{e,u,w,z\}$.  To succeed on all four graphs, the final policy must start in $\{u,w,z\}$.

In $H$, an interval ordering beginning at $u$ must visit its only neighbor $a$ next, then both remaining neighbors $x,w$ of $a$ in either order.  If $x$ precedes $w$, then $w$ separates $x$ from its later neighbor $b$.  If $w$ precedes $x$, then $x$ separates $w$ from its later neighbor $z$.  Thus $u$ is excluded.

In every $G_e$, an interval ordering starting at $z$ must begin $z,w,r,x$, since at each of the first three steps there is just one later neighbor.  Starting at $w$ requires $z,r$ in the next two positions.  Putting $r$ before $z$ would separate $r$ from its later neighbor $x$, so the prefix must be $w,z,r,x$.  At the end of either prefix the four $G_e$ are indistinguishable to the final policy.  The labeled degrees and all revealed neighborhoods agree.  Every vertex of $S$ must precede $u$, since $x$ sees all of $S$ and misses $u$.  If the policy selects $e\in S$ next, consider $G_e$.  Some vertex $f\in S$ is nonadjacent to $e$, so $(e,f,u)$ violates the interval-ordering condition.
\end{proof}

The same construction applies if the final sweep also keeps track of degrees in the unvisited subgraph.  These are determined by the given degrees and the already revealed neighborhoods.

\subsection{Information, probes, and output moves}

We give the policy an unlabeled copy of the entire graph, the labeled degree vector, and the label sets of the blocks in the construction below.  A probe now reveals all labeled neighborhoods in one block.  The policy may make $q$ such probes and receive arbitrary graph-dependent messages, at the start or adaptively.  These messages can include a graph-aware choice of starting vertex and any ordering or state carried over from the first sweep.  In the fixed final $+$ model, the messages are given to the first sweep.  In the final ordering model, they are given to the final sweep.  The latter model can also give a common first ordering for free when it is valid for every input in the hard distribution.

After the restricted sweep, unrestricted postprocessing may move vertices in its output order.  A move deletes a vertex and reinserts it elsewhere while preserving the relative order of the other vertices.  For the fixed final $+$ model we allow a total of $t$ moves, divided arbitrarily between the reference order for the $+$ sweep and the resulting order.  For the final ordering model, all $t$ moves are available after that sweep.

\begin{theorem}[Linear information budget]
\label{thm:two-sweep-information}
For either model and each $k\ge 1$, there is a distribution of connected interval graphs with $k$ blocks, $n=\Theta(k)$ labeled vertices, maximum degree at most $47$, the same unlabeled graph, and the same labeled degrees.  Success with probability bounded below by a positive constant requires $\mathcal I+q+t=\Omega(n)$, where $\mathcal I$ is the sum of the conditional mutual information in bits of the graph-dependent messages given the prior history and random tape, $q$ is the number of probes, and~$t$ is the number of output moves.
\end{theorem}
\begin{proof}
For a fixed final $+$ sweep, each block is a nine-vertex graph from the degree-preserving relabelings in Proposition~\ref{prop:degree-aware-two-sweep-lower-bound}.  For a restricted final ordering, each block has five disjoint copies on fixed nine-element label sets.  Place one of each of the five graphs of Proposition~\ref{prop:degree-aware-final-sweep} in the block, permuting the variants uniformly among the five label sets.  The choices of internal labeling or variant assignment are independent across blocks.  Add a path $u_1,\ldots,u_k$ and make each $u_i$ adjacent to every vertex of its own block.  A clique path lists the cliques of each block consecutively with $u_i$ added to each, and places $\{u_i,u_{i+1}\}$ between the cliques of blocks $i$ and~$i+1$.  Each path vertex has at most $45$ neighbors in its block and at most two on the path.  All graphs are isomorphic after forgetting the labels, since the five pieces of a block in the second model have the same external neighbors.  The labeled degrees are also fixed.  The labels of the connecting path, the blocks, and the five pieces of each block may all be made public.  In the second model, a common first ordering starts at $u_1$ and visits each $u_i$ followed by the five pieces of its block in a fixed sequence, using their common local \textsc{lbfs} orders.  After visiting $u_i$, an untouched piece ties with the next path vertex, if one exists.  Once the sweep enters a piece, connectivity gives an unvisited vertex in that piece with an additional label until the piece is exhausted.  The label from $u_i$ is shared throughout the piece, so its local \textsc{lbfs} order remains valid.

First consider a policy that receives no graph-dependent messages.  Let $V_i$ be the greatest probability of local success in block~$i$ using only its local history and ordinary neighborhood reveals.  Here local success means that the $+$ sweep of the first order in the block succeeds in the fixed final $+$ model, and that the order output within the block is an interval ordering in the final ordering model.  Initially $V_i\le p$.  For the fixed final $+$ model this follows from the local argument in Proposition~\ref{prop:degree-aware-two-sweep-lower-bound}.  For the final ordering model, success within a block requires each connected piece to occur consecutively there.  Interleaving two pieces would separate an edge of an unfinished piece by a nonneighbor from the other.  Thus the first piece selected must be completed before any vertex of another piece is visited.  Its variant is uniform among the five, so Proposition~\ref{prop:degree-aware-final-sweep} bounds the chance of success in that piece by $4/5$.

Before any probes or visits the block choices are independent, and they remain conditionally independent given the transcript.  Indeed, with the random tape fixed, a specified action follows from the earlier observations, and each neighborhood observation constrains at most its own block.  The full transcript therefore imposes separate constraints on the independent choices.  In particular, making a local visit in an unprobed block changes its $V_i$ with conditional expected value at most the previous one, by optimality in the local problem.  This applies to the first \textsc{lbfs} because outside vertices update the labels inside a module uniformly.  Give each unprobed block a factor $\rho+(1-\rho)V_i$.  On the first probe into a block, replace its factor by $\rho$, and ignore future observations there for this factor.  The conditional expected product of the factors cannot increase at any visit or probe.

At completion the product is $\rho^{a+f}$, where $a\le q$ is the number of probed blocks and~$f$ is the number of failing local orders in unprobed blocks.  A successful output after postprocessing requires $f\le t$.  In the final ordering model, an unmoved block has the same relative order as before, so its failure persists.  In the fixed final $+$ model, the $+$ sweep restricts to the $+$ sweep of the relative reference order on each module, even when the reference order has been changed by moves.  This follows from the uniform updates from outside the module and the reverse tie rule.  Thus a failing module requires a move of one of its vertices in the reference order or in the final order.  The conclusion holds even if postprocessing knows the entire labeled graph.  Taking expectations gives the following upper bound on the probability of success without graph-dependent messages:
\[
  \rho^{-q-t}\bigl(p+(1-p)\rho\bigr)^k.
\]

For the general policy, let $X$ be the input, $R$ the independent random tape, $A_j$ the $j$th graph-dependent message, and~$\mathcal H_j$ the prior history of the restricted sweep, including earlier messages and revealed neighborhoods.  Let $P$ be the joint distribution of the input, tape, and transcript up to postprocessing.  Define $Q$ by keeping the same input and tape distributions and the same rules for graph observations, and sampling $A_j$ from its $P$-distribution conditional on $R,\mathcal H_j$.  Thus in~$Q$ the messages are generated using only information already available to the policy.  Group messages between successive selections or probes into a single message and include empty messages, so their timing is accounted for.  We use a legal continuation on histories on which the original policy is undefined or would exceed its access budget or violate the sweep rule.  The chain rule for relative entropy, in bits, gives
\[
 D_2(P\Vert Q)=\sum_j I(X;A_j\mid R,\mathcal H_j)=\mathcal I.
\]
All other transitions contribute zero, since their laws conditional on the input and history are the same.  Under $Q$ the probability of success, evaluated with the same postprocessing, is bounded by the no-message bound.  If the probability of success under $P$ is $s$, applying the log-sum inequality to success and failure gives
\[
 \mathcal I\ge
 s\left(k\log_2\frac{1}{p+(1-p)\rho}
       -(q+t)\log_2\frac1\rho\right)-h_2(s),
\]
where $p=1/2$ in the fixed final $+$ model, $p=4/5$ in the restricted final ordering model, and~$h_2$ is binary entropy in bits.  Taking $\rho=1/2$ gives the claimed linear budget when $s$ is bounded below by a positive constant.
\end{proof}

A graph-aware starting vertex contributes at most $\log_2 n$ bits to $\mathcal I$.  In the final ordering model, the budget can also include the information carried by a graph-dependent first ordering, jointly with any other messages.

Which starting vertices of an interval graph admit an \textsc{lbfs} ordering~$\sigma$ for which $\textsc{lbfs}^+(G,\sigma)$ is an interval ordering? This is analogous to the \textsc{lbfs} end-vertex problem.  A final sweep with access to the full graph can use an interval ordering as its tie-breaking priority and reproduce it by Corollary~\ref{prop:interval-is-lbfs}.

\section{Interval degree sequences}\label{sec:interval-degree-sequence}

Fix a clique path $K_1,\ldots,K_\ell$ of a nonempty interval graph.  Group its vertices by their last clique $K_q$, list the degrees in each group in nondecreasing order, and separate the groups by semicolons.  The resulting \emph{interval degree sequence} determines the graph up to isomorphism with just one degree entry per vertex.  It can depend on the chosen clique path.  The semicolons mark the groups and can be recovered from the degree entries.

\paragraph{Decoding.}
Let $f_q$ be the size of group $q$ and put $F_q=\sum_{i=1}^q f_i$, with $F_0=0$.  Each $f_q$ is positive: for $q<\ell$ there is a vertex of $K_q\setminus K_{q+1}$, and the last clique is nonempty.  Recover the first clique indices from right to left.  When decoding group $q$, let $R_q$ count the already decoded intervals that contain $q$.  For a vertex~$v$ of this group, the neighbors ending at or after $q$ are precisely the other vertices of $K_q$, numbering $f_q+R_q-1$.  Its earlier-ending neighbors are exactly the vertices in groups $\lp(v)$ through $q-1$.  Thus
\begin{equation}\label{eq:decode-degree-sequence}
F_{\lp(v)-1}=F_q+R_q-1-\deg(v).
\end{equation}
The prefix counts $F_0,\ldots,F_\ell$ are distinct.  An inverse table recovers $\lp(v)$ from the right-hand side of \eqref{eq:decode-degree-sequence} in constant time per vertex.  Start with $R_\ell=0$.  At each $q$, tally the first clique indices of the new intervals, then obtain $R_{q-1}$ by adding the $f_q$ new intervals and subtracting the tally for $q$.  These are exactly the intervals that stop covering the current point when the scan moves left.  This reconstructs the interval model in~$O(n)$ time.

\paragraph{Recovering the separators.}
Number the vertices $v_1,\ldots,v_n$ in the order in which their degrees are listed.  Put $a_i=F_{\lp(v_i)-1}+1$, the first position in the group for the first clique containing $v_i$.  The intervals $[a_i,i]$ represent the graph.  Indeed, for $i<j$ their intersection is equivalent to $a_j\le i$, which holds exactly when $\lp(v_j)\le\rp(v_i)$.

To decode the list of degrees, scan it from right to left.  Let $T_i$ count the already decoded intervals containing $i$.  The earlier neighbors of $v_i$ have positions $a_i,\ldots,i-1$, so $a_i=i+T_i-\deg(v_i)$.  Start with $T_n=0$.  After decoding $a_i$, tally the new start and obtain $T_{i-1}$ by adding the new interval and subtracting all decoded intervals starting at $i$.  The scan takes $O(n)$ time.

Every clique $K_q$ introduces a vertex, either in~$K_1$ for $q=1$ or in $K_q\setminus K_{q-1}$ for $q>1$.  Thus the distinct $a_i$ are precisely the group starts $F_{q-1}+1$, recovered by scanning the tally.

\goodbreak
\begin{samepage}
\paragraph{Example.}
Consider the graph below, with its clique path and degree groups.
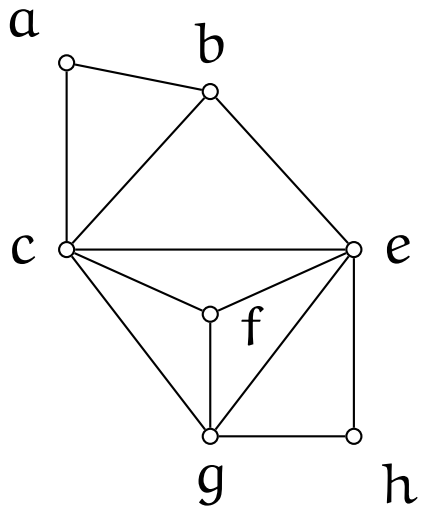
\[
\begin{tikzpicture}[baseline=(current bounding box.center),scale=.95]
  \node[empty vertex,"$a$" above left] (a) at (-1,1.3) {};
  \node[empty vertex,"$b$" above]      (b) at (0,1.1) {};
  \node[empty vertex,"$c$" left]       (c) at (-1,0) {};
  \node[empty vertex,"$e$" right]      (e) at (1,0) {};
  \node[empty vertex,label={[yshift=-2pt]right:$f$}] (f) at (0,-.45) {};
  \node[empty vertex,"$g$" below]      (g) at (0,-1.3) {};
  \node[empty vertex,"$h$" below right] (h) at (1,-1.3) {};
  \draw (a)--(b)--(c)--(a) (b)--(e)--(c)
        (c)--(g)--(e) (c)--(f)--(e) (f)--(g)
        (e)--(h)--(g);
\end{tikzpicture}
\qquad
\begin{array}{c@{\qquad}l@{\qquad}l}
q & K_q & \text{Vertices ending at }q\text{ (degree)}\\ \hline
1 & \{a,b,c\}   & a\ (2)\\
2 & \{b,c,e\}   & b\ (3)\\
3 & \{c,e,f,g\} & f\ (3),\ c\ (5)\\
4 & \{e,g,h\}   & h\ (2),\ g\ (4),\ e\ (5)
\end{array}
\]
\end{samepage}
The sequence is $2;\,3;\,3,5;\,2,4,5$, with prefix counts $0,1,2,4,7$.  At $q=4$, the last group's degrees $2,4,5$ give $F_{\lp(v)-1}=6-\deg(v)$, hence first clique indices $4,3,2$, respectively.  Only the last two of these intervals reach clique~$3$, so $R_3=2$.  The degrees $3,5$ in group~$3$ then give first clique indices $3,1$.  Continuing left recovers $[1,2]$ and $[1,1]$ for groups~$2$ and~$1$.  From the flat sequence, the scan recovers distinct starts $1,2,3,5$, which are precisely the first positions of the four groups.  Reversing the clique path gives a different sequence, $2;\,3,4;\,5;\,2,3,5$.

\paragraph{Generating the sequence.}
Given an interval ordering $\langle v_1,\ldots,v_n\rangle$, one adjacency-list scan gives the degrees and the right endpoints $r_i=\max(\{i\}\cup\{j:v_iv_j\in E(G)\})$ of the model $[i,r_i]$ from Section~\ref{sec:interval-basics}.  The distinct right endpoints, in increasing order, are exactly the maximal clique positions.  At a right endpoint $s$, some interval ends there and the interval of $v_s$ starts there, so the intervals covering $s$ have no other common point.  Conversely, if the largest start in a maximal clique were not a right endpoint, all its intervals would also cover the next integer, where another interval starts.  Thus $\rp(v_i)$ is the rank of $r_i$ among the marked endpoints.  Marking and ranking take $O(n)$ time, and stable counting sorts by degree and then by last clique index give the degree groups in~$O(n)$ time.  The total is $O(n+m)$, without listing the maximal cliques.

If the clique endpoint pairs are already given, the entire encoding takes $O(n)$ time.  Prefix counts of starts and ends give each degree as the number of intervals starting at or before $\rp(v)$ minus the number ending before $\lp(v)$, minus one for $v$ itself.  The same counting sorts give the groups.  The Java class \href{https://github.com/yixincao/interval-graph-recognition/blob/main/src/graph/perfect/IntervalDegreeSequence.java}{\texttt{IntervalDegreeSequence}} computes the grouped degree sequence from a graph and a given interval ordering.  Its decoder recovers the clique endpoint pairs from the degree groups.

\paragraph{Testing isomorphism.}
Fix a clique path of~$G$.  Then $G$ and~$H$ are isomorphic if and only if some clique path of $H$ gives the same degree sequence.  An isomorphism carries the chosen path of~$G$ to a path of $H$ and preserves the degree groups.  Conversely, equal sequences decode to isomorphic graphs.  If the clique path of $H$ is unique up to reversal, it suffices to encode its two orientations.  Given clique endpoints for both graphs, this takes $O(n)$ time.  This applies, for instance, to connected unit interval graphs by Theorem~\ref{thm:unique-clique-path}.

In general, independently chosen paths can yield different sequences even after testing reversal.  For example, a star with four leaves and one added edge between two leaves has a triangle and two edges as its maximal cliques, in any order.  The two degree-two vertices mark the triangle's group, whose position can be in the middle or at an end.  Enumerating all clique paths can take factorial time, since even a star permits every order of its maximal cliques.


\begin{thebibliography}{10}

\bibitem{booth-76-pq-tree}
Kellogg~S. Booth and George~S. Lueker.
\newblock Testing for the consecutive ones property, interval graphs, and graph
  planarity using {$P Q$}-tree algorithms.
\newblock {\em Journal of Computer and System Sciences}, 13(3):335--379, 1976.
\newblock \href {https://doi.org/10.1016/S0022-0000(76)80045-1}
  {\path{doi:10.1016/S0022-0000(76)80045-1}}.

\bibitem{cao-21-interval-recognition}
Yixin Cao.
\newblock Recognizing (unit) interval graphs by zigzag graph searches.
\newblock In {\em Proceedings of the
  4th SIAM Symposium on Simplicity in Algorithms (SOSA)}, pages 92--106.
  {SIAM}, 2021.
\newblock \href {https://doi.org/10.1137/1.9781611976496.11}
  {\path{doi:10.1137/1.9781611976496.11}}.

\bibitem{corneil-04-recognize-uig}
Derek~G. Corneil.
\newblock A simple 3-sweep {LBFS} algorithm for the recognition of unit
  interval graphs.
\newblock {\em Discrete Applied Mathematics}, 138(3):371--379, 2004.
\newblock \href {https://doi.org/10.1016/j.dam.2003.07.001}
  {\path{doi:10.1016/j.dam.2003.07.001}}.

\bibitem{corneil-16-graph-searching-cocomparability}
Derek~G. Corneil, J{\'{e}}r{\'{e}}mie Dusart, Michel Habib, and Ekkehard
  K{\"{o}}hler.
\newblock On the power of graph searching for cocomparability graphs.
\newblock {\em SIAM Journal on Discrete Mathematics}, 30(1):569--591, 2016.
\newblock \href {https://doi.org/10.1137/15M1012396}
  {\path{doi:10.1137/15M1012396}}.

\bibitem{corneil-95-recognition-unit-interval}
Derek~G. Corneil, Hiryoung Kim, Sridhar Natarajan, Stephan Olariu, and Alan~P.
  Sprague.
\newblock Simple linear time recognition of unit interval graphs.
\newblock {\em Information Processing Letters}, 55(2):99--104, 1995.
\newblock \href {https://doi.org/10.1016/0020-0190(95)00046-F}
  {\path{doi:10.1016/0020-0190(95)00046-F}}.

\bibitem{corneil-10-end-vertices-lbfs}
Derek~G. Corneil, Ekkehard K{\"o}hler, and Jean{-}Marc Lanlignel.
\newblock On end-vertices of lexicographic breadth first searches.
\newblock {\em Discrete Applied Mathematics}, 158(5):434--443, 2010.
\newblock \href {https://doi.org/10.1016/j.dam.2009.10.001}
  {\path{doi:10.1016/j.dam.2009.10.001}}.

\bibitem{corneil-98-interval-recognition}
Derek~G. Corneil, Stephan Olariu, and Lorna Stewart.
\newblock The ultimate interval graph recognition algorithm? (extended
  abstract).
\newblock In {\em Proceedings of the 9th Annual
  ACM-SIAM Symposium on Discrete Algorithms (SODA)}, pages 175--180.
  {ACM/SIAM}, 1998.

\bibitem{corneil-09-lbfs-strucuture-and-interval-recognition}
Derek~G. Corneil, Stephan Olariu, and Lorna Stewart.
\newblock The {LBFS} structure and recognition of interval graphs.
\newblock {\em SIAM Journal on Discrete Mathematics}, 23(4):1905--1953, 2009.
\newblock \href {https://doi.org/10.1137/S0895480100373455}
  {\path{doi:10.1137/S0895480100373455}}.

\bibitem{dalirrooyfard-22-induced-cycles-paths}
Mina Dalirrooyfard and Virginia {Vassilevska Williams}.
\newblock Induced cycles and paths are harder than you think.
\newblock In {\em 63rd {IEEE} Annual Symposium on Foundations of Computer
  Science, {FOCS} 2022}, pages 531--542. {IEEE}, 2022.
\newblock \href {https://doi.org/10.1109/FOCS54457.2022.00057}
  {\path{doi:10.1109/FOCS54457.2022.00057}}.

\bibitem{deng-96-proper-interval-and-cag}
Xiaotie Deng, Pavol Hell, and Jing Huang.
\newblock Linear-time representation algorithms for proper circular-arc graphs
  and proper interval graphs.
\newblock {\em SIAM Journal on Computing}, 25(2):390--403, 1996.
\newblock \href {https://doi.org/10.1137/S0097539792269095}
  {\path{doi:10.1137/S0097539792269095}}.

\bibitem{dirac-61-chordal-graphs}
Gabriel~A. Dirac.
\newblock On rigid circuit graphs.
\newblock {\em Abhandlungen aus dem Mathematischen Seminar der Universit{\"a}t
  Hamburg}, 25(1):71--76, 1961.
\newblock \href {https://doi.org/10.1007/BF02992776}
  {\path{doi:10.1007/BF02992776}}.

\bibitem{dusart-17-cocomparability-recognition}
J{\'e}r{\'e}mie Dusart and Michel Habib.
\newblock A new {LBFS}-based algorithm for cocomparability graph recognition.
\newblock {\em Discrete Applied Mathematics}, 216:149--161, 2017.
\newblock See also the thesis of the first author.
\newblock \href {https://doi.org/10.1016/j.dam.2015.07.016}
  {\path{doi:10.1016/j.dam.2015.07.016}}.

\bibitem{fulkerson-65-interval-graphs}
Delbert~R. Fulkerson and Oliver~A. Gross.
\newblock Incidence matrices and interval graphs.
\newblock {\em Pacific Journal of Mathematics}, 15(3):835--855, 1965.
\newblock \href {https://doi.org/10.2140/pjm.1965.15.835}
  {\path{doi:10.2140/pjm.1965.15.835}}.

\bibitem{gimbel-88-end-vertices}
John Gimbel.
\newblock End vertices in interval graphs.
\newblock {\em Discrete Applied Mathematics}, 21(3):257--259, 1988.
\newblock \href {https://doi.org/10.1016/0166-218X(88)90071-6}
  {\path{doi:10.1016/0166-218X(88)90071-6}}.

\bibitem{habib-00-LBFS-and-partition-refinement}
Michel Habib, Ross~M. McConnell, Christophe Paul, and Laurent Viennot.
\newblock Lex-{BFS} and partition refinement, with applications to transitive
  orientation, interval graph recognition and consecutive ones testing.
\newblock {\em Theoretical Computer Science}, 234(1-2):59--84, 2000.
\newblock \href {https://doi.org/10.1016/S0304-3975(97)00241-7}
  {\path{doi:10.1016/S0304-3975(97)00241-7}}.

\bibitem{hsu-95-recognition-cag}
Wen-Lian Hsu.
\newblock {$O(m\cdot n)$} algorithms for the recognition and isomorphism
  problems on circular-arc graphs.
\newblock {\em SIAM Journal on Computing}, 24(3):411--439, 1995.
\newblock \href {https://doi.org/10.1137/S0097539793260726}
  {\path{doi:10.1137/S0097539793260726}}.

\bibitem{hsu-99-recognizing-interval-graphs}
Wen-Lian Hsu and Tze-Heng Ma.
\newblock Fast and simple algorithms for recognizing chordal comparability
  graphs and interval graphs.
\newblock {\em SIAM Journal on Computing}, 28(3):1004--1020, 1999.
\newblock \href {https://doi.org/10.1137/S0097539792224814}
  {\path{doi:10.1137/S0097539792224814}}.

\bibitem{hsu-03-pc-trees}
Wen-Lian Hsu and Ross~M. McConnell.
\newblock {PC} trees and circular-ones arrangements.
\newblock {\em Theoretical Computer Science}, 296(1):99--116, 2003.
\newblock \href {https://doi.org/10.1016/S0304-3975(02)00435-8}
  {\path{doi:10.1016/S0304-3975(02)00435-8}}.

\bibitem{korte-89-recognizing-interval-graphs}
Norbert Korte and Rolf~H. M{\"o}hring.
\newblock An incremental linear-time algorithm for recognizing interval graphs.
\newblock {\em SIAM Journal on Computing}, 18(1):68--81, 1989.
\newblock \href {https://doi.org/10.1137/0218005} {\path{doi:10.1137/0218005}}.

\bibitem{kratsch-06-certifying-interval-and-permutation}
Dieter Kratsch, Ross~M. McConnell, Kurt Mehlhorn, and Jeremy~P. Spinrad.
\newblock Certifying algorithms for recognizing interval graphs and permutation
  graphs.
\newblock {\em SIAM Journal on Computing}, 36(2):326--353, 2006.
\newblock \href {https://doi.org/10.1137/S0097539703437855}
  {\path{doi:10.1137/S0097539703437855}}.

\bibitem{lekkerkerker-62-interval-graphs}
Cornelis~G. Lekkerkerker and J.~Ch. Boland.
\newblock Representation of a finite graph by a set of intervals on the real
  line.
\newblock {\em Fundamenta Mathematicae}, 51:45--64, 1962.
\newblock \href {https://doi.org/10.4064/fm-51-1-45-64}
  {\path{doi:10.4064/fm-51-1-45-64}}.

\bibitem{li-26-certifying-recognition}
Peng Li, Yixin Cao, and Yaokun Wu.
\newblock Certifying recognition of interval graphs using graph searches.
\newblock In {\em Theory and Applications of Models of Computation}, 2026.
\newblock in press.

\bibitem{li-14-lbfs-interval-recognition}
Peng Li and Yaokun Wu.
\newblock A four-sweep {LBFS} recognition algorithm for interval graphs.
\newblock {\em Discrete Mathematics {\&} Theoretical Computer Science},
  16(3):23--50, 2014.
\newblock \href {https://doi.org/10.46298/dmtcs.2094}
  {\path{doi:10.46298/dmtcs.2094}}.

\bibitem{lindzey-16-find-forbidden-subgraphs}
Nathan Lindzey and Ross~M. McConnell.
\newblock Linear-time algorithms for finding {Tucker} submatrices and
  {Lekkerkerker-Boland} subgraphs.
\newblock {\em SIAM Journal on Discrete Mathematics}, 30(1):43--69, 2016.
\newblock \href {https://doi.org/10.1137/140951631}
  {\path{doi:10.1137/140951631}}.

\bibitem{looges-93-greedy-algorithms-uig}
Peter~J. Looges and Stephan Olariu.
\newblock Optimal greedy algorithms for indifference graphs.
\newblock {\em Computers \& Mathematics with Applications}, 25(7):15--25, 1993.
\newblock \href {https://doi.org/10.1016/0898-1221(93)90308-I}
  {\path{doi:10.1016/0898-1221(93)90308-I}}.

\bibitem{mcconnell-11-survey-certifying-algorithms}
Ross~M. McConnell, Kurt Mehlhorn, Stefan N{\"a}her, and Pascal Schweitzer.
\newblock Certifying algorithms.
\newblock {\em Computer Science Review}, 5(2):119--161, 2011.
\newblock \href {https://doi.org/10.1016/j.cosrev.2010.09.009}
  {\path{doi:10.1016/j.cosrev.2010.09.009}}.

\bibitem{panda-09-bicompatible-elimination-ordering}
B.~S. Panda and Sajal~K. Das.
\newblock A parallel algorithm for generating bicompatible elimination
  orderings of proper interval graphs.
\newblock {\em Information Processing Letters}, 109(18):1041--1046, 2009.
\newblock \href {https://doi.org/10.1016/j.ipl.2009.06.011}
  {\path{doi:10.1016/j.ipl.2009.06.011}}.

\bibitem{ramalingam-88-domination-interval-graphs}
G.~Ramalingam and C.~Pandu Rangan.
\newblock A unified approach to domination problems on interval graphs.
\newblock {\em Information Processing Letters}, 27(5):271--274, 1988.
\newblock \href {https://doi.org/10.1016/0020-0190(88)90091-9}
  {\path{doi:10.1016/0020-0190(88)90091-9}}.

\bibitem{roberts-69-indifference-graphs}
Fred~S. Roberts.
\newblock Indifference graphs.
\newblock In {\em Proof Techniques in Graph Theory (Proc.
  Second Ann Arbor Graph Theory Conf., 1968)}, pages 139--146. Academic Press,
  New York, 1969.

\bibitem{rose-76-vertex-elimination}
Donald~J. Rose, Robert~Endre Tarjan, and George~S. Lueker.
\newblock Algorithmic aspects of vertex elimination on graphs.
\newblock {\em SIAM Journal on Computing}, 5(2):266--283, 1976.
\newblock \href {https://doi.org/10.1137/0205021} {\path{doi:10.1137/0205021}}.

\bibitem{scheffler-25-semi-proper-interval}
Robert Scheffler.
\newblock Semi-proper interval graphs.
\newblock {\em Discrete Applied Mathematics}, 360:22--41, 2025.
\newblock \href {https://doi.org/10.1016/j.dam.2024.08.016}
  {\path{doi:10.1016/j.dam.2024.08.016}}.

\bibitem{simon-91-interval}
Klaus Simon.
\newblock A new simple linear algorithm to recognize interval graphs.
\newblock In {\em Proceedings of the 17th International Workshop on
  Graph-Theoretic Concepts in Computer Science, WG'91}, pages 289--308, 1991.
\newblock \href {https://doi.org/10.1007/3-540-54891-2_22}
  {\path{doi:10.1007/3-540-54891-2_22}}.

\bibitem{tarjan-84-chordal-recognition}
Robert~Endre Tarjan and Mihalis Yannakakis.
\newblock Simple linear-time algorithms to test chordality of graphs, test
  acyclicity of hypergraphs, and selectively reduce acyclic hypergraphs.
\newblock {\em SIAM Journal on Computing}, 13(3):566--579, 1984.
\newblock With Addendum in the same journal, 14(1):254-255, 1985.
\newblock \href {https://doi.org/10.1137/0213035} {\path{doi:10.1137/0213035}}.

\bibitem{tarjan-85-certifyig-chordal-recognition}
Robert~Endre Tarjan and Mihalis Yannakakis.
\newblock Addendum: Simple linear-time algorithms to test chordality of graphs,
  test acyclicity of hypergraphs, and selectively reduce acyclic hypergraphs.
\newblock {\em SIAM Journal on Computing}, 14(1):254--255, 1985.
\newblock \href {https://doi.org/10.1137/0214020} {\path{doi:10.1137/0214020}}.

\bibitem{tedder-08}
Marc Tedder, Derek~G. Corneil, Michel Habib, and Christophe Paul.
\newblock Simpler linear-time modular decomposition via recursive factorizing
  permutations.
\newblock In {\em Automata, Languages and Programming (ICALP)}, volume 5125 of
  {\em LNCS}, pages 634--645, Berlin Heidelberg, 2008. Springer-Verlag.
\newblock \href {https://doi.org/10.1007/978-3-540-70575-8_52}
  {\path{doi:10.1007/978-3-540-70575-8_52}}.

\bibitem{tucker-72-c1p}
Alan~C. Tucker.
\newblock A structure theorem for the consecutive 1's property.
\newblock {\em Journal of Combinatorial Theory, Series B}, 12(2):153--162,
  1972.
\newblock \href {https://doi.org/10.1016/0095-8956(72)90019-6}
  {\path{doi:10.1016/0095-8956(72)90019-6}}.

\end{thebibliography}
\end{document}